\documentclass[11pt]{article}
\usepackage[journal=jcap,stage=submission,logging=stdout]{jsty3-author}

\publicationLanguage{eng}

\usepackage{ragged2e}
\usepackage{booktabs}
\usepackage{empheq}
\usepackage{tikz}
\usetikzlibrary{arrows.meta}
\newcommand{\momentbox}[1]{\begingroup\setlength{\fboxsep}{4pt}\fbox{#1}\endgroup}

\graphicspath{{figures/}}

\AtBeginDocument{\nolinenumbers}
\DraftwatermarkOptions{stamp=false}

\title{Moments of the Compton Kernel\\Using the Boost Operator Approach}

\author{a}{Jens Chluba}{Jens.Chluba@manchester.ac.uk}{0000-0003-3725-6096}

\affiliation{a}{Jodrell Bank Centre for Astrophysics, Department of Physics and Astronomy,
The University of Manchester, Alan Turing Building, Oxford Road, Manchester M13 9PL, United Kingdom}

\abstract{\justifying
The moments of the Compton scattering kernel determine the exchange of energy between photons and electrons in isotropic media.
Using the boost operator formalism, we derive a set of operators that generate all moments of the fractional photon energy shift from the total scattering cross section, retaining all orders in photon energy and electron momentum.
In bra--ket notation, each moment can be expressed as a matrix element between angular monopoles.
By transforming the energy weight of the moment to the electron rest frame, we show that the boost into this frame acts on an invariant monopole, leaving only a single return boost to be evaluated.
We also derive an operator representation of the thermal average of the moments at fixed electron momentum.
For Maxwell--J\"uttner electron distributions, the momentum integration operator entering the recurrence simply introduces the dimensionless electron temperature, such that all higher moments can again be generated directly from the thermally averaged cross section.
We then consider the effect of \textit{stimulated scattering} due to the occupation of final photon states in a blackbody radiation field.
Using detailed balance, we establish relations between successive odd and even moments that reveal how stimulation affects the moment hierarchy.
As an application, we show how relativistic temperature corrections to the Compton equilibrium temperature for small spectral distortions of arbitrary shape can be generated from the first stimulated moment.
The separation of boosts from rest-frame scattering makes the angular couplings explicit and may simplify radiative transfer calculations for anisotropic and polarised radiation.
\par}

\newcommand{\diff}{\mathop{}\!\mathrm{d}}

\newcommand{\cs}{c_{\rm s}}

\newcommand{\beq}{\begin{equation}}   %

\newcommand{\eeq}{\end{equation}}   %

\newcommand{\beqa}{\begin{eqnarray}}   %

\newcommand{\eeqa}{\end{eqnarray}}   %

\newcommand{\bealf}[1]{\begin{align} #1 \end{align}}

\newcommand{\beal}{\begin{align}}
\newcommand{\enal}{\end{align}}

\newcommand{\bspl}{\begin{split}}

\newcommand{\espl}{\end{split}}

\newcommand{\bsub}{\begin{subequations}}

\newcommand{\esub}{\end{subequations}}

\newcommand{\bmulti}{\begin{multline}}   %

\newcommand{\beqm}{\begin{mathletters}}   %

\newcommand{\eeqm}{\end{mathletters}}   %

\newcommand{\kB}{k_{\rm B}}

\newcommand{\me}{m_{\rm e}}

\newcommand{\Ne}{N_{\rm e}}

\newcommand{\Te}{T_{\rm e}}

\newcommand{\Tg}{T_{\gamma}}

\newcommand{\The}{\theta_{\rm e}}

\newcommand{\Thg}{\theta_{\gamma}}

\newcommand{\mc}{\me c^2}
\newcommand{\CCS}{\mathcal{C}_{\rm CS}}
\newcommand{\boost}{\hat{\mathcal{O}}}
\newcommand{\weightedboost}{\widehat{\mathcal B}}
\newcommand{\momint}{\widehat{\mathcal J}_p}
\newcommand{\retboost}{\widehat{\mathcal T}}
\newcommand{\vstar}{v^\ast}
\newcommand{\wk}{w^\ast}
\newcommand{\sst}{s_\ast}
\newcommand{\nbb}{n^{\mathrm{pl}}}
\newcommand{\dn}{\Delta n}

\newcommand{\eqn}[1]{eq.~\eqref{#1}}

\definecolor{DCrevision}{RGB}{161,39,68}

\definecolor{DCcurrent}{RGB}{0,103,99}

\ifdefined\ShowRevisions\else
  \definecolor{DCcurrent}{RGB}{0,0,0}
  \definecolor{DCrevision}{RGB}{0,0,0}
\fi
\definecolor{ReviewTeal}{RGB}{0,119,115}
\hypersetup{pdftitle={Moments of the Compton Kernel Using the Boost Operator Approach},pdfauthor={Jens Chluba}}
\tocOptions{aspage,morelevels}
\hypersetup{bookmarksdepth=3}
\begin{document}

\section{Introduction}
\label{sec:introduction}
Compton scattering couples photons and electrons~\citep{Blumenthal1970,Rybicki1979} in X-ray sources~\citep{Pozdnyakov1983}, galaxy clusters~\citep{Sunyaev1980ARAA} and the primordial plasma~\citep{Zeldovich1969,Sunyaev1970mu}. Consider a narrow X-ray line crossing a cloud of thermal electrons~\citep{Pozdniakov1979,Sazonov2000}. What fraction of photons scatter? How much does the line shift and broaden? 
In an isotropic medium, the zeroth moment of the redistribution kernel gives the scattering rate in Thomson units. The first tells us how much energy is exchanged and whether the photons on average gain or lose energy through the competition between recoil and Doppler boosting. The second weights each scattering by another factor of the fractional shift, determining how a line broadens even when its centre stays fixed~\citep{Kompa56, Chluba2015GreensII, CSpack2019}. A similar balance gives rise to the null of the thermal Sunyaev--Zeldovich effect, where hot electrons in galaxy clusters scatter cosmic microwave background (CMB) photons into and out of a narrow frequency interval at equal rates~\citep{Sunyaev1980ARAA,Rephaeli1995,Itoh98}.

\enlargethispage{\baselineskip}
Kernel moments are also used to evaluate moments of the kinetic equation, which describe the radiation field as a whole. Compton scattering (CS) conserves photon number, so the zeroth moment of the collision term vanishes. The first again gives the net energy transfer rate set by the full photon spectrum, scattering rate and mean energy shift at each frequency. \texttt{CSpack}\footnote{\url{https://github.com/CMBSPEC/CSpack}}~\citep{CSpack2019,Acharya2021} efficiently computes the CS kernels and its moments at fixed electron momentum and after thermal averaging. These kernels can be used to follow the evolution of the photon spectrum in a hot electron gas, as in calculations of large CMB distortions from impulsive and continuous energy release~\citep{Chluba2020large,Acharya2022}.

The \emph{vacuum} or \emph{unstimulated moments}, denoted by $\Sigma_m$ and often simply referred to as \emph{moments}, describe isolated photon--electron collisions that neglect both Pauli blocking of the electrons and Bose enhancement of the photons. Electron degeneracy is negligible in the situations considered here. However, photon occupation numbers are large in the Rayleigh--Jeans tail of the CMB, and photons preferentially scatter into states that are already occupied. Without this stimulation, repeated scattering by thermal electrons leads to a Wien spectrum~\citep{Kompa56,Pozdnyakov1983}. Including stimulation gives a Bose--Einstein spectrum in kinetic equilibrium, with a chemical potential set by photon number~\citep{Levich1969,Sunyaev1970mu,Zeldovich1972,Illarionov1975b,Rybicki1979,Chluba2026enap}. Stimulated scattering is therefore essential for reaching thermodynamic equilibrium.

How does a small excess or deficit of photons spread across the CMB spectrum? To first order in the distortion, it is sufficient to account for stimulation by the undistorted blackbody. Following ref.~\citep{Acharya2021}, we include this effect directly in the scattering moments. We denote these \emph{stimulated moments} by $\Sigma_m^\ast$, which can be used to describe the evolution of $\mu$- and $y$-type distortions in the early Universe~\citep{Zeldovich1969,Sunyaev1970mu,Burigana1991,Hu1993}. For a narrow line in the Rayleigh--Jeans tail, stimulation also slows the drift towards higher frequencies~\citep{Chluba2008d}.

Vacuum moments have been studied in several regimes. For an electron at rest, the scattering angle fixes the photon energy loss and the differential Klein--Nishina cross section~\citep{KleinNishina1929} yields closed forms for $m=0,1,2$~\citep{Barbosa1982,Nagirner1994,CSpack2019}. The recoil series of Barbosa~\citep{Barbosa1982} and Nagirner \& Poutanen~\citep{Nagirner1994} agree to all orders and have also been reproduced here. A binomial sum relates moments of the frequency ratio to those of the fractional shift. Here we extend these results to arbitrary moment order~$m$.

For moving electrons, Doppler shifts also contribute. Jones used the first shift moment to calculate the electron energy loss rate~\citep[eqs.~(12)--(15)]{Jones1965} and later derived the scattered photon spectrum for an isotropic, monoenergetic radiation field~\citep{1968PhRv..167.1159J}. Barbosa~\citep{Barbosa1982} gave exact results for $m=0,1$ at arbitrary photon energy and electron velocity and for $m=2$ in the Thomson limit. Nagirner \& Poutanen~\citep[section~3.3]{Nagirner1994} analytically averaged all three moments over electron directions at arbitrary momentum. Poutanen \& Vurm~\citep{Poutanen2010} extended the calculation of $m=0,1,2$ to electron distributions with dipole and quadrupole anisotropies. For isotropic electrons, ref.~\citep{CSpack2019} also gave explicit expressions for $\Sigma_0$, $\Sigma_1$ and $\Sigma_2$ at arbitrary photon energy and electron momentum.\footnote{See footnote~6 of ref.~\citep{CSpack2019} for corrections to eqs.~(3.3.5) and (3.3.10) of ref.~\citep{Nagirner1994}.}

For non-degenerate relativistic electrons, Nagirner \& Poutanen~\citep[sections~3.4 and 4.3]{Nagirner1994} reduced each of the first three moments to one integral over the electron energy and derived the first two temperature corrections. Shestakov et~al.~\citep{1988JQSRT..40..577S} had obtained similar integrals for $m=0,1$. The scattering of sharp spectral features also probes the kernel width~\citep{Zeldovich1972shock}. Kershaw et~al.~\citep{Kershaw1986} expanded the angle-dependent kernel in temperature at any photon energy. Sazonov \& Sunyaev~\citep[eqs.~(16) and (25)]{Sazonov2000} gave explicit approximations for the angle-dependent and isotropic kernels and obtained the moments $m=0,1,2$ to combined second order in temperature and photon energy.

In the Kompaneets limit~\citep{Kompa56}, the first two shift moments describe drift and diffusion. A Fokker--Planck expansion to order $N$ in temperature requires moments up to order $2N$~\citep{Chluba2012SZpack}. For the thermal Sunyaev--Zeldovich effect, Itoh et~al.~\citep{Itoh98} evaluated the first ten thermal shift moments through fifth order in temperature. They multiply derivatives of the Planck spectrum~\citep{Challinor1998} and remain unstimulated even when the kinetic equation includes induced scattering~\citep{Barbosa1982,Nagirner1994,Itoh98}.

Can the scattering rate \emph{alone} tell us how far a spectral line shifts and how much it broadens? As we demonstrate here, it can given its dependence on photon energy and electron momentum. We derive closed-form expressions in elementary functions for all rest-frame moments at arbitrary recoil and give their exact Taylor coefficients in photon energy. The scattering angle rescales the energy in the recoil factor. Using the boost operator formalism~\citep{ChlubaBO25,Hoey2026Kompaneets}, we generate each moment from the total Klein--Nishina cross section.

An isotropic radiation field appears anisotropic to a moving electron. Aberration and Doppler shifts couple neighbouring multipoles at first order in the electron momentum $p$~\citep{Chluba2011ab,Dai2014,ChlubaBO25}. Returning from multipole $\ell$ to the monopole thus requires at least $\ell$ such couplings and starts at order $p^\ell$. The moment weight supplies a further factor $p^\ell$, giving $p^{2\ell}$. Only even powers of $p$ survive isotropic averaging, as also discussed in connection with the Sunyaev--Zeldovich effect~\citep{ChlubaBO25,Hoey2026Kompaneets,Chluba2026SZ,Rosenberg2025prSZ,Hoey2026kSZ}. The boosted radiation field can therefore contain {\it arbitrarily high} multipoles. However, the Doppler factor that transforms the scattered photon energy to the lab frame is linear in the outgoing rest-frame direction cosine. The weight of the $m$th unstimulated moment is therefore a polynomial of degree at most $m$ in this cosine. Since rest-frame scattering preserves $\ell$, only return multipoles $\ell\leq m$ enter the isotropic moment $\Sigma_m$ at arbitrary electron momentum and recoil. The inputs for $\ell$ and $m-\ell$ are related by a frequency rescaling. In a temperature expansion through order $\The^N$, the factor $p^{2\ell}$ further restricts the sum to $\ell\leq\min(m,N)$.

We reduce the sum to a recurrence acting on the lab-frame zeroth moment. For a relativistic electron gas, each momentum integral supplies one power of the dimensionless temperature. Thus \emph{only} the zeroth moment requires a separate thermal average. We express the \emph{thermal averaging operator} in closed form, allowing us to generate the temperature terms to high order. The same frequency operators, weighted by powers of temperature, generate all higher unstimulated moments from this average, a result that is formally exact.

To relate the results for unstimulated moments to those for stimulated moments, we expand the blackbody stimulation factors in powers of the fractional energy shift. Each stimulated moment is a formal sum of vacuum moments, finite at each order in temperature. Stimulation affects drift through the second moment at first order and diffusion through the third and fourth moments at second order, again reflecting the coupling of neighbouring multipoles by aberration and Doppler boosting~\citep{ChlubaBO25}.

We then also take moments of the Compton kinetic equation, reducing the collision integrals to weighted frequency averages of the stimulated moments of the redistribution kernel. We show how detailed balance relates the rates of forward and reverse scattering, for which the photon energy changes have opposite signs. We thus obtain an exact relation between the weighted frequency integrals of each odd stimulated moment and the next even one. The first such relation links drift to diffusion. At the \emph{Compton equilibrium temperature}, photons and electrons exchange no net energy. For small spectral distortions, we use the first stimulated moment to calculate this temperature and its first relativistic correction, a method that readily extends to higher orders in temperature.

Why does the calculation simplify so much and become analytically tractable? As we show one can treat angular redistribution, frequency redistribution and the average over electron momenta separately. We use bra--ket notation to write each isotropic moment as a matrix element between monopoles in the Hilbert space of angular functions. We start from the familiar sequence of a boost into the electron rest frame, scattering and a boost back to the lab frame. Rotational symmetry makes the scattering operator diagonal in angular multipoles. Once we express the energy weight of the moment in rest-frame variables, the first boost acts on a frequency-independent monopole and leaves it unchanged. The calculation thus reduces to an angular redistribution operator that encodes the restframe scattering kinematics, followed by a single boost back to the lab frame.

The paper is organized as follows. Section~\ref{sec:kernelMoments} focuses on vacuum moments at fixed electron momentum and incident photon energy. We then average these moments over a thermal electron distribution. Section~\ref{ds:sec:stimulated} extends the calculation to stimulated moments and their thermal averages. In section~\ref{sec:kernelCS} we apply these results to energy exchange and the Compton equilibrium temperature. Section~\ref{ds:sec:physics} explains the physical origin of the single return boost. We summarise our main results in section~\ref{sec:conclusion}. Appendices~\ref{ds:app:direct}--\ref{ds:app:thermal} give further mathematical details, including explicit expressions for the return boost operators and the Bessel function identities used in thermal averaging.

\vspace{-2mm}
\section{Moments of the Compton scattering kernel}
\label{sec:kernelMoments}
Consider electrons of fixed momentum $p=\gamma\beta$ in units of $\me c$, with speed $\beta c$, Lorentz factor $\gamma=\sqrt{1+p^2}$ and isotropically distributed velocities. Let $\omega_0=h\nu/(\mc)$ and $\omega_1=h\nu'/(\mc)$ be the incident and scattered photon energies. The kernel $\mathcal P(\omega_0\to\omega_1\mid p)\,\diff\omega_1$ gives the probability per unit Thomson depth $\diff\tau=N_{\rm e}\sigma_{\rm T}c\,\diff t$ of scattering into the interval $[\omega_1,\omega_1+\diff\omega_1]$. Here $N_{\rm e}$ is the electron density and $\sigma_{\rm T}$ the Thomson cross section. We average over the electron directions at fixed $p$. Following eq.~(6) of ref.~\citep{CSpack2019}, we define the unstimulated moments of the fractional frequency shift $s$ by
\begin{equation}
 \Sigma_m(\omega_0,p)=\int_0^\infty s^m\,\mathcal P(\omega_0\to\omega_1\mid p)\,\diff\omega_1,
 \qquad s=\frac{\omega_1-\omega_0}{\omega_0},\qquad m=0,1,\ldots
 \label{eq:csFixedMoments}
\end{equation}
The zeroth moment counts each scattering with unit weight, giving the rate $N_{\rm e}\sigma_{\rm T}c\,\Sigma_0$. The mean fractional energy change is $\Sigma_1$ per unit Thomson depth and $\Sigma_1/\Sigma_0$ per scattering. The mean square shift per scattering is $\Sigma_2/\Sigma_0$. Equations~(23), (26) and (29) of ref.~\citep{CSpack2019} give these three moments for arbitrary $\omega_0$ and $p$ (see also ref.~\citep[section~3.3]{Nagirner1994}).

\begingroup
\setlength{\abovedisplayskip}{8pt plus 2pt minus 3pt}
\setlength{\belowdisplayskip}{8pt plus 2pt minus 3pt}
\setlength{\abovedisplayshortskip}{3pt plus 1pt minus 2pt}
\setlength{\belowdisplayshortskip}{4pt plus 1pt minus 2pt}
\subsection{Moments in the electron rest frame}
\label{sec:restMoments}
\enlargethispage{\baselineskip}
For an electron initially at rest ($p=0$), the scattering angle fixes the outgoing energy. With $\omega=\omega_0$ and $\mu_{01}^\ast$ the cosine of the angle between the photon directions, we have
\begin{equation}
 \frac{\omega_1}{\omega}=\frac{1}{1+\omega w},\qquad
 s=-\frac{\omega w}{1+\omega w},\qquad w=1-\mu_{01}^\ast.
 \label{eq:restKinematics}
\end{equation}
Thus $\mathcal P(\omega\to\omega_1\mid 0)\,\diff\omega_1=\sigma_{\rm T}^{-1}(\diff\sigma_{\rm KN}/\diff\mu_{01}^\ast)\,\diff\mu_{01}^\ast$. For unpolarised photons, the azimuthally integrated differential Compton cross section is~\citep{Jauch1976}
\begin{equation}
 \frac{1}{\sigma_{\rm T}}\frac{\diff\sigma_{\rm KN}}{\diff\mu_{01}^\ast}
 =\frac38\left(\frac{\omega_1}{\omega}\right)^2
 \left[\frac{\omega}{\omega_1}+\frac{\omega_1}{\omega}-(1-(\mu_{01}^\ast)^2)\right]
 =\frac38\left[\frac{2-2w+w^2}{(1+\omega w)^2}
              +\frac{\omega^2w^2}{(1+\omega w)^3}\right].
 \label{eq:cbKN}
\end{equation}
For an electron at rest we denote the moments by $S_m(\omega)$,
\begin{equation}
 S_m(\omega)\equiv\Sigma_m(\omega,0)=\int_{-1}^{1} s^m\,\frac{1}{\sigma_{\rm T}}
 \frac{\diff\sigma_{\rm KN}}{\diff\mu_{01}^\ast}\,\diff\mu_{01}^\ast,
 \qquad m=0,1,\ldots
 \label{eq:restFrameMoments}
\end{equation}
We evaluate this integral directly and then with the boost generator.

\subsubsection{The zeroth moment and the Klein--Nishina cross section}
\label{sec:knRest}
\noindent\textit{Direct integration.}
For $m=0$, inserting \eqn{eq:cbKN} into \eqn{eq:restFrameMoments} with $x=1+\omega w$ gives
\begin{equation}
 \Sigma_0(\omega,0)=\frac{3}{8\omega}\int_1^{1+2\omega}\!\left[
 \frac{1}{\omega^2}+\left(1-\frac2\omega-\frac{2}{\omega^2}\right)\frac1x
 +\left(\frac2\omega+\frac{1}{\omega^2}\right)\frac1{x^2}+\frac1{x^3}\right]\diff x .
 \label{eq:knIntegral}
\end{equation}
The first and third terms each give $2/\omega$. The total cross section in Thomson units is
\begin{equation}
 \Sigma_0(\omega,0)=\frac{\sigma_{\rm KN}(\omega)}{\sigma_{\rm T}}
 =\frac{3}{8\omega}\left[\left(1-\frac2\omega-\frac{2}{\omega^2}\right)\ln(1+2\omega)
  +\frac12+\frac4\omega-\frac{1}{2(1+2\omega)^2}\right].
 \label{eq:cbtotal}
\end{equation}
The total Klein--Nishina cross section $\sigma_{\rm KN}$~\citep{KleinNishina1929} includes electron recoil to all orders.

\par\smallskip\noindent\textit{Boost generator approach.}
Recoil depends on angle through $\omega w$. Since $w\partial_w f(w\omega)=\omega\partial_\omega f(w\omega)$, the frequency shift generator $\boost_\omega=-\omega\partial_\omega$~\citep{ChlubaBO25,Hoey2026Kompaneets,Hoey2026kSZ} gives the Taylor series $f(w\omega)=\sum_{n=0}^\infty(-\ln w)^n\boost_\omega^n f(\omega)/n!$ in powers of $\ln w$ about $w=1$. For $w>0$, $\ln w$ commutes with $\boost_\omega$, so $f(w\omega)=\mathrm e^{-(\ln w)\boost_\omega}f(\omega)=w^{-\boost_\omega}f(\omega)$. Using $(1-\boost_\omega)(1+\omega)^{-1}=(1+\omega)^{-2}$ and $\boost_\omega(\boost_\omega+1)=\omega^2\partial_\omega^2$, we write \eqn{eq:cbKN} as
\begin{equation}
 \frac{1}{\sigma_{\rm T}}\frac{\diff\sigma_{\rm KN}}{\diff\mu_{01}^\ast}
 =\frac38\,w^{-\boost_\omega}\left[(2-2w+w^2)(1-\boost_\omega)
 +\frac{\boost_\omega(\boost_\omega+1)}{2}\right]\frac{1}{1+\omega}.
 \label{eq:knDilation}
\end{equation}
The angular integrals can now be carried out trivially and reduce to
\begin{equation}
 \int_0^2 w^{j-\boost_\omega}\diff w=\frac{2^{j+1-\boost_\omega}}{j+1-\boost_\omega},
 \qquad \frac{1}{a-\boost_\omega}f(\omega)=\int_0^1 t^{a-1}f(t\omega)\diff t,\quad a>0.
 \label{eq:anglePower}
\end{equation}
Using \eqn{eq:anglePower} for $j=0,1,2$ in \eqn{eq:knDilation} gives the angular operator $I_0(-\boost_\omega)$, with
\[
 I_0(k)=\frac38\int_0^2\! w^k\left[(1+k)(2-2w+w^2)+\frac{k(k-1)}{2}\right]\diff w
 =\frac{3\cdot 2^k(k^2+k+2)(k^2+7k+8)}{8(k+1)(k+2)(k+3)} .
\]
Let $C_k^{(m)}$ denote the coefficient of $\omega^k$ in $S_m(\omega)$. Since $-\boost_\omega\omega^k=k\omega^k$, the geometric series for $(1+\omega)^{-1}$ gives $C_k^{(0)}=(-1)^k I_0(k)$. Thus, for $|2\omega|<1$,
\begingroup
\medmuskip=2.5mu
\thickmuskip=3mu
\thinmuskip=2mu
\begin{equation}
 \begin{gathered}
 S_0(\omega)=I_0(-\boost_\omega)\,\frac{1}{1+\omega}=\sum_{k=0}^\infty C_k^{(0)}\,\omega^k,\quad
 C_k^{(0)}=\frac{3(-2)^k(k^2+k+2)(k^2+7k+8)}{8(k+1)(k+2)(k+3)},\\[3pt]
 S_0(\omega)=\Sigma_0(\omega,0)=1-2\omega+\frac{26}{5}\omega^2-\frac{133}{10}\omega^3+\frac{1144}{35}\omega^4-\frac{544}{7}\omega^5+\mathcal O(\omega^6).
 \end{gathered}
 \label{eq:cbKNTaylor}
\end{equation}
\endgroup
The operator form is exact for $\omega\geq0$. Expanding \eqn{eq:cbtotal} in \texttt{Mathematica} gives the same series to all orders. See also Barbosa~\citep[eq.~(17)]{Barbosa1982} and Nagirner \& Poutanen~\citep[eq.~(4.1.2)]{Nagirner1994}.
\par\endgroup

\subsubsection{Higher-order moments}
\label{sec:higherRest}
\begingroup
\setlength{\abovedisplayskip}{8pt plus 1pt minus 3pt}
\setlength{\belowdisplayskip}{8pt plus 1pt minus 3pt}
\noindent\textit{Direct integration.}
To evaluate \eqn{eq:restFrameMoments} for $m\geq1$, we use the fractional energy loss $t=-s$ as the integration variable. It ranges from zero for forward scattering to $v=2\omega/(1+2\omega)$ for backscattering. With $w=t/[\omega(1-t)]$ and $\diff w=\diff t/[\omega(1-t)^2]$, we obtain
\begin{equation}
 S_m(\omega)=\frac{3(-1)^m}{8\omega}\int_0^v t^m\left[2-\frac{2t}{\omega(1-t)}
 +\frac{t^2}{\omega^2(1-t)^2}+\frac{t^2}{1-t}\right]\diff t .
 \label{eq:restShiftIntegral}
\end{equation}
Integrating the third term by parts and writing $t^{m+2}/(1-t)=t^{m+1}/(1-t)-t^{m+1}$ reduces the calculation to a single logarithmic integral,
\begin{equation}
 \begin{aligned}
 \int_0^v\frac{t^{m+2}}{(1-t)^2}\diff t
 &=\frac{v^{m+2}}{1-v}-(m+2)\int_0^v\frac{t^{m+1}}{1-t}\diff t,\\
 \int_0^v\frac{t^{m+1}}{1-t}\diff t
 &=\ln(1+2\omega)-\sum_{j=1}^{m+1}\frac{v^j}{j}.
 \end{aligned}
 \label{eq:restIntegrals}
\end{equation}
Substituting $v=2\omega/(1+2\omega)$ and using $v/(1-v)=2\omega$, we obtain the exact rest-frame moment for any integer $m\geq0$ and $\omega>0$,
\begin{empheq}[box=\momentbox]{equation}
 \begin{aligned}
 S_m(\omega)=\frac{3(-1)^m}{8\omega}\Bigg\{&
 2\left(\frac{2\omega}{1+2\omega}\right)^{m+1}
 \left[\frac{1}{m+1}-\frac{\omega}{(m+2)(1+2\omega)}+\frac{1}{\omega}\right]\\
 &{}+\left(1-\frac2\omega-\frac{m+2}{\omega^2}\right)
 \left[\ln(1+2\omega)-\sum_{j=1}^{m+1}\frac{1}{j}
 \left(\frac{2\omega}{1+2\omega}\right)^j\right]\Bigg\}.
 \end{aligned}
 \label{eq:restShiftClosed}
\end{empheq}
For $m=0,1,2$, \eqn{eq:restShiftClosed} reproduces eqs.~(16a)--(16c) of ref.~\citep{CSpack2019} exactly, including the Klein--Nishina cross section in \eqn{eq:cbtotal}. In terms of the moments $s_j$ of $\nu'/\nu$~\citep{Nagirner1994,Poutanen2010}, we also have $S_0=s_0$, $S_1=s_1-s_0$ and $S_2=s_2-2s_1+s_0$.

\par\smallskip\noindent\textit{Boost generator approach.}
We return to the definition of $S_m(\omega)$ in \eqn{eq:restFrameMoments}. Inserting the cross section from \eqn{eq:cbKN} and using $1+s=(1+\omega w)^{-1}$ from \eqn{eq:restKinematics}, we obtain
\begin{equation}
 S_m(\omega)=\Sigma_m(\omega,0)=\frac38\int_0^2
 \frac{(2-2w+w^2)(s^m+s^{m+1})+s^{m+2}}{1+\omega w}\,\diff w .
 \label{eq:restPowers}
\end{equation}
At fixed $w$, we can generate each power of $s$ by differentiating the common factor $(1+\omega w)^{-1}$ with respect to $\omega$. For any integer $r\geq0$,
\[
 \frac{\omega^r}{r!}\,\partial_\omega^r\frac{1}{1+\omega w}
 =\frac{(-\omega w)^r}{(1+\omega w)^{r+1}}
 =\frac{s^r}{1+\omega w}.
\]
By the product rule, $(-\boost_\omega-r)\,\omega^r\partial_\omega^r=\omega^{r+1}\partial_\omega^{r+1}$. Starting with $r=0$ and applying this identity repeatedly, we find
\[
 \frac{\omega^r}{r!}\,\partial_\omega^r
 =\frac{1}{r!}\prod_{j=0}^{r-1}(-\boost_\omega-j)
 =\binom{-\boost_\omega}{r}.
\]
The frequency shift $w^{-\boost_\omega}$ that rescales $\omega$ to $w\omega$ commutes with this polynomial in $\boost_\omega$. We can therefore write
\[
 \frac{s^r}{1+\omega w}
 =\binom{-\boost_\omega}{r}\frac{1}{1+\omega w}
 =w^{-\boost_\omega}\binom{-\boost_\omega}{r}\frac{1}{1+\omega}.
\]
This allows us to absorb the factors $s^m$, $s^{m+1}$ and $s^{m+2}$ in \eqn{eq:restPowers} into polynomials in $\boost_\omega$ by taking $r=m,m+1,m+2$, respectively.
\par\endgroup
\newpage
\noindent Writing $k$ for $-\boost_\omega$, we factor out $w^k$ and combine the two terms proportional to $2-2w+w^2$ using Pascal's identity, $\binom{k}{m}+\binom{k}{m+1}=\binom{k+1}{m+1}$. The angular integral thus becomes
\begin{equation}
 \begin{aligned}
 I_m(k)&=\frac38\int_0^2 w^k\left[(2-2w+w^2)
 \binom{k+1}{m+1}+\binom{k}{m+2}\right]\diff w\\
 &=\frac{3\binom{k}{m}}{8(m+1)}\int_0^2\! w^k\left[
 (k+1)(2-2w+w^2)+\frac{(k-m)(k-m-1)}{m+2}\right]\diff w .
 \end{aligned}
 \label{eq:restImAngular}
\end{equation}
In the second line we have factored out $\binom{k}{m}/(m+1)$. For $m=1$, the two weights in the first line are $\binom{k+1}{2}=k(k+1)/2$ and $\binom{k}{3}=k(k-1)(k-2)/6$.

The two angular integrals are the same as for the zeroth moment. From \eqn{eq:anglePower} we obtain
\[
 (k+1)\int_0^2 w^k(2-2w+w^2)\diff w
 =\frac{2^{k+2}(k^2+3k+4)}{(k+2)(k+3)},\qquad
 \int_0^2 w^k\diff w=\frac{2^{k+1}}{k+1}.
\]
Inserting these results into \eqn{eq:restImAngular} and using the operator form of $S_0$ in \eqn{eq:cbKNTaylor} gives
\bsub
\label{eq:restShift}
\begin{gather}
 S_m(\omega)=I_m(-\boost_\omega)\,\frac{1}{1+\omega}
 {}=\frac{I_m(-\boost_\omega)}{I_0(-\boost_\omega)}\,S_0(\omega),
 \label{eq:restShiftExact}\\[2pt]
 I_m(k)=\frac{3\cdot 2^k}{2(m+1)}\binom{k}{m}
 \left[\frac{k^2+3k+4}{(k+2)(k+3)}
 +\frac{(k-m)(k-m-1)}{2(m+2)(k+1)}\right].
 \label{eq:restShiftProduct}
\end{gather}
\esub
Equation~\eqref{eq:restShiftExact} shows that the total Klein--Nishina cross section $S_0(\omega)$ generates {\it every} unstimulated moment in the electron rest frame at arbitrary recoil. In section~\ref{ds:sec:rateOnly} we show that the lab-frame cross section $\Sigma_0(\omega_0,p)$ plays the same role for moving electrons.

Expanding $(1+\omega)^{-1}$ for $|2\omega|<1$ gives the Taylor coefficients $C_k^{(m)}=(-1)^k I_m(k)$. Since $\binom{k}{m}=0$ for $0\leq k<m$, the series starts at order $\omega^m$,
\begingroup
\small
\medmuskip=2mu
\thickmuskip=3mu
\thinmuskip=2mu
\begin{empheq}[box=\momentbox]{equation}
 S_m(\omega)=\sum_{k=m}^\infty C_k^{(m)}\omega^k,\quad
 C_k^{(m)}=\frac{3(-2)^k}{2(m+1)}\binom{k}{m}
 \left[\frac{k^2+3k+4}{(k+2)(k+3)}
 +\frac{(k-m)(k-m-1)}{2(m+2)(k+1)}\right].
 \label{eq:restShiftTaylor}
\end{empheq}
\endgroup
Through fifth order in $\omega$, the first five moments of the fractional shift are
\begin{equation}
 \begin{aligned}
 S_1(\omega)=\Sigma_1(\omega,0)&=-\omega+\frac{21}{5}\omega^2-\frac{147}{10}\omega^3+\frac{1616}{35}\omega^4-\frac{940}{7}\omega^5+\mathcal O(\omega^6),\\
 S_2(\omega)=\Sigma_2(\omega,0)&=\frac75\omega^2-\frac{44}{5}\omega^3+\frac{1364}{35}\omega^4-\frac{1020}{7}\omega^5+\mathcal O(\omega^6),\\
 S_3(\omega)=\Sigma_3(\omega,0)&=-\frac{11}{5}\omega^3+\frac{128}{7}\omega^4-\frac{688}{7}\omega^5+\mathcal O(\omega^6),\\
 S_4(\omega)=\Sigma_4(\omega,0)&=\frac{128}{35}\omega^4-\frac{264}{7}\omega^5+\mathcal O(\omega^6),\\
 S_5(\omega)=\Sigma_5(\omega,0)&=-\frac{44}{7}\omega^5+\mathcal O(\omega^6).
 \end{aligned}
 \label{eq:restExamples}
\end{equation}
For $m=1,2$, \eqn{eq:restShiftTaylor} reproduces eqs.~(19) and (23) of Barbosa~\citep{Barbosa1982} for $\beta=0$. The expansions of $S_0$, $S_1$ and $S_2$ agree with eqs.~(17a)--(17c) of ref.~\citep{CSpack2019} through fourth order and with eqs.~(24), (27) and (30) at $p_0=0$ through fifth order. The coefficients of all five moments in \eqn{eq:restExamples} can also be recovered from the pure recoil terms in eqs.~(2.12)--(2.16) of ref.~\citep{Itoh98}. Equation~\eqref{eq:restShiftTaylor} gives the coefficients directly for any moment $m$ and any order $k$.

We also know from \eqn{eq:restKinematics} that recoil always lowers the photon energy except in forward scattering events. Thus the odd moments are negative and the even moments positive for $\omega>0$. In the Thomson limit $S_m(0)=\delta_{m0}$.

\begingroup
\setlength{\abovedisplayskip}{6pt plus 1pt minus 2pt}
\setlength{\belowdisplayskip}{6pt plus 1pt minus 2pt}
\setlength{\abovedisplayshortskip}{2pt}
\setlength{\belowdisplayshortskip}{3pt}

\setlength{\abovedisplayskip}{4pt plus 1pt minus 2pt}
\setlength{\belowdisplayskip}{4pt plus 1pt minus 2pt}
\subsection{Compton scattering at fixed electron momentum}
\label{sec:fixedMomentum}
\subsubsection{The lab-frame shift and the rest-frame cross section}
\label{sec:singleMomentum}
The electron and photon directions are isotropic in the lab frame. Let $\hat{\boldsymbol p}$ and $\hat{\boldsymbol n}_0$ denote the directions of the electron momentum and incident photon, with solid angle elements $\diff\Omega_{\rm e}$ and $\diff\Omega_0$. Rotating the electron about $\hat{\boldsymbol n}_0$ rotates the scattering pattern without changing any photon energy. Once we integrate over the outgoing photon directions, only $\mu=\hat{\boldsymbol p}\cdot\hat{\boldsymbol n}_0$ remains. We may thus align the boost with $\hat{\boldsymbol z}$ and average over the incident photon directions,
\[
 \int\!\frac{\diff\Omega_{\rm e}}{4\pi}\int\!\frac{\diff\Omega_0}{4\pi}\,
 f(\hat{\boldsymbol p}\cdot\hat{\boldsymbol n}_0)
 =\int\!\frac{\diff\Omega_0}{4\pi}\,f(\hat{\boldsymbol z}\cdot\hat{\boldsymbol n}_0)
 =\frac12\int_{-1}^1 f(\mu)\,\diff\mu .
\]
In the electron rest frame, let $\hat{\boldsymbol n}_0^\ast$ and $\hat{\boldsymbol n}_1^\ast$ denote the incident and scattered photon directions, with $\mu_i^\ast=\hat{\boldsymbol z}\cdot\hat{\boldsymbol n}_i^\ast$. The cosine of the rest-frame scattering angle is $\mu_{01}^\ast=\hat{\boldsymbol n}_0^\ast\cdot\hat{\boldsymbol n}_1^\ast=1-w^\ast$. Aberration and \eqn{eq:restKinematics} give
\begin{equation}
 \omega=(\gamma-p\mu)\omega_0\equiv\frac{\omega_0}{\gamma+p\mu_0^\ast},
 \qquad
 1+s=\frac{\omega_1}{\omega_0}
 \equiv\frac{\gamma+p\mu_1^\ast}{\gamma+p\mu_0^\ast+\omega_0 w^\ast}.
 \label{eq:labShift}
\end{equation}
The last equality in each expression uses rest-frame angles. The energies $\omega_0$ and $\omega_1$ are measured in the lab. Even in the Thomson limit, when scattering is elastic in the electron rest frame, the two Doppler factors can differ and give $s\ne0$~\citep[eqs.~(3.19) and (3.22)]{Emritte2016SZ}.

The relative flux and the aberration Jacobian give $(1-\beta\mu)\,\diff\mu=\diff\mu_0^\ast/[\gamma(\gamma+p\mu_0^\ast)^3]$~\citep[eq.~(5.3)]{Hoey2026Kompaneets}. The same angular weight $(1+\beta\mu_0^\ast)^{-3}$ appears in the thermal Sunyaev--Zeldovich effect in the Thomson limit~\citep{Rephaeli1995,Shimon2004}.
Let $\phi^\ast$ be the azimuth of the scattered photon about the incident direction $\hat{\boldsymbol n}_0^\ast$, measured from the plane containing $\hat{\boldsymbol z}$ and $\hat{\boldsymbol n}_0^\ast$. Then
$\mu_1^\ast=\mu_0^\ast\mu_{01}^\ast
 +\sqrt{1-(\mu_0^\ast)^2}\sqrt{1-(\mu_{01}^\ast)^2}\cos\phi^\ast$,
and with $a_i=\gamma+p\mu_i^\ast$ and $\omega=\omega_0/a_0$, the three angular integrals in \eqn{eq:csFixedMoments} thus are
\begin{equation}
 \Sigma_m(\omega_0,p)=\frac{1}{2\gamma}
 \int_{-1}^1\!\frac{\diff\mu_0^\ast}{(\gamma+p\mu_0^\ast)^3}
 \int_{-1}^1\!\diff\mu_{01}^\ast\,
 \frac{1}{\sigma_{\rm T}}\frac{\diff\sigma_{\rm KN}(\omega,\wk)}{\diff\mu_{01}^\ast}
 \int_0^{2\pi}\!\frac{\diff\phi^\ast}{2\pi}\,s^m .
 \label{eq:labMoment}
\end{equation}
At fixed $\mu_0^\ast$ and $\mu_{01}^\ast$, only $s^m$ depends on $\phi^\ast$. The factor $1/(2\pi)$ accounts for the azimuthal integration already included in \eqn{eq:cbKN}.

\subsubsection{The zeroth and first moments and the return boost}
\label{ds:sec:momentBoosts}
On angular averages the subscript denotes the variable of integration. The cosine averages to zero, giving $\langle\mu_1^\ast\rangle_{\phi^\ast}=\mu_0^\ast\mu_{01}^\ast$. With $\sst=-\omega\wk/(1+\omega\wk)$, \eqn{eq:labShift} thus gives
\begin{equation}
 \left\langle s\right\rangle_{\phi^\ast}
 \equiv\int_0^{2\pi}\!\frac{\diff\phi^\ast}{2\pi}\,s
 =-\frac{(\omega_0+p\mu_0^\ast)\wk}{a_0+\omega_0\wk}
 =\left(1+\frac{p\mu_0^\ast}{\omega_0}\right)\sst .
 \label{ds:eq:firstCone}
\end{equation}
The prefactor is independent of $\mu_{01}^\ast$. The scattering integral therefore gives $S_1(D\omega_0)$, where $D=(\gamma+p\mu_0^\ast)^{-1}$. For the dipole we use $S_1(D\omega_0)/\omega_0=D\,S_1(D\omega_0)/(D\omega_0)$. More generally, for each rest-frame multipole $\ell$ we include the factor $D^\ell$ in the \textit{return boost} to the lab-frame monopole (i.e.,~$\ell\to0$),
\begin{equation}
 \retboost_\ell f(\omega_0)=
 \frac{1}{2\gamma}\int_{-1}^1\!\frac{P_\ell(\vstar)}{(\gamma+p\vstar)^{3+\ell}}
 f\!\left(\frac{\omega_0}{\gamma+p\vstar}\right)\diff\vstar
 {}\equiv\frac{{}^{-1-\ell}\weightedboost^{\,0}_{0\ell}(-p,\omega_0)}
 {\gamma\sqrt{2\ell+1}}\,f(\omega_0) ,
 \label{ds:eq:momentBoostDef}
\end{equation}
where ${}^d\weightedboost^{\,0}_{0\ell}$ is the standard boost operator with Doppler weight $d$~\citep{ChlubaBO25} (see appendix~\ref{ds:app:boostAnalytic} and \ref{ds:app:operators}).
With $\vstar=\mu_0^\ast$, $P_0=1$ and $P_1(\vstar)=\vstar$ we directly obtain
\begin{equation}
 \boxed{\displaystyle \Sigma_0=\retboost_0 S_0,\qquad
 \Sigma_1=\retboost_0 S_1+p\,\retboost_1[S_1/\omega_0].}
 \label{ds:eq:twoFirst}
\end{equation}
In the Thomson limit $S_1\to0$ and $S_1/\omega_0\to-1$, leaving only the dipole in $\Sigma_1$.
\endgroup
\newpage

\begingroup
\setlength{\abovedisplayskip}{6pt plus 1pt minus 2pt}
\setlength{\belowdisplayskip}{6pt plus 1pt minus 2pt}
\setlength{\abovedisplayshortskip}{2pt}
\setlength{\belowdisplayshortskip}{3pt}
\subsubsection{Higher moments from direct frequency shifts}
\label{ds:sec:directShifts}
For the second moment the azimuthal variance also contributes, since $\langle\cos^2\phi^\ast\rangle_{\phi^\ast}=1/2$. To retain this dependence at every order, we separate the recoil $\sst$ from the Doppler shift $\Delta$ in \eqn{eq:labShift},
\begin{equation}
 s=\sst+(1+\sst)\Delta,\qquad
 \Delta=\frac{a_1-a_0}{a_0},\qquad
 \omega=\frac{\omega_0}{a_0}.
 \label{ds:eq:directSplit}
\end{equation}
In sections~\ref{ds:sec:pair} and~\ref{ds:sec:direction} we first average \eqn{eq:labMoment} over $\mu_0^\ast$ and $\phi^\ast$ at fixed scattering angle. The remaining integral over $\mu_{01}^\ast$ gives the input spectrum $R_\ell^{(m)}$ for multipole $\ell$ of the $m$th moment. We absorb a factor of $\omega_0^{-\ell}$ into this spectrum, as for the dipole in \eqn{ds:eq:twoFirst}. By \eqn{ds:eq:directInputs}, we encounter the polynomials
\begin{equation}
 R_0^{(m)}(\omega_0)=S_m(\omega_0),\qquad
 R_{m-\ell}^{(m)}(\omega_0)=\omega_0^{2\ell-m} R_\ell^{(m)}(\omega_0),\qquad 0\leq \ell\leq\lfloor m/2\rfloor .
 \label{ds:eq:inputSymmetry}
\end{equation}
The floor $\lfloor x\rfloor$ rounds $x$ down to an integer and the ceiling $\lceil x\rceil$ rounds it up. For example, $\lfloor 5/2\rfloor=2$ and $\lceil 5/2\rceil=3$. Collecting the terms at fixed $\ell$ in eqs.~\eqref{ds:eq:angularCoefficients}--\eqref{ds:eq:directInputs} of appendix~\ref{ds:app:direct} gives the lab-frame moment for any integer $m\geq0$,
\begin{equation}
 \boxed{\displaystyle
 \Sigma_m(\omega_0,p)=\sum_{\ell=0}^m\binom{m}{\ell} p^\ell\,\retboost_\ell \, R_\ell^{(m)}(\omega_0).}
 \label{ds:eq:allFixed}
\end{equation}
At fixed $p$, the same operator $\retboost_\ell$ returns multipole $\ell$ to the monopole for every moment $m\geq \ell$. We can therefore generate $\retboost_0,\ldots,\retboost_M$ once (see appendix~\ref{ds:app:operators}) and apply them to the corresponding $R_\ell^{(m)}$ for all moments up to order $M$, thereby greatly simplifying matters.

Equation~\eqref{ds:eq:directInputs} gives the explicit solution for $R_\ell^{(m)}$ as a finite sum over the rest-frame moments $S_{m-b}(\omega_0)$. Each $R_\ell^{(m)}$ starts at order $\omega_0^{\max(0,m-2\ell)}$ or higher. By \eqn{ds:eq:inputSymmetry} we need the recurrence only for $1\leq \ell\leq\lfloor m/2\rfloor$, where both inputs are divisible by $\omega_0$. With $\boost_{\omega_0}=-\omega_0\partial_{\omega_0}$, \eqn{ds:eq:inputLadder} gives
\begin{equation}
 R_\ell^{(m)}=\frac{R_{\ell-1}^{(m)}}{\omega_0}
 +\frac{m-2\ell+1}{2\ell+2-\boost_{\omega_0}}
 \left[\frac{R_{\ell-1}^{(m)}+R_{\ell-1}^{(m-1)}}{\omega_0}\right].
 \label{ds:eq:directRec}
\end{equation}
Dividing by $\omega_0$ first lowers $\omega_0^{n+1}$ to $\omega_0^n$. The inverse operator then divides its coefficient by $2\ell+2+n$. Thus, writing $R_\ell^{(m)}=\sum_{n\geq0}r_{\ell,n}^{(m)}\omega_0^n$ and using $r_{0,n}^{(m)}=C_n^{(m)}$ from \eqn{eq:restShiftTaylor}, we find
\[
 r_{\ell,n}^{(m)}=\frac{(m+n+3)r_{\ell-1,n+1}^{(m)}+(m-2\ell+1)r_{\ell-1,n+1}^{(m-1)}}{2\ell+n+2}.
\]
For $m=2$, \eqn{ds:eq:inputSymmetry} gives $R_0^{(2)}=S_2$ and $R_2^{(2)}=S_2/\omega_0^2$. Only the dipole requires a recurrence step. With \eqn{eq:restExamples}, $\boost_{\omega_0}\,1=0$ and $\boost_{\omega_0}\,\omega_0=-\omega_0$, we obtain
\[
 \begin{aligned}
 R_1^{(2)}
 &=\frac{S_2}{\omega_0}+\frac{1}{4-\boost_{\omega_0}}\left[\frac{S_2+S_1}{\omega_0}\right]
 =\frac75\omega_0+\frac{1}{4-\boost_{\omega_0}}\left[-1+\frac{28}{5}\omega_0\right]+\mathcal O(\omega_0^2)\\[3pt]
 &=\frac75\omega_0+\left[-\frac{1}{4+0}+\frac{28}{5}\cdot\frac{\omega_0}{4+1}\right]+\mathcal O(\omega_0^2)
 =-\frac14+\frac{63}{25}\omega_0+\mathcal O(\omega_0^2).
 \end{aligned}
\]
Appendix~\ref{ds:app:inputList} gives further examples of $R_\ell^{(m)}$ up to $m=6$. For the second moment we obtain
\begin{equation}
 \boxed{\displaystyle
 \Sigma_2=\retboost_0 S_2+2p\,\retboost_1\!
 \left[\frac{S_2}{\omega_0}+\frac{1}{4-\boost_{\omega_0}}\left(\frac{S_2+S_1}{\omega_0}\right)\right]
 +p^2\retboost_2\!\left[\frac{S_2}{\omega_0^2}\right].}
 \label{ds:eq:directSecond}
\end{equation}
For $\omega_0\to0$, we then have $R_0^{(2)}\to 0$, $R_1^{(2)}\to -1/4$ and $R_2^{(2)}\to 7/5$. The dipole and quadrupole return boosts then give $\Sigma_2(0,p)=\tfrac23p^2+\tfrac{14}{5}p^4$ (see section~\ref{ds:sec:fixedExpansions}).
\endgroup
\newpage

\begingroup
\setlength{\abovedisplayskip}{4pt plus 1pt minus 2pt}
\setlength{\belowdisplayskip}{4pt plus 1pt minus 2pt}
\setlength{\abovedisplayshortskip}{1pt}
\setlength{\belowdisplayshortskip}{2pt}
\subsection{Generating all moments from the total cross section}
\label{ds:sec:rateOnly}
Equations~\eqref{ds:eq:allFixed} and~\eqref{ds:eq:directRec} use the moments $S_m$ directly. Alternatively, we can start with just the Klein--Nishina total cross section $S_0$. Writing $\boost=\boost_{\omega_0}$, we see that every $I_m(-\boost)$ in \eqn{eq:restShiftExact} acts on the same function $(1+\omega_0)^{-1}$. Thus
\begin{equation}
 S_m=\frac{I_m(-\boost)}{I_0(-\boost)}\,S_0,\qquad
 \Sigma_1=\left(\retboost_0+p\,\retboost_1\,\omega_0^{-1}\right)
           \frac{I_1(-\boost)}{I_0(-\boost)}\,S_0 .
 \label{ds:eq:restRatio}
\end{equation}
In the dipole term the operator on the right first generates $S_1$, which we divide by $\omega_0$ before applying $\retboost_1$.
Similarly, we now show how to generate every unstimulated moment $\Sigma_m$ directly from the lab-frame total cross section $\Sigma_0(\omega_0,p)$.

Write $Q_\ell^{(m)}=p^\ell\retboost_\ell R_\ell^{(m)}$ for the contributions to \eqn{ds:eq:allFixed} and $q_0^{(m)}=I_m(-\boost)/I_0(-\boost)$. By \eqn{ds:eq:twoFirst}, this means $\Sigma_0(\omega_0,p)=\retboost_0 S_0$. Since $\retboost_0$ averages frequency dilations, it commutes with $q_0^{(m)}$ [see \eqn{ds:eq:monopolePower}]. Thus
\[
  \begin{aligned}
 q_0^{(m)}\Sigma_0(\omega_0,0)&=q_0^{(m)}S_0=S_m=\Sigma_m(\omega_0,0),\\
 q_0^{(m)}\Sigma_0(\omega_0,p)&=q_0^{(m)}\retboost_0 S_0=\retboost_0 S_m=Q_0^{(m)} .
 \end{aligned}
\]
Dividing \eqn{ds:eq:combined} by $p^2$ gives the operator $\momint^{-1}g=p^{-2}\partial_p(p\gamma g)$ at fixed $\omega_0$. For $p\gamma g\to0$ as $p\to0$, \eqn{eq:anglePower} with $a=3$ and $p'=pt$ gives its inverse,
\[
 \momint f(\omega_0,p)\equiv
 \frac{p^2}{\gamma}\,(3+p\partial_p)^{-1}f(\omega_0,p)
 =\frac{1}{p\gamma}\int_0^p p'^2 f(\omega_0,p')\,\diff p',
 \qquad \momint\,1=\frac{p^2}{3\gamma}.
\]
The boundary condition holds for $g=Q_\ell^{(m)}$. Thus \eqn{ds:eq:combined} gives, for $1\leq\ell\leq m$,
\begin{equation}
 Q_\ell^{(m)}=-\frac{\momint}{\omega_0}
 \left[(m+2-\boost)Q_{\ell-1}^{(m)}
       +(m-2\ell+1)Q_{\ell-1}^{(m-1)}\right].
 \label{ds:eq:momentumLadder}
\end{equation}
Since $\momint$ commutes with $\boost$, we can factor out the momentum integrals and powers of $\omega_0$,
\[
 Q_\ell^{(m)}=\left(-\frac{\momint}{\omega_0}\right)^\ell q_\ell^{(m)}(\boost)\,\Sigma_0,
 \qquad \boost\,\omega_0^{1-\ell}=\omega_0^{1-\ell}(\boost+\ell-1).
\]
Moving $\boost$ past $\omega_0^{1-\ell}$ in \eqn{ds:eq:momentumLadder} gives the recurrence. With $k=-\boost$, we obtain the monopole operator from \eqn{eq:restShiftProduct} and find
\bsub
\begin{empheq}[box=\momentbox]{align}
 q_0^{(m)}&=\frac{2\,k^{\underline{m}}}{(m+2)!}
 \left[1+\frac{m\big[(m-1)k^2+(5m+7)k+6m+14\big]}
 {(k^2+k+2)(k^2+7k+8)}\right],
 \label{ds:eq:explicitMonopole}\\[3pt]
 q_\ell^{(m)}&=(m+3-\ell-\boost)\,q_{\ell-1}^{(m)}
              +(m-2\ell+1)\,q_{\ell-1}^{(m-1)},\quad 1\leq\ell\leq m .
 \label{ds:eq:qRate}
\end{empheq}
\esub
Here $k^{\underline m}=\prod_{a=0}^{m-1}(k-a)$ is the falling factorial. All orders share the same denominator, whose inverse need only act once on $\Sigma_0$. Substitution into \eqn{ds:eq:allFixed} gives
\bsub
\begin{equation}
 \boxed{\displaystyle
 \Sigma_m(\omega_0,p)=
 \left[\sum_{\ell=0}^{m}\binom{m}{\ell}
 \left(-\frac{\momint}{\omega_0}\right)^\ell q_\ell^{(m)}(\boost)\right]\Sigma_0(\omega_0,p) .}
 \label{ds:eq:ratePolynomial}
\end{equation}
For $m=2$ we have $q_1^{(2)}=(4-\boost)q_0^{(2)}+q_0^{(1)}$. The term proportional to $q_0^{(1)}$ cancels in $q_2^{(2)}=(3-\boost)q_1^{(2)}-q_1^{(1)}=(3-\boost)_2\,q_0^{(2)}$, where $(x)_k=x(x+1)\cdots(x+k-1)$ denotes the rising factorial and $(x)_0=1$. The first two moments therefore read
\begin{equation}
 \begin{aligned}
 \Sigma_1&=\left[1-\frac{\momint}{\omega_0}(3-\boost)\right]q_0^{(1)}\,\Sigma_0,\\
 \Sigma_2&=\left\{\left[1-\frac{2\momint}{\omega_0}(4-\boost)
 +\frac{\momint^{\,2}}{\omega_0^2}(3-\boost)(4-\boost)\right]q_0^{(2)}
 -\frac{2\momint}{\omega_0}q_0^{(1)}\right\}\Sigma_0 .
 \end{aligned}
 \label{ds:eq:fixedExamples}
\end{equation}
\esub
The operators act from right to left on $\Sigma_0(\omega_0,p)$ generating the higher moments from the zeroth moment. Appendix~\ref{ds:app:monopolePolynomials} gives $\Sigma_m=\widehat M_m\Sigma_0$ explicitly through $m=6$.\par
\endgroup
\newpage

\begingroup
\setlength{\abovedisplayskip}{6pt plus 1pt minus 2pt}
\setlength{\belowdisplayskip}{6pt plus 1pt minus 2pt}
\setlength{\abovedisplayshortskip}{2pt}
\setlength{\belowdisplayshortskip}{3pt}
\subsection{Thermally averaged moments}
\label{ds:sec:thermalMoments}
\begingroup
Equations~\eqref{ds:eq:allFixed} and~\eqref{ds:eq:ratePolynomial} give all unstimulated moments at fixed electron momentum~$p$. We now average them over a non-degenerate electron distribution in thermal equilibrium (see refs.~\citep{1988JQSRT..40..577S,Nagirner1994} for $m=0,1$). For Maxwell--J\"uttner electrons at $\The=\kB\Te/(\mc)$ we define
\begin{equation}
 \langle X\rangle_{\rm e}\equiv
 \frac{\displaystyle\int_0^\infty p^2\,\mathrm e^{-\gamma/\The}X(p)\,\diff p}
 {\The K_2(1/\The)},\qquad
 \langle\Sigma_m\rangle_{\rm e}\equiv\langle\Sigma_m(\omega_0,p)\rangle_{\rm e},
 \label{ds:eq:thermalShiftDef}
\end{equation}
where $K_\nu$ is the modified Bessel function of the second kind. Let $q_{\rm e}=\omega_0/\The$ and $u_{\rm e}=\omega_1/\The$. Since $s=(u_{\rm e}-q_{\rm e})/q_{\rm e}$ is independent of $p$ at fixed frequencies, we can average the kernel in \eqn{eq:csFixedMoments} first. With $\diff\omega_1=\The\,\diff u_{\rm e}$ we then obtain
\[
 \begin{aligned}
 \langle\Sigma_m\rangle_{\rm e}
 =\int_0^\infty\!s^m\,\mathcal P_{\Te}(q_{\rm e}\to u_{\rm e})\,\diff u_{\rm e}
 =\Sigma_m(q_{\rm e};\Te),\quad
 \mathcal P_{\Te}(q_{\rm e}\to u_{\rm e})
 &\equiv \The\,\big\langle\mathcal P(\omega_0\to\omega_1\mid p)\big\rangle_{\rm e}.
 \end{aligned}
\]
The subscript $\Te$ on $\mathcal P_{\Te}$ specifies the temperature of the electron distribution in \eqn{ds:eq:thermalShiftDef}, independently of the choice of frequency units. When linearising about $\Te=\Tg$, we use $\mathcal P_{\Tg}(q\to u)$ with $q=h\nu/(\kB\Tg)$ and $u=h\nu^\prime/(\kB\Tg)$.

\subsubsection{Thermal average of the return boost}
\label{ds:sec:thermalReturnBoost}
By \eqn{ds:eq:twoFirst}, the only boost needed for the total cross section is $\retboost_0$. More generally, the polynomials $R_\ell^{(m)}$ in \eqn{ds:eq:allFixed} are independent of $p$. Averaging the return boosts in Eq.~\eqref{ds:eq:thermalAngle} as in section~\ref{ds:sec:thermalAverage} therefore gives
\begin{equation}
 \langle\retboost_0\rangle_{\rm e}=\widehat H_0,\qquad
 \left\langle p^\ell\retboost_\ell\right\rangle_{\rm e}
 =(-\The)^\ell(\ell+3-\boost)_\ell\,\widehat H_\ell .
 \label{ds:eq:thermalReturn}
\end{equation}
With $\boost=-\omega_0\partial_{\omega_0}$ and $D^{-\boost}f(\omega_0)=f(D\omega_0)$, the integral representation of $K_\nu$~\citep[eq.~(9.6.24)]{Stegun1972} yields\footnote{A similar identity was also found by Adrien Cristian and Boris Bolliet while studying the properties of the Doppler operators during the summer of 2026.}
\begin{equation}
 \widehat H_\ell(\The)
 =\frac{1}{2K_2(1/\The)}
 \int_0^\infty D^{1+\ell-\boost}\,\mathrm e^{-(D+D^{-1})/(2\The)}\,\diff D
 =\frac{K_{\ell+2-\boost}(1/\The)}{K_2(1/\The)} .
 \label{ds:eq:thermalShiftB}
\end{equation}
Thus $\widehat H_\ell\,\omega_0^n=H_{n+\ell}\,\omega_0^n$, where $H_n=K_{n+2}(1/\The)/K_2(1/\The)$ obeys \eqn{ds:eq:cbHrec}. Inserting \eqn{ds:eq:thermalReturn} into \eqn{ds:eq:allFixed} gives
\begin{equation}
 \langle\Sigma_m\rangle_{\rm e}=\sum_{\ell=0}^m\binom{m}{\ell}(-\The)^\ell
 (\ell+3-\boost)_\ell\,\widehat H_\ell\,R_\ell^{(m)}(\omega_0).
 \label{ds:eq:allThermal}
\end{equation}
Since $R_\ell^{(m)}=\mathcal O(\omega_0^{\max(0,m-2\ell)})$, only moments with $m\leq2N$ contribute through order $\The^N$ at fixed $q_{\rm e}$.

\subsubsection{Moments from the thermally averaged cross section}
\label{ds:sec:thermalRateOnly}
Starting from \eqn{ds:eq:ratePolynomial}, we need only $\widehat H_0$. At fixed $\omega_0$, the definition of $\momint$ gives $\partial_p(p\gamma\,\momint f)=p^2 f$. Using $p\,\mathrm e^{-\gamma/\The}=-\The\gamma\,\partial_p\mathrm e^{-\gamma/\The}$ and integrating by parts, we find
\[
 \int_0^\infty\!p^2\,\mathrm e^{-\gamma/\The}\momint f\,\diff p
 =-\The\int_0^\infty\!(p\gamma\,\momint f)\,\partial_p\mathrm e^{-\gamma/\The}\,\diff p
 =\The\int_0^\infty\!p^2\,\mathrm e^{-\gamma/\The}f\,\diff p .
\]
The boundary term vanishes since $p\gamma\,\momint f$ vanishes at $p=0$ and the exponential suppresses the large-$p$ tail. Normalising as in \eqn{ds:eq:thermalShiftDef} and iterating gives
\[
 \langle\momint f\rangle_{\rm e}=\The\langle f\rangle_{\rm e},
 \qquad
 \langle\momint^{\,\ell}f\rangle_{\rm e}=\The^\ell\langle f\rangle_{\rm e}.
\]
Because $\langle\,\cdot\,\rangle_{\rm e}$ commutes with $\boost$, we can greatly simplify subsequent derivations.
\newpage

\indent Using the preceding results, we can therefore replace $\momint$ by $\The$ in \eqn{ds:eq:ratePolynomial} and apply the resulting polynomial to the thermally averaged total cross section,
\begin{equation}
 \boxed{\displaystyle
 \langle\Sigma_m\rangle_{\rm e}=
 \left[\sum_{\ell=0}^{m}\binom{m}{\ell}
 \left(-\frac{\The}{\omega_0}\right)^\ell q_\ell^{(m)}(\boost)\right]
 \langle\Sigma_0\rangle_{\rm e},\qquad
 \langle\Sigma_0\rangle_{\rm e}=\widehat H_0\,S_0 .}
 \label{ds:eq:thermalLadder}
\end{equation}
\noindent Remarkably, \emph{only the zeroth moment calculation requires extra work for the thermal averaging}. Once $\langle\Sigma_0\rangle_{\rm e}$ is known, the finite sum in \eqn{ds:eq:thermalLadder} generates every higher unstimulated moment by applying the frequency operators $q_\ell^{(m)}(\boost)$ with weights $\binom{m}{\ell}(-\The/\omega_0)^\ell$. This result is formally exact, without an extra expansion in $\The$.

For example, averaging \eqn{ds:eq:fixedExamples} gives the first two moments,
\begin{equation}
 \begin{aligned}
 \langle\Sigma_1\rangle_{\rm e}&=\left[1-\frac{\The}{\omega_0}(3-\boost)\right]q_0^{(1)}\,\langle\Sigma_0\rangle_{\rm e},\\
 \langle\Sigma_2\rangle_{\rm e}&=\left\{\left[1-\frac{2\The}{\omega_0}(4-\boost)
 +\frac{\The^2}{\omega_0^2}(3-\boost)(4-\boost)\right]q_0^{(2)}
 -\frac{2\The}{\omega_0}q_0^{(1)}\right\}\langle\Sigma_0\rangle_{\rm e} .
 \end{aligned}
 \label{ds:eq:thermalExamples}
\end{equation}
As in section~\ref{ds:sec:rateOnly}, we use $q_0^{(m)}S_0=S_m$. Since $q_0^{(m)}$ and $\widehat H_0$ are both functions of $\boost$, they commute and we obtain
\begin{equation}
 \boxed{q_0^{(m)}\langle\Sigma_0\rangle_{\rm e}
 =q_0^{(m)}\widehat H_0 S_0
 =\widehat H_0 S_m
 =\langle Q_0^{(m)}\rangle_{\rm e}.}
 \label{ds:eq:thermalMonopole}
\end{equation}
Thus \emph{a single thermal return boost $\widehat H_0$ suffices for all unstimulated moments}. It gives the monopole contribution at each order. The terms with $\ell>0$ in \eqn{ds:eq:thermalLadder} complete the lab-frame moment (see appendix~\ref{ds:app:monopolePolynomials}).
Equation~\eqref{ds:eq:explicitMonopole} gives $q_0^{(0)}=1$ and
\[
 \begin{aligned}
 q_0^{(1)}&=-\frac{\boost}{3}
 \left[1+\frac{4(5-3\boost)}{(\boost^2-\boost+2)(\boost^2-7\boost+8)}\right],\\[3pt]
 q_0^{(2)}&=\frac{\boost(\boost+1)}{12}
 \left[1+\frac{2(\boost^2-17\boost+26)}{(\boost^2-\boost+2)(\boost^2-7\boost+8)}\right].
 \end{aligned}
\]
For $\widehat\kappa_0=\boost(\boost-4)$, expanding \eqn{ds:eq:thermalShiftB} as in section~\ref{ds:sec:temperatureCoefficients} gives
\[
 \widehat H_0=1+\frac{\widehat\kappa_0}{2}\The
 +\frac{\widehat\kappa_0(\widehat\kappa_0-2)}{8}\The^2
 +\frac{\widehat\kappa_0(\widehat\kappa_0^2-8\widehat\kappa_0-3)}{48}\The^3
 +\mathcal O(\The^4).
\]
Applying these operators to the expansion of $S_0$ in \eqn{eq:cbKNTaylor} and using \eqn{ds:eq:thermalExamples}, we find the first three moments through order $\The^3$ at fixed $q_{\rm e}=\omega_0/\The$
\[
 \begin{aligned}
 \langle\Sigma_0\rangle_{\rm e}
 &\simeq 1-2q_{\rm e}\The-\left(5q_{\rm e}-\frac{26}{5}q_{\rm e}^2\right)\The^2
 -\left(\frac{15}{4}q_{\rm e}-\frac{156}{5}q_{\rm e}^2+\frac{133}{10}q_{\rm e}^3\right)\The^3,\\[4pt]
 \langle\Sigma_1\rangle_{\rm e}
 &\simeq (4-q_{\rm e})\The+\left(10-\frac{47}{2}q_{\rm e}+\frac{21}{5}q_{\rm e}^2\right)\The^2
 +\left(\frac{15}{2}-\frac{1023}{8}q_{\rm e}+\frac{567}{5}q_{\rm e}^2-\frac{147}{10}q_{\rm e}^3\right)\The^3,\\[4pt]
 \langle\Sigma_2\rangle_{\rm e}
 &\simeq 2\The+\left(47-\frac{126}{5}q_{\rm e}+\frac75 q_{\rm e}^2\right)\The^2
 +\left(\frac{1023}{4}-\frac{2604}{5}q_{\rm e}+161q_{\rm e}^2-\frac{44}{5}q_{\rm e}^3\right)\The^3.
 \end{aligned}
\]
\par\endgroup
\noindent For $m=1,2$, the linear terms give the Kompaneets limit~\citep{Kompa56,Hoey2026Kompaneets}. The quadratic terms agree with Itoh et al.~\citep[eqs.~(2.12)--(2.13)]{Itoh98} and Sarkar et al.~\citep[eqs.~(33b)--(33c)]{CSpack2019} (see section~\ref{ds:sec:ratios}).
Higher thermally averaged moments follow readily from \eqn{ds:eq:thermalLadder} by expressing the $q_\ell^{(m)}$ in terms of the monopole operators $q_0^{(j)}$ of \eqn{ds:eq:explicitMonopole} and regrouping the sum over $\ell$ as shown in appendix~\ref{ds:app:monopolePolynomials}.
\endgroup

\clearpage
\section{Stimulated moments}
\label{ds:sec:stimulated}
\begingroup
\setlength{\abovedisplayskip}{7pt plus 1pt minus 2pt}
\setlength{\belowdisplayskip}{7pt plus 1pt minus 2pt}
We now consider an isotropic blackbody at temperature $\Tg$ with photon occupation number $\nbb_q=1/(\mathrm e^q-1)$, with $q=h\nu/(\kB\Tg)$ and $u=h\nu^\prime/(\kB\Tg)$.
As in section~\ref{sec:kernelMoments}, we first consider electrons of fixed momentum $p=\gamma\beta$ with isotropically distributed velocities. Let $\omega_0=\Thg q$ and $\omega_1=\Thg u$, where $\Thg=\kB\Tg/(\mc)$. Weighting the vacuum kernel in \eqn{eq:csFixedMoments} by the blackbody stimulation factor $f_{qu}$, we define the stimulated kernel and its moments per unit Thomson depth for $m=0,1,\ldots$ by
\bsub
\begin{align}
 \mathcal P^\ast(\omega_0\to\omega_1\mid p,\Tg)
 &=f_{qu}\,\mathcal P(\omega_0\to\omega_1\mid p),\qquad
 f_{qu}=\frac{1+\nbb_u}{1+\nbb_q}
       =\frac{1-\mathrm e^{-q}}{1-\mathrm e^{-u}},\label{ds:eq:stimKernel}\\
 \Sigma_m^\ast(\omega_0,p;\Tg)
 &=\int_0^\infty s^m\,\mathcal P^\ast(\omega_0\to\omega_1\mid p,\Tg)\,\diff\omega_1,
 \qquad s=\frac{u-q}{q}.\label{ds:eq:stimFixed}
\end{align}
At fixed $\omega_0$ and $\omega_1$, $f_{qu}$ is independent of $p$. For thermal electrons with $\The=\kB\Te/(\mc)$ we use $q_{\rm e}=\omega_0/\The$ and $u_{\rm e}=\omega_1/\The$. Averaging over $p$ as in section~\ref{ds:sec:thermalMoments} gives
\begin{equation}
 \Sigma_m^\ast(q_{\rm e};\Te,\Tg)
 \equiv\langle\Sigma_m^\ast(\omega_0,p;\Tg)\rangle_{\rm e}
 =\int_0^\infty s^m f_{qu}\,\mathcal P_{\Te}(q_{\rm e}\to u_{\rm e})\,\diff u_{\rm e}.
 \label{ds:eq:stimThermalDef}
\end{equation}
\esub
Below we will denote integration against $\mathcal P_{\Te}(q_{\rm e}\to u_{\rm e})\,\diff u_{\rm e}$ at fixed $q$ by $\langle\,\cdot\,\rangle_q$, with $\langle1\rangle_q=\Sigma_0$. The occupation of the final state enhances the scattering rate by $1+\nbb_u$. Including the inverse process in the collision term linearised about $\Te=\Tg$ gives $1+\nbb_u-\mathrm e^{u-q}\nbb_u=f_{qu}$. The moments in \eqn{ds:eq:stimThermalDef} thus enter the Fokker--Planck description of repeated CS near equilibrium~\citep[eqs.~(5) and (12)]{Acharya2021}.

\subsection{Expansion of the blackbody stimulation factor}
\label{ds:sec:stimExpansion}
With $u=q(1+s)$ we obtain the scattered occupation number by a frequency shift at fixed $s$,
\begin{equation}
 \nbb_u=(1+s)^{-\boost_q}\nbb_q,\qquad
 \boost_q=-q\partial_q,\qquad G_q=\boost_q\nbb_q=q\nbb_q(1+\nbb_q).
 \label{ds:eq:stimDilation}
\end{equation}
Expanding in $s$ and using $G_q/(1+\nbb_q)=q\nbb_q$ gives~\citep[see also][eq.~(26)]{Acharya2021}
\bsub
\begin{align}
 f_{qu}&=1+q\nbb_q\sum_{j=1}^{\infty}
       \frac{(-s)^j}{j!}\,\frac{\mathcal G_j(q)}{G_q},\qquad |s|<1,\label{ds:eq:stimTaylor}\\
 \mathcal G_j(q)&=(-q)^j\partial_q^j\nbb_q
 =\left[\prod_{k=1}^{j-1}(\boost_q+k)\right]G_q,\qquad j\geq1.\label{ds:eq:stimProduct}
\end{align}
\esub
The first four corrections are
\[
 \begin{aligned}
 f_{qu}&=1-q\nbb_q\,s+\frac{q^2}{2}\nbb_q(1+2\nbb_q)\,s^2
 -\frac{q^2}{6}\nbb_q(q+6G_q)\,s^3\\
 &\quad+\frac{q^3}{24}\nbb_q(1+2\nbb_q)(q+12G_q)\,s^4+\mathcal O(s^5).
 \end{aligned}
\]
Each $s^j$ raises the moment index by $j$. With $R_{J+1}$ the Taylor remainder, we find at fixed $p$
\begin{equation}
 \Sigma_m^\ast=\Sigma_m+q\nbb_q\sum_{j=1}^{J}
 \frac{(-1)^j}{j!}\,\frac{\mathcal G_j(q)}{G_q}\,\Sigma_{m+j}
 +\int_0^\infty s^m R_{J+1}(q,s)\,\mathcal P(\omega_0\to\omega_1\mid p)\,\diff\omega_1 .
 \label{ds:eq:stimFixedSeries}
\end{equation}
The pole at $u=0$ limits convergence to $|s|<1$. For $|s|\leq\rho<1$ we can integrate term by term. Thermal electrons allow $s>1$, so we expand in $\The$.

In the Wien limit ($q,u\gg1$) both occupation numbers are negligible, so $f_{qu}\to1$ and $\Sigma_m^\ast\to\Sigma_m$. In the Rayleigh--Jeans limit ($q,u\ll1$), $f_{qu}\to q/u=1/(1+s)$ gives more weight to downscattering and less to upscattering. Since $s/(1+s)=1-1/(1+s)$, we obtain $\Sigma_m^\ast=\Sigma_{m-1}-\Sigma_{m-1}^\ast$ for $m\geq1$ (see section~\ref{ds:sec:stimMonopole} for $m=0$).

\newpage
\subsection{Planck derivatives and the frequency hierarchy}
\label{ds:sec:stimHierarchy}
We can evaluate the spectral functions in \eqn{ds:eq:stimProduct} in several ways. With $z=\mathrm e^{-q}$ we have $\nbb_q=z/(1-z)$ and $-\partial_q=z\partial_z$. Applying this derivative $j$ times to the geometric series for $\nbb_q$ gives the Eulerian polynomial representation~\citep{Chluba2012SZpack,chluba_spectro-spatial_2023-I},
\begin{equation}
 \mathcal G_j(q)=q^j\sum_{a=1}^{\infty}a^j z^a
 =\frac{q^j z}{(1-z)^{j+1}}
 \sum_{a=0}^{j-1}\left\langle\begin{matrix}j\\a\end{matrix}\right\rangle z^a ,
 \label{ds:eq:stimEulerian}
\end{equation}
where the angle brackets denote Eulerian numbers. Alternatively, expanding $(z\partial_z)^j$ in Stirling numbers of the second kind and using $z^\ell\partial_z^\ell\nbb_q=\ell!\,z^\ell/(1-z)^{\ell+1}$ gives a polynomial in the occupation number,
\begin{equation}
 \frac{\mathcal G_j(q)}{G_q}=q^{j-1}\sum_{\ell=1}^j
 \left\{\begin{matrix}j\\\ell\end{matrix}\right\}\ell!\,(\nbb_q)^{\ell-1}
 =\left(\frac{q}{1-\mathrm e^{-q}}\right)^{j-1}\sum_{a=0}^{j-1}
 \left\langle\begin{matrix}j\\a\end{matrix}\right\rangle\mathrm e^{-aq}.
 \label{ds:eq:stimStirling}
\end{equation}
The last form follows by dividing \eqn{ds:eq:stimEulerian} by $G_q=qz/(1-z)^2$ and avoids large powers of $\nbb_q$ at low frequencies.
For spectral distortions we can instead use the frequency hierarchy basis~\citep{chluba_spectro-spatial_2023-I}. The temperature shift $G_q$ and the usual $y$-distortion $Y_0$ generate all the required spectra by successive boosts,
\begin{equation}
 Y_0(q)=(\boost_q-3)G_q,\qquad
 Y_k(q)=\left(\frac{\boost_q}{4}\right)^kY_0(q),\qquad
 \mathcal G_{j+1}=(\boost_q+j)\mathcal G_j .
 \label{ds:eq:stimHierarchy}
\end{equation}
Since $\boost_q G_q=3G_q+Y_0$ and $\boost_qY_k=4Y_{k+1}$, we find
\begin{equation}
 \begin{aligned}
 \mathcal G_1&=G_q,\qquad \mathcal G_2=4G_q+Y_0,\\
 \mathcal G_3&=20G_q+6Y_0+4Y_1,\\
 \mathcal G_4&=120G_q+38Y_0+36Y_1+16Y_2,\\
 \mathcal G_5&=840G_q+272Y_0+296Y_1+208Y_2+64Y_3 .
 \end{aligned}
 \label{ds:eq:stimY}
\end{equation}
How many of these spectra do we need? We expand at fixed $q$ and $q_{\rm e}$ with $\omega_0=\The q_{\rm e}$. The leading Doppler shift is of order $\sqrt{\The}$ and odd in the electron velocity, while recoil is of order $\The$. After averaging, the moments of orders $2k-1$ and $2k$ thus both start at order $\The^k$ for $k\geq1$. At small $\The$ the contribution from $|s|>\rho$ for any fixed $0<\rho<1$ is exponentially suppressed by the Maxwell--J\"uttner distribution.

\subsection{Thermally averaged stimulated moments}
\label{ds:sec:stimExamples}
For brevity, we now also use $\Sigma_m$ and $\Sigma_m^\ast$ for the thermal moments. Averaging \eqn{ds:eq:stimFixedSeries} and collecting terms through order $\The^N$ gives, for $0\leq m\leq 2N$,
\begin{equation}
 \boxed{\displaystyle
 \Sigma_m^\ast(q_{\rm e};\Te,\Tg)=\Sigma_m+q\nbb_q
 \sum_{j=1}^{2N-m}\frac{(-1)^j}{j!}\,
 \frac{\mathcal G_j(q)}{G_q}\,\Sigma_{m+j}+\mathcal O(\The^{N+1}).}
 \label{ds:eq:stimThermal}
\end{equation}
In particular, $\Sigma_1^\ast$ requires all the vacuum moments from $\Sigma_1$ to $\Sigma_{2N}$. We can generate them from a single cross section by \eqn{ds:eq:thermalLadder}. Using the polynomials $\widehat M_m$ of \eqn{ds:eq:monopolePolynomial} with $X\rightarrow -1/q_{\rm e}$ throughout, we obtain
\begin{equation}
 \Sigma_m^\ast=\left[\widehat M_m+q\nbb_q
 \sum_{j=1}^{2N-m}\frac{(-1)^j}{j!}\,
 \frac{\mathcal G_j(q)}{G_q}\,\widehat M_{m+j}\right]
 \widehat H_0 S_0+\mathcal O(\The^{N+1}).
 \label{ds:eq:stimMonopole}
\end{equation}
Thus all stimulated moments follow from the same thermal return boost. Each $\widehat M_{m+j}$ acts on $\widehat H_0 S_0$ before we multiply by the corresponding Planck coefficient.

\subsubsection{The stimulated monopole in the Rayleigh--Jeans limit}
\label{ds:sec:stimMonopole}
Equation~\eqref{ds:eq:stimThermal} includes the zeroth moment in $s$, which we call the \textit{stimulated monopole} $\Sigma_0^\ast$. The Rayleigh--Jeans recurrence $\Sigma_m^\ast=\Sigma_{m-1}-\Sigma_{m-1}^\ast$ for $m\geq1$ (section~\ref{ds:sec:stimExpansion}) already requires $\Sigma_0^\ast$ at its first step, $m=1$. How do we determine it?

Let $t=\omega_1/\omega_0=1+s$ and denote integration over the vacuum kernel by $\langle\cdots\rangle$. In the Rayleigh--Jeans limit $f_{qu}\to1/t$, giving
\begin{equation}
 \Sigma_0^\ast=\left\langle t^{-1}\right\rangle\equiv\Sigma^{(-1)},\qquad
 \Sigma_1^\ast=\left\langle\frac{t-1}{t}\right\rangle
 =\Sigma_0-\Sigma_0^\ast .
 \label{ds:eq:rjInverse}
\end{equation}
The stimulated monopole is thus a negative moment of the frequency ratio. Its weight is regular at zero shift, where $t=1$. This extends the definition of the rate moments $\Sigma^{(r)}$ in section~\ref{ds:sec:rotationalSymmetry} to $r=-1$. The finite multipole sum in \eqn{ds:eq:pairPower} assumes $r$ is a non-negative integer.

As $q\to0$ at fixed $\Tg$, we also reach the Thomson limit, where $\Sigma_0\approx 1$. Hence, if we know the first stimulated moment, \eqn{ds:eq:rjInverse} immediately gives
\begin{equation}
 \boxed{\displaystyle\Sigma_0^\ast=\Sigma_0-\Sigma_1^\ast \approx 1-\Sigma_1^\ast.}
 \label{ds:eq:rjSeed}
\end{equation}
Either moment suffices to start the recurrence, at fixed $p$ or after thermal averaging.

Why is $\Sigma_0^\ast$ smaller than unity for moving electrons and does it remain positive? In the Thomson limit $t=a_1/a_0$, with $a_i=\gamma+p\mu_i^\ast$. Interchanging the two rays in \eqn{eq:labMoment} leaves the scattering angle unchanged, takes $t$ to $1/t$ and replaces the incident weight $a_0^{-3}$ by $a_0^{-3}t^{-3}$. Hence $\langle t^r\rangle=\langle t^{-3-r}\rangle$. Using $\langle t^{-3}\rangle=1$ and $\langle t^{-2}\rangle=\langle t^{-1}\rangle$, we find
\begin{equation}
 1-\Sigma_0^\ast
 =\frac12\left\langle (1-t^{-1})^2(1+t^{-1})\right\rangle\geq0 .
 \label{ds:eq:rjSign}
\end{equation}
For an electron at rest $t=1$ in every scattering, so $\Sigma_0^\ast=1$ and $\Sigma_1^\ast=0$, as expected.

\par\smallskip\noindent\textit{Connection with the thermal Sunyaev--Zeldovich effect.}
For thermal electrons scattering an initially Planckian radiation field, detailed balance and $\nbb_u(1+\nbb_q)=\mathrm e^{q-u}\nbb_q(1+\nbb_u)$ give the simplified kinetic equation~\citep[eqs.~(1) and (2)]{Acharya2021}
\begin{equation}
 \left.\frac{1}{\nbb_q}\frac{\partial n_q}{\partial\tau}\right|_{n=\nbb}
 =\left\langle (1+\nbb_u)
 \left[\mathrm e^{(u_{\rm e}-q_{\rm e})-(u-q)}-1\right]\right\rangle_q .
 \label{ds:eq:rjBalance}
\end{equation}
As $q\to0$ at fixed $t$, the exponent $x=(u_{\rm e}-q_{\rm e})-(u-q)=(\Tg/\Te-1)q(t-1)$ vanishes. With $\mathrm e^x-1\simeq x$ and $1+\nbb_u\simeq1/(qt)$, the weight tends to $(\Tg/\Te-1)(t-1)/t$, implying
\begin{equation}
 \lim_{q\to0}\left.\frac{1}{\nbb_q}\frac{\partial n_q}{\partial\tau}\right|_{n=\nbb}
 =-\left(1-\frac{\Tg}{\Te}\right)\Sigma_1^\ast
 =\left(1-\frac{\Tg}{\Te}\right)(\Sigma_0^\ast-1).
 \label{ds:eq:rjSignal}
\end{equation}
The signal vanishes at $\Te=\Tg$. For $\Te\gg\Tg$, $\Sigma_0^\ast-1$ directly gives the fractional Rayleigh--Jeans decrement per unit Thomson depth.

To obtain the relativistic corrections, we use $f_{qu}\to(1+s)^{-1}$ in \eqn{ds:eq:stimThermal}. The coefficients alternate in sign, giving $\Sigma_0^\ast-1=-\Sigma_1^\ast=\sum_{j=1}^{2N}(-1)^j\Sigma_j+\mathcal O(\The^{N+1})$. For example, at leading order $-\Sigma_1+\Sigma_2=(-4+2)\The=-2\The$. Using the first ten vacuum moments from \eqn{ds:eq:thermalLadder} in the limit $q_{\rm e}\to0$, we find
\begin{equation}
 \Sigma_0^\ast-1=-\Sigma_1^\ast=-2\The\left[1-\frac{17}{10}\The+\frac{123}{40}\The^2
 -\frac{1989}{280}\The^3+\frac{14403}{640}\The^4\right]+\mathcal O(\The^6).
 \label{ds:eq:rjSeries}
\end{equation}
This reproduces the Rayleigh--Jeans expansion of Itoh et al.~\citep[eq.~(3.1)]{Itoh98}, showing the direct connection to stimulated scattering effects.

\newpage
\subsubsection{The stimulated monopole and the first four moments}
\label{ds:sec:stimFirstSecond}
\setlength{\abovedisplayskip}{7pt plus 1pt minus 2pt}
\setlength{\belowdisplayskip}{7pt plus 1pt minus 2pt}
We first keep $\Te$ and $\Tg$ independent. Setting $N=2$ in \eqn{ds:eq:stimThermal} and using the frequency hierarchy basis in \eqn{ds:eq:stimY}, we obtain
\bsub
\begin{align}
 \Sigma_0^\ast&=\Sigma_0-q\nbb_q\left[\Sigma_1
 -\frac{4+Y_0/G_q}{2}\,\Sigma_2
 +\frac{20+6Y_0/G_q+4Y_1/G_q}{6}\,\Sigma_3\right.\nonumber\\
 &\qquad\qquad\qquad\left.{}-\frac{120+38Y_0/G_q+36Y_1/G_q+16Y_2/G_q}{24}\,\Sigma_4\right]
 +\mathcal O(\The^3),\label{ds:eq:stimZeroSum}\\
 \Sigma_1^\ast&=\Sigma_1-q\nbb_q\left[\Sigma_2
 -\frac{4+Y_0/G_q}{2}\,\Sigma_3
 +\frac{20+6Y_0/G_q+4Y_1/G_q}{6}\,\Sigma_4\right]+\mathcal O(\The^3),\label{ds:eq:stimFirstSum}\\
 \Sigma_2^\ast&=\Sigma_2-q\nbb_q\left[\Sigma_3
 -\frac{4+Y_0/G_q}{2}\,\Sigma_4\right]+\mathcal O(\The^3),\label{ds:eq:stimSecondSum}\\
 \Sigma_3^\ast&=\Sigma_3-q\nbb_q\,\Sigma_4+\mathcal O(\The^3),\label{ds:eq:stimThirdSum}\\
 \Sigma_4^\ast&=\Sigma_4+\mathcal O(\The^3).\label{ds:eq:stimFourthSum}
\end{align}
\esub
Section~\ref{ds:sec:thermalRateOnly} gives $\Sigma_0$, $\Sigma_1$ and $\Sigma_2$. For the remaining two vacuum moments, \eqn{ds:eq:thermalFactorisation} with $I_2(2)=7/5$ gives
\[
 \Sigma_3=\frac{42}{5}(6-q_{\rm e})\The^2+\mathcal O(\The^3),\qquad
 \Sigma_4=\frac{84}{5}\The^2+\mathcal O(\The^3).
\]
Substituting $q_{\rm e}=q\,\Thg/\The$ in \eqn{ds:eq:stimZeroSum}--\eqref{ds:eq:stimFourthSum} and retaining terms through second order in $\The$ and $\Thg$ at fixed $q$, we obtain
\bsub
 \label{ds:eq:stimzeroFourthGeneral}
\begin{align}
 \Sigma_0^\ast&\simeq 1+q\nbb_q\frac{Y_0}{G_q}\,\The-q(2-q\nbb_q)\,\Thg
 -q\nbb_q\left(\frac{3}{10}\frac{Y_0}{G_q}+\frac{84}{10}\frac{Y_1}{G_q}
 -\frac{112}{10}\frac{Y_2}{G_q}\right)\The^2\nonumber\\
 &\qquad\quad{}-q\left[5-q\nbb_q\left(\frac{11}{10}-\frac{42}{10}\frac{Y_0}{G_q}
 +\frac{56}{10}\frac{Y_1}{G_q}\right)\right]\Thg\The\nonumber\\
 &\qquad\qquad\qquad{}+q^2\left[\frac{26}{5}-\frac16q\nbb_q\left(\frac{42}{5}-\frac{21}{5}\frac{Y_0}{G_q}\right)\right]\Thg^2
 ,\label{ds:eq:stimZeroGeneral}\\[4pt]
 \Sigma_1^\ast&\simeq (4-2q\nbb_q)\,\The-q\,\Thg
 +2\left[5-q\nbb_q\left(\frac{11}{10}-\frac{42}{10}\frac{Y_0}{G_q}
 +\frac{56}{10}\frac{Y_1}{G_q}\right)\right]\The^2\nonumber\\
 &\qquad\quad{}-q\left[\frac{47}{2}-q\nbb_q\left(\frac{42}{5}-\frac{21}{5}\frac{Y_0}{G_q}\right)\right]\Thg\The
 +\frac75q^2(3-q\nbb_q)\,\Thg^2
 ,\label{ds:eq:stimFirstGeneral}\\[4pt]
 \Sigma_2^\ast&\simeq 2\The
 +2\left[\frac{47}{2}-\frac{21}{5}q\nbb_q\left(2-\frac{Y_0}{G_q}\right)\right]\The^2
 -\frac{42}{5}q(3-q\nbb_q)\,\Thg\The
 +\frac75q^2\,\Thg^2,\label{ds:eq:stimSecondGeneral}\\[4pt]
 \Sigma_3^\ast&\simeq \frac{84}{5}(3-q\nbb_q)\,\The^2
 -\frac{42}{5}q\,\Thg\The,
\qquad \Sigma_4^\ast\simeq \frac{84}{5}\The^2.
 \label{ds:eq:stimThirdFourthGeneral} 
\end{align}
\esub
For $0\leq m\leq3$ and $j=0,1$, the coefficient of $\Thg\The^j$ in $\Sigma_m^\ast$ equals $-q/2$ times that of $\The^{j+1}$ in $\Sigma_{m+1}^\ast$.
In the Rayleigh--Jeans limit, $q_{\rm e}\to0$, $q\nbb_q\to1$ and $Y_k/G_q\to-2/4^k$. Equations~\eqref{ds:eq:stimZeroGeneral} and~\eqref{ds:eq:stimFirstGeneral} reduce to
\bealf{
\label{eq:stim_reduction}
 \Sigma_0^\ast=1-2\The+\frac{17}{5}\The^2-\frac{123}{20}\The^3+\mathcal O(\The^4),\qquad
 \Sigma_1^\ast=2\The-\frac{17}{5}\The^2+\frac{123}{20}\The^3+\mathcal O(\The^4).
}
The temperature corrections cancel in the sum, as required by \eqn{ds:eq:rjSeed}. Up-scattering by Doppler boost is slowed to $\Sigma_1^\ast\simeq 2\The$ versus $\Sigma_1\simeq 4\The$ for the vacuum case \citep{Chluba2008d}.
Beyond the Rayleigh--Jeans regime, significant frequency-dependence is present. These terms are all required to ensure a final Bose spectrum is reached in the limit of many scatterings.

\newpage
\addtocontents{toc}{\protect\setlength{\protect\cftbeforesecskip}{3pt}\protect\setlength{\protect\cftbeforesubsecskip}{-1pt}\protect\setlength{\protect\cftbeforesubsubsecskip}{-1pt}}
\section{Moments of the kinetic equation for Compton scattering}
\label{sec:kernelCS}
\setlength{\abovedisplayskip}{6pt plus 1pt minus 2pt}
\setlength{\belowdisplayskip}{6pt plus 1pt minus 2pt}
\setlength{\abovedisplayshortskip}{3pt}
\setlength{\belowdisplayshortskip}{3pt}
For an isotropic radiation field with occupation number $n_q$ and thermal electrons at temperature $\Te$, we write the kinetic equation with the Compton collision term $\CCS[n]_q$ and the detailed balance relation as~\citep{1968PhRv..167.1159J,Buchler1976,Itoh98,Sazonov2000,Dolgov2001,CSpack2019,Acharya2021}
\bsub
\begin{align}
 \left.\frac{\partial n_q}{\partial\tau}\right|_{\rm CS}
 =\CCS[n]_q
 &=\int_0^\infty\!\mathcal P_{\Te}(q_{\rm e}\to u_{\rm e})
 \big[\mathrm e^{u_{\rm e}-q_{\rm e}}n_u(1+n_q)-n_q(1+n_u)\big]\diff u_{\rm e},
 \label{eq:kineticCS}\\
 q_{\rm e}^2\mathcal P_{\Te}(q_{\rm e}\to u_{\rm e})
 &=u_{\rm e}^2\mathrm e^{q_{\rm e}-u_{\rm e}}\mathcal P_{\Te}(u_{\rm e}\to q_{\rm e}).
 \label{eq:kernelBalance}
\end{align}
\esub
Here $\Tg$ fixes the frequency scale, $q=h\nu/(\kB\Tg)$ and $u=h\nu'/(\kB\Tg)$, with $q_{\rm e}=q\Tg/\Te$ and $u_{\rm e}=u\Tg/\Te$. For $n_q=\nbb_q$ we recover \eqn{ds:eq:rjBalance} at any frequency.

\subsection{Nonlinear moments of the collision term}
\label{sec:collisionMomentsCS}
Let $\diff\CCS[n]_q$ denote the contribution to \eqn{eq:kineticCS} from the interval $\diff u_{\rm e}$. We weight each scattering by $F(q,u)$ and interchange $q$ and $u$ in the gain term. Since $\diff q\,\diff u_{\rm e}=\diff u\,\diff q_{\rm e}$, detailed balance gives
\begin{equation}
 \int_0^\infty q^2\!\int_0^\infty F(q,u)\,\diff\CCS[n]_q\,\diff q
 =\int_0^\infty q^2 n_q\big\langle [F(u,q)-F(q,u)](1+n_u)\big\rangle_q\,\diff q .
 \label{eq:csWienPower}
\end{equation}
The brackets denote integration against the thermal kernel at fixed $q$. For $F=1$ the right-hand side vanishes, expressing photon number conservation. For $F=q^k$ with integer $k\geq1$, we expand $(u/q)^k=(1+s)^k$ and obtain~\citep[see also][eqs.~(8a)--(8c)]{Acharya2021}
\bsub
\begin{align}
 \int_0^\infty q^{k+2}\CCS[n]_q\,\diff q
 &=\int_0^\infty q^{k+2}n_q(1+n_q)
 \sum_{m=1}^k\binom{k}{m}\Sigma_m^\ast[n](q_{\rm e};\Te)\,\diff q,
 \label{eq:energyPower}\\
 \Sigma_m^\ast[n](q_{\rm e};\Te)&\equiv
 \left\langle s^m\,\frac{1+n_u}{1+n_q}\right\rangle_q .
 \label{eq:nonlinearMoment}
\end{align}
\esub
For a blackbody at $\Tg$, $\Sigma_m^\ast[\nbb]$ are precisely the stimulated moments of \eqn{ds:eq:stimThermalDef}.

\enlargethispage{\baselineskip}
\begingroup
\linespread{1.00}\selectfont
\setlength{\abovedisplayshortskip}{2pt}
\setlength{\belowdisplayshortskip}{2pt}
\setlength{\abovedisplayskip}{3pt plus 1pt minus 2pt}
\setlength{\belowdisplayskip}{3pt plus 1pt minus 2pt}
\subsubsection{The Compton equilibrium temperature in the Kompaneets limit}
\label{sec:comptonEquilibrium}
For $k=1$, \eqn{eq:energyPower} gives the energy transfer to the photons in terms of the first moment,
\begin{equation}
 \left.\frac{\partial\rho_\gamma}{\partial\tau}\right|_{\rm CS}
 =\frac{8\pi(\kB\Tg)^4}{(hc)^3}
 \int_0^\infty q^3 n_q(1+n_q)\,\Sigma_1^\ast[n](q_{\rm e};\Te)\,\diff q,
 \label{eq:photonRate}
\end{equation}
where $\rho_\gamma$ is the photon energy density. At the \emph{Compton equilibrium temperature} $T_{\rm e}^{\rm eq}$ this rate vanishes~\citep{Kompa56,Zeldovich1970TCompton,Sazonov2001}. The exact condition
\begin{equation}
 \left.\int_0^\infty q^3 n_q(1+n_q)\,\Sigma_1^\ast[n](q_{\rm e};\Te)\,\diff q
 \right|_{\Te=T_{\rm e}^{\rm eq}}=0
 \label{eq:exactTemperature}
\end{equation}
is implicit, since both $q_{\rm e}$ and the kernel depend nonlinearly on $\Te$. In the Kompaneets limit ($\The\ll 1$), we can determine $T_{\rm e}^{\rm eq}$ explicitly for a general radiation field. With $\langle s\rangle_q\simeq(4-q_{\rm e})\The$ and $\langle s^2\rangle_q\simeq2\The$, expanding $n_u$ about $q$ gives
$\big\langle s(1+n_u)\big\rangle_q\simeq
 \The\big[(4-q_{\rm e})(1+n_q)+2q\,\partial_q n_q\big]$.
In \eqn{eq:exactTemperature}, $4q^3 n_q^2+q^4\partial_q n_q^2=\partial_q(q^4n_q^2)$ integrates to zero for vanishing boundary terms. With $q_{\rm e}\The=q\Thg$ the rate is linear in $\Te$ and we recover~\citep[e.g.,][eq.~(43)]{Acharya2021}
\begin{equation}
 \frac{T_{\rm e}^{\rm eq}}{\Tg}\simeq
 \frac{\displaystyle\int_0^\infty q^4 n_q(1+n_q)\,\diff q}
 {4\displaystyle\int_0^\infty q^3 n_q\,\diff q}.
 \label{eq:kompTemperature}
\end{equation}
The first relativistic correction involves moments up to $\Sigma_4$ and gives a quadratic equation for $\Te$~\citep{Sazonov2001,Chluba2005}. Higher spectral derivatives soon make the expansion cumbersome, and solving the truncated equation cannot recover omitted temperature corrections.
\par\endgroup

\newpage
\subsection{Moments in terms of spectral distortions}
\label{sec:distortionMoments}
\begingroup
We first measure the distortion relative to a blackbody at the \emph{electron} temperature. We write $b_q=\nbb_{q_{\rm e}}$ and $n_q=b_q+\dn_{\rm e}(q)$. The terms independent of $\dn_{\rm e}$ cancel by detailed balance. In the term proportional to $b_q\dn_{\rm e}(u)$ in \eqn{eq:csWienPower} we again interchange $q$ and $u$. This reverses the sign of $F(u,q)-F(q,u)$, such that the factor multiplying $\dn_{\rm e}(q)$ becomes~\citep[appendix~A3]{Acharya2021}
\begin{equation}
 1+b_u-\mathrm e^{u_{\rm e}-q_{\rm e}}b_u
 =\frac{1+b_u}{1+b_q}=f_{qu}(\Te).
 \label{eq:electronReference}
\end{equation}
Including the term quadratic in the distortion, we find for $F(q,u)=q^k$
\begin{equation}
 \begin{aligned}
 \int_0^\infty q^{k+2}\CCS[n]_q\,\diff q
 &=\int_0^\infty q^{k+2}\dn_{\rm e}(q)
 \sum_{m=1}^k\binom{k}{m}
 \big\langle s^m\big[f_{qu}(\Te)+\dn_{\rm e}(u)\big]\big\rangle_q\,\diff q\\
 &=\int_0^\infty q^{k+2}\dn_{\rm e}(q)
 \sum_{m=1}^k\binom{k}{m}
 \big[\Sigma_m^\ast(q_{\rm e};\Te,\Te)+\langle s^m\dn_{\rm e}(u)\rangle_q\big]\,\diff q .
 \end{aligned}
 \label{eq:nonlinearPower}
\end{equation}
This expression is exact for any distortion. For smooth $\dn_{\rm e}$ we can expand $\dn_{\rm e}(u)$ about $q$ and use the vacuum moments of section~\ref{ds:sec:thermalMoments}. At fixed $q_{\rm e}$ and for $m\leq 2N$ we find
\[
 \begin{aligned}
 \big\langle s^m\dn_{\rm e}(u)\big\rangle_q
 &=\sum_{j=0}^{2N-m}\frac{(-1)^j\,\Sigma_{m+j}(q_{\rm e};\Te)}{j!}\,
 \left[\prod_{\ell=0}^{j-1}(\boost_q+\ell)\right]\dn_{\rm e}(q)
 +\mathcal O(\The^{N+1}),
 \end{aligned}
\]
where only $\dn_{\rm e}(q)$ is differentiated and $\boost_q=-q\partial_q$ as in \eqn{ds:eq:stimDilation}.

\subsubsection{Small distortions and the Compton equilibrium temperature}
\label{sec:comptonEquilibriumSmall}
For small $\dn_q=n_q-\nbb_q$ and $\Delta\Te/\Tg=(\Te-\Tg)/\Tg$, we have to first order
\begin{equation}
 \dn_{\rm e}(q)\simeq\dn_q-G_q\,\frac{\Delta\Te}{\Tg},
 \qquad G_q=q\nbb_q(1+\nbb_q).
 \label{eq:linearDistortion}
\end{equation}
In \eqn{eq:nonlinearPower} we drop the quadratic term and set $\Te=\Tg$ in the stimulated moments, $\Sigma_m^\ast(q)\equiv\Sigma_m^\ast(q;\Tg,\Tg)$. Using \eqn{eq:linearDistortion} gives~\citep[eqs.~(11) and (12)]{Acharya2021}
\begin{equation}
 \int_0^\infty q^{k+2}\CCS^{(1)}(q)\,\diff q
 =\int_0^\infty q^{k+2}\left(\dn_q-G_q\frac{\Delta\Te}{\Tg}\right)
 \sum_{m=1}^k\binom{k}{m}\Sigma_m^\ast(q)\,\diff q .
 \label{eq:powerCS}
\end{equation}
For $k=0$ the empty sum ensures photon number conservation. For $k\geq2$ we obtain the evolution of higher energy moments. We now use the energy exchange rate ($k=1$) to find the equilibrium temperature.

For the full kernel, \eqn{eq:nonlinearPower} gives \eqn{eq:photonRate} in terms of the distortion $\dn_{\rm e}$,
\[
 \left.\frac{\partial\rho_\gamma}{\partial\tau}\right|_{\rm CS}
 =\frac{8\pi(\kB\Tg)^4}{(hc)^3}
 \int_0^\infty q^3\dn_{\rm e}(q)
 \big[\Sigma_1^\ast(q_{\rm e};\Te,\Te)+\langle s\,\dn_{\rm e}(u)\rangle_q\big]\,\diff q .
\]
The condition is implicit in $\Te$ through $\dn_{\rm e}$. For small distortions, \eqn{eq:powerCS} with $k=1$ gives
\[
 \left.\frac{\partial\Delta\rho_\gamma}{\partial\tau}\right|_{\rm CS}
 \simeq\frac{8\pi(\kB\Tg)^4}{(hc)^3}
 \int_0^\infty q^3\left(\dn_q-G_q\frac{\Delta\Te}{\Tg}\right)\Sigma_1^\ast(q)\,\diff q ,
 \qquad \Delta\rho_\gamma\equiv\rho_\gamma-\rho_\gamma^{\rm pl}(\Tg).
\]
Setting this rate to zero and solving for $\Te$ yields~\citep[eq.~(40)]{Acharya2021}
\begin{equation}
 \boxed{\displaystyle
 \frac{T_{\rm e}^{\rm eq}-\Tg}{\Tg}
 =\frac{\displaystyle\int_0^\infty q^3\dn_q\,\Sigma_1^\ast(q)\,\diff q}
 {\displaystyle\int_0^\infty q^3 G_q\,\Sigma_1^\ast(q)\,\diff q}.}
 \label{ds:eq:stimTemp}
\end{equation}
For $\dn_q=G_q\Delta T/\Tg$ we recover $T_{\rm e}^{\rm eq}-\Tg=\Delta T$ at every order in $\Thg$, as expected.

\par
\newpage
\linespread{1.1}\selectfont
\setlength{\abovedisplayskip}{6pt plus 1pt minus 2pt}
\setlength{\belowdisplayskip}{6pt plus 1pt minus 2pt}
Equation~\eqref{ds:eq:stimTemp} is linear in the distortion and retains all orders in $\Thg$ through the exact first stimulated moment $\Sigma_1^\ast(q)$ at $\Te=\Tg$. What is the first relativistic correction to the Compton equilibrium temperature? Since the leading factor $\Thg$ cancels between numerator and denominator, we need $\Sigma_1^\ast$ through second order in $\Thg$. This already requires the first four vacuum moments, as seen in \eqn{ds:eq:stimFirstSum}. More generally, to obtain the correction of order $\Thg^{N-1}$ we need $\Sigma_1^\ast$ through order $\Thg^N$ and hence the first $2N$ vacuum moments.

Setting $\Te=\Tg$ and $q_{\rm e}=q$ in \eqn{ds:eq:stimzeroFourthGeneral} and using $q(1+2\nbb_q)=4+Y_0/G_q$ and \eqn{ds:eq:stimY}, we obtain
\bsub
\begin{align}
 \Sigma_1^\ast&\simeq -\frac{Y_0}{G_q}\,\Thg
 -\left[\frac75 q^2-\left(\frac{3}{10}+\frac{7}{10}q^2\right)\frac{Y_0}{G_q}
 -\frac{42}{5}\frac{Y_1}{G_q}+\frac{56}{5}\frac{Y_2}{G_q}\right]\Thg^2
 ,\label{ds:eq:stimFirst}\\[5pt]
 \Sigma_2^\ast&\simeq 2\Thg
 +\left[\frac{11}{5}-\frac75 q^2-\frac{42}{5}\frac{Y_0}{G_q}
 +\frac{56}{5}\frac{Y_1}{G_q}\right]\Thg^2,\label{ds:eq:stimSecond}\\[5pt]
 \Sigma_3^\ast&\simeq \left(\frac{84}{5}-\frac{42}{5}\frac{Y_0}{G_q}\right)\Thg^2
 ,\label{ds:eq:stimThird}\\
 \Sigma_4^\ast&\simeq \frac{84}{5}\Thg^2.\label{ds:eq:stimFourth}
\end{align}
\esub
As we show in section~\ref{ds:sec:pairBalance}, detailed balance gives a second way to obtain $\Sigma_1^\ast(q)$ and fixes the sign of the denominator in \eqn{ds:eq:stimTemp}. To order $\Thg^2$, we can eliminate $\Sigma_3^\ast$ in favour of $\Sigma_4^\ast$ using \eqn{ds:eq:localPair},
\[
 q^2G_q\,\Sigma_1^\ast
 =\frac12\partial_q\!\left(q^3G_q\,\Sigma_2^\ast\right)
 -\frac1{24}\partial_q^3\!\left(q^5G_q\,\Sigma_4^\ast\right)+\mathcal O(\Thg^3).
\]
Diffusion fixes the leading energy shift. The fourth moment first contributes at order $\Thg^2$.

At leading order $G_q\Sigma_1^\ast=-\Thg Y_0$. To expand both integrals in \eqn{ds:eq:stimTemp} we use the Planck moments $\mathcal G_j^{\rm pl}\equiv\int_0^\infty q^j\nbb_q\,\diff q=j!\,\zeta(j+1)$ for $j\geq 1$. For vanishing boundary terms, integration by parts gives
\[
 \int_0^\infty q^a\boost_q F\,\diff q=(a+1)\int_0^\infty q^a F\,\diff q.
\]
With $Y_0=(\boost_q-3)G_q$ and $Y_k=(\boost_q/4)^kY_0$, we thus find
\[
 \begin{aligned}
 \int_0^\infty q^3Y_k\,\diff q
 &=\int_0^\infty q^3 G_q\,\diff q=4\mathcal G_3^{\rm pl}=\frac{4\pi^4}{15},\\
 \int_0^\infty q^5Y_0\,\diff q
 &=3\int_0^\infty q^5 G_q\,\diff q=18\mathcal G_5^{\rm pl}=\frac{16\pi^6}{7}.
 \end{aligned}
\]
Using \eqn{ds:eq:stimFirst} we then obtain
\begin{equation}
 \int_0^\infty q^3G_q\,\Sigma_1^\ast(q)\,\diff q
 =-4\mathcal G_3^{\rm pl}\,\Thg\left[1+\left(\frac52-2\pi^2\right)\Thg+\mathcal O(\Thg^2)\right].
 \label{ds:eq:stimNorm}
\end{equation}
Although $\Sigma_1^\ast(q)$ changes sign, $\Sigma_2^\ast(q)>0$ implies a strictly negative denominator by \eqn{ds:eq:integratedPairs}. Expanding \eqn{ds:eq:stimTemp} to first order in $\Thg$ gives
\begin{equation}
 \begin{aligned}
 \frac{T_{\rm e}^{\rm eq}-\Tg}{\Tg}
 &\simeq\int_0^\infty \frac{q^3\dn_q}{4\mathcal G_3^{\rm pl}}
 \bigg\{\frac{Y_0}{G_q}+\frac{7}{5}\bigg[q^2
 +\left(\frac{10\pi^2}{7}-2-\frac{q^2}{2}\right)\frac{Y_0}{G_q}-6\frac{Y_1}{G_q}+8\frac{Y_2}{G_q}\bigg]\Thg\bigg\}\,\diff q .
 \end{aligned}
 \label{ds:eq:stimCorrection}
\end{equation}
The first term reproduces the linearisation of \eqn{eq:kompTemperature}. For a temperature shift the integral over the square bracket vanishes, as required. For a small chemical potential, $\dn_q=-\mu G_q/q$, both terms vanish separately. This follows from $\int_0^\infty q^2Y_k\,\diff q=0$ and $\int_0^\infty q^4Y_0\,\diff q=2\int_0^\infty q^4G_q\,\diff q$. For other spectra, relativistic corrections generally shift $T_{\rm e}^{\rm eq}$. For instance, a $y$-distortion, $\Delta n_q=y\,Y_0(q)$, yields $\Delta T_{\rm e}^{\rm eq}/\Tg\approx 5.3996 \, y(1-8.345\, \Thg)$.

\par\endgroup
\newpage
\begingroup
\linespread{1.00}\selectfont
\subsection{Detailed balance and pairs of odd and even moments}
\label{ds:sec:pairBalance}
Interchanging the incident and scattered photons reverses the sign of $u-q$ and leaves $(u-q)^2$ unchanged. Detailed balance therefore connects the mean energy shift to diffusion and, more generally, each odd moment to the even moments that follow.

We first allow $\Te$ and $\Tg$ to differ again and suppress the temperature arguments of $\Sigma_m^\ast$ in \eqn{ds:eq:stimThermalDef}. Using $1+\nbb_q=\mathrm e^q\nbb_q$ in \eqn{ds:eq:stimKernel}, we can write \eqn{eq:kernelBalance} for the stimulated kernel as
\bsub
\begin{align}
 \mathcal P^\ast_{\Te}(q_{\rm e}\to u_{\rm e})
 &= f_{qu}(\Tg)\,\mathcal P_{\Te}(q_{\rm e}\to u_{\rm e}),\qquad
 w_q=q^2\mathrm e^{-q_{\rm e}}(1+\nbb_q)^2,\label{ds:eq:pairWeight}\\
 w_q\mathcal P^\ast_{\Te}(q_{\rm e}\to u_{\rm e})
 &=w_u\mathcal P^\ast_{\Te}(u_{\rm e}\to q_{\rm e}).
 \label{eq:stimBalanceCS}
\end{align}
\esub
At $\Te=\Tg$ the weight reduces to $w_q=qG_q$. For any function $F$ for which the integrals converge, we can average the two directions of scattering to obtain
\begin{equation}
 \int_0^\infty w_q q^{2k-1} F(q)\,\Sigma_{2k-1}^\ast\,\diff q
 =\frac12\int_0^\infty w_q
 \big\langle f_{qu} [F(q)-F(u)](u-q)^{2k-1}\big\rangle_q\,\diff q .
 \label{ds:eq:pairIdentity}
\end{equation}
For constant $F$, the contributions from $q\to u$ and $u\to q$ cancel pairwise. By varying $F$ with frequency, we can probe how the asymmetry in their weights, $F(q)-F(u)$, affects the energy drift near equilibrium ($k=1$) and the higher odd moments. For example, taking $F(q)=q$ supplies one further power of $u-q$, giving the exact relation
\begin{equation}
 \boxed{\displaystyle\int_0^\infty w_q q^{2k}
 \left(\Sigma_{2k-1}^\ast+\frac12\Sigma_{2k}^\ast\right)\diff q=0,\qquad k\geq1.}
 \label{ds:eq:integratedPairs}
\end{equation}
In particular, at a common temperature the denominator of \eqn{ds:eq:stimTemp} is
\[
 \int_0^\infty q^3G_q\,\Sigma_1^\ast(q)\,\diff q
 =-\frac12\int_0^\infty q^3G_q\,\Sigma_2^\ast(q)\,\diff q <0 .
\]
Since the stimulated kernel gives positive weight to nonzero shifts, $\Sigma_2^\ast(q)=\langle s^2 f_{qu}\rangle_q>0$ for every $q>0$. We could have anticipated the sign of the denominator in \eqn{ds:eq:stimTemp} on physical grounds. Near equilibrium, where nonlinear terms are negligible, a vanishing denominator would make the response of $T_{\rm e}^{\rm eq}$ to a small distortion singular. The negative sign ensures that photons in a blackbody radiation field gain energy when $\Te$ rises slightly above $\Tg$. Substituting \eqn{ds:eq:stimSecond} reproduces the coefficient $5/2-2\pi^2$ in \eqn{ds:eq:stimNorm}.

Set $\mathcal M_j=w_q q^j\Sigma_j^\ast$. For smooth $F$ of compact support, expanding $F(u)$ about $q$ in \eqn{ds:eq:pairIdentity} gives $-F^{(j)}(q)\mathcal M_{2k-1+j}/(2j!)$ for $j\geq1$. Integrating by parts moves $\partial_q^j$ to the moment with sign $(-1)^j$. Since $F$ is arbitrary, we equate its coefficients.

Both $\mathcal M_{2r-1}$ and $\mathcal M_{2r}$ start at order $\The^r$, so only $j=1,2,3$ enter through order $\The^{k+1}$. For the next pair ($k\to k+1$), the $j=2,3$ terms start at order $\The^{k+2}$, leaving $\mathcal M_{2k+1}=\frac12\partial_q\mathcal M_{2k+2}+\mathcal O(\The^{k+2})$. In the original pair, the $j=2,3$ terms thus give $\partial_q^3\mathcal M_{2k+2}$ with coefficient $-\frac14\times\frac12+\frac1{12}=-\frac1{24}$. We obtain
\begin{equation}
 \mathcal M_{2k-1}
 =\frac12\partial_q\mathcal M_{2k}-\frac1{24}\partial_q^3\mathcal M_{2k+2}
 +\mathcal O(\The^{k+2}).
 \label{ds:eq:localPair}
\end{equation}
For $k=1$ and $\Te=\Tg$, this recovers \eqn{ds:eq:stimFirst} from \eqn{ds:eq:stimSecond} and \eqref{ds:eq:stimFourth}.

Only $r=k$ in \eqn{ds:eq:thermalFactorisation} contributes to the unstimulated moment $\Sigma_{2k}$ at order $\The^k$. This frequency-independent term also gives $\Sigma_{2k}^\ast$ at this order, since the sum in \eqn{ds:eq:stimThermal} is empty for $N=k$. Using \eqn{eq:restShiftProduct} and $q\,\partial_q\ln w_q=2-q_{\rm e}-2q\nbb_q$, we find
\bsub
\begin{align}
 \Sigma_{2k}^\ast&=\Sigma_{2k}+\mathcal O(\The^{k+1})
 =\frac{(2k)!}{k!}I_k(k)\,\The^k+\mathcal O(\The^{k+1}),\label{ds:eq:stimEven}\\
 \Sigma_{2k-1}^\ast&=\left(k+1-\frac{q_{\rm e}}{2}-q\nbb_q\right)
 \Sigma_{2k}+\mathcal O(\The^{k+1}).\label{ds:eq:stimOdd}
\end{align}
\esub
For $k=1$, stimulated scattering reduces the mean shift by $2q\nbb_q\The$~\citep[see also][eq.~(27)]{Acharya2021}. This illustrates how stimulation propagates down the hierarchy. Each even moment is unchanged at leading order but sets the reduction $q\nbb_q\Sigma_{2k}$ in the next lower odd moment.
\par\endgroup
\endgroup
\clearpage

\section{Physical interpretation and symmetries of the boost representation}
\label{ds:sec:physics}
\addtocontents{toc}{\protect\setlength{\protect\cftbeforesecskip}{3pt}}
\begingroup
\newcommand{\phsket}[1]{\lvert #1\rangle}
\newcommand{\phsbra}[1]{\langle #1\rvert}
\newcommand{\phsS}{\widehat{\mathcal S}}
\setlength{\abovedisplayskip}{6pt plus 1pt minus 2pt}
\setlength{\belowdisplayskip}{6pt plus 1pt minus 2pt}
\setlength{\abovedisplayshortskip}{3pt}
\setlength{\belowdisplayshortskip}{3pt}
\titlespacing*{\subsection}{0pt}{0.8ex}{0.7ex}
\begingroup
\setlength{\abovedisplayskip}{6pt plus 1pt minus 2pt}
\setlength{\belowdisplayskip}{6pt plus 1pt minus 2pt}
\setlength{\abovedisplayshortskip}{3pt}
\setlength{\belowdisplayshortskip}{3pt}
\titlespacing*{\subsection}{0pt}{0.8ex}{0.7ex}
For isotropic electrons and photons we need only the lab-frame monopole. A moving electron, however, sees an anisotropic radiation field.
We can think of the process as boosting to the electron rest frame, applying the scattering operator and boosting back~\citep{ChlubaBO25,Hoey2026Kompaneets} (see figure~\ref{ds:fig:boostPair}, upper row). Why then does each term in \eqn{ds:eq:allFixed} contain only a return boost?

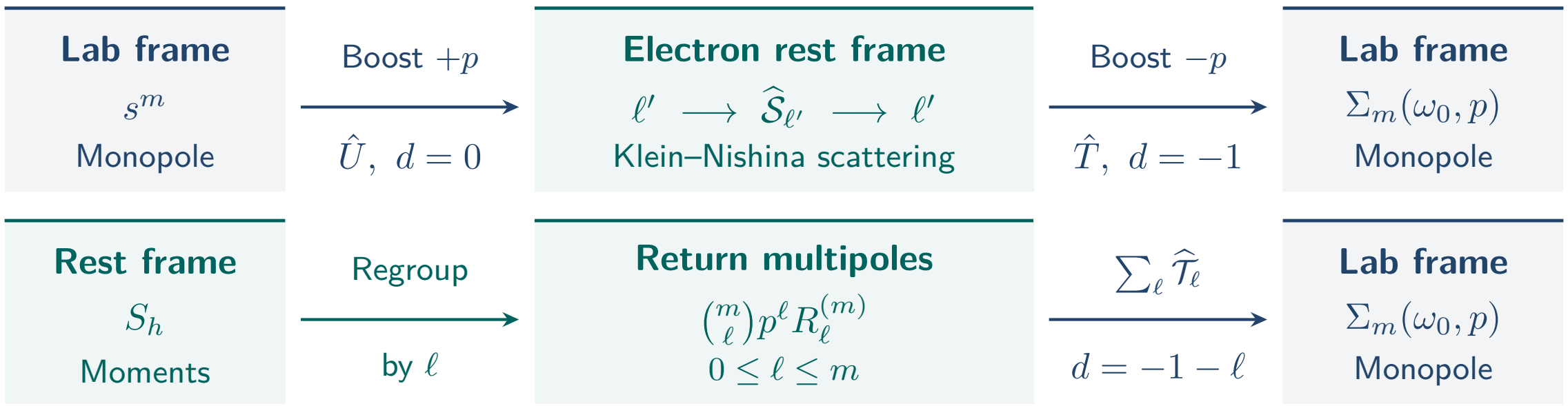
\begin{figure}[!t]
\centering
\captionsetup{skip=5pt}
\begin{tikzpicture}[x=0.00996\linewidth,y=1pt,
    every node/.style={inner sep=0pt,outer sep=0pt,font=\small},
    hd/.style={font=\sffamily\bfseries\small}, txt/.style={font=\sffamily\footnotesize},
    arr/.style={-{Stealth[length=4.5pt,width=4pt]},line width=.8pt}]
 \definecolor{labink}{RGB}{34,68,107}
 \definecolor{restink}{RGB}{0,99,94}
 \foreach \lo/\hi/\y/\col in {0/18/58/labink,0/18/0/restink,34/66/58/restink,34/66/0/restink,82/100/58/labink,82/100/0/labink}{
   \fill[\col!6] (\lo,\y) rectangle (\hi,\y+50);
   \draw[\col,line width=.9pt] (\lo,\y+50)--(\hi,\y+50);
 }
 \foreach \y in {0,58}{
   \node[hd,labink] at (91,\y+39){Lab frame};
   \node[labink] at (91,\y+23){$\Sigma_m(\omega_0,p)$};
   \node[txt,labink] at (91,\y+9){Monopole};
   \draw[arr,labink] (67,\y+23)--(81,\y+23);
 }
 \node[hd,labink] at (9,97){Lab frame};
 \node[labink] at (9,81){$s^m$};
 \node[txt,labink] at (9,67){Monopole};
 \draw[arr,labink] (19,81)--(33,81);
 \node[txt,labink] at (26,94){Boost $+p$};
 \node[labink] at (26,68){$\hat U,\ d=0$};
 \node[hd,restink] at (50,97){Electron rest frame};
 \node[restink] at (50,81){$\ell'\ \longrightarrow\ \widehat{\mathcal S}_{\ell'}\ \longrightarrow\ \ell'$};
 \node[txt,restink] at (50,67){Klein--Nishina scattering};
 \node[txt,labink] at (74,94){Boost $-p$};
 \node[labink] at (74,68){$\hat T,\ d=-1$};
 \node[hd,restink] at (9,39){Rest frame};
 \node[restink] at (9,23){$S_h$};
 \node[txt,restink] at (9,9){Moments};
 \draw[arr,restink] (19,23)--(33,23);
 \node[txt,restink] at (26,36){Regroup};
 \node[txt,restink] at (26,10){by $\ell$};
 \node[hd,restink] at (50,39){Return multipoles};
 \node[restink] at (50,23){$\binom{m}{\ell}p^\ell R_\ell^{(m)}$};
 \node[txt,restink] at (50,9){$0\leq\ell\leq m$};
 \node[txt,labink] at (74,36){$\sum_\ell\retboost_\ell$};
 \node[labink] at (74,10){$d=-1-\ell$};
\end{tikzpicture}
\caption{Two ways of computing $\Sigma_m$. Above, $\hat U$ boosts $s^m$ into the electron rest frame and $\hat T$ returns the scattered multipoles to the lab. Below, we transform the energy observable and regroup the rest-frame moments $S_h$ by return multipole $\ell$.}
\label{ds:fig:boostPair}
\end{figure}

\subsection{Rotational symmetry and the origin of the single return boost}
\label{ds:sec:rotationalSymmetry}
\enlargethispage{10pt}
\begingroup
\setlength{\abovedisplayskip}{5pt plus 0pt minus 2pt}
\setlength{\belowdisplayskip}{5pt plus 0pt minus 2pt}
\setlength{\abovedisplayshortskip}{3pt}
\setlength{\belowdisplayshortskip}{3pt}
We neglect polarisation. In the electron rest frame the differential cross section and recoil depend on the scattering angle, which is unchanged by a common rotation of both rays. The scattering operator $\phsS$ thus commutes with $\mathrm{SO}(3)$ even for anisotropic incident radiation. It preserves $\ell'$ and acts identically on all $M$ at fixed $\ell'$.

We assume isotropic electrons and photons in the lab (section~\ref{sec:singleMomentum}). At fixed scattering angle the addition theorem gives the orientation average
\begin{equation}
 \left\langle P_\ell(\mu_0^\ast)P_{\ell'}(\mu_1^\ast)\right\rangle_{\mu_0^\ast,\phi^\ast}
 =\frac{\delta_{\ell\ell'}}{2\ell+1}P_\ell(\mu_{01}^\ast).
 \label{ds:eq:scalarPair}
\end{equation}
With $K(\omega,\wk)=\sigma_{\rm T}^{-1}\diff\sigma_{\rm KN}/\diff\mu_{01}^\ast$ from \eqn{eq:cbKN}, the frequency operator for multipole $\ell'$ is
\begin{equation}
 \widehat{\mathcal S}_{\ell'} f(\omega)=\int_0^2\!\diff\wk\,P_{\ell'}(1-\wk)K(\omega,\wk)
 f\!\left(\frac{\omega}{1+\omega\wk}\right).
 \label{ds:eq:scatteringMultipoles}
\end{equation}
Boosts along $z$ couple the monopole only to modes with $M=0$.
The upper row of figure~\ref{ds:fig:boostPair} thus gives the expected two-boost form of \eqn{eq:labMoment},
\begin{equation}
 \boxed{\displaystyle
 \Sigma_m(\omega_0,p)=\sum_{\ell'=0}^m
 \frac{{}^{-1}\weightedboost^{\,0}_{0\ell'}(-p,\omega_0)}{\gamma}\,
 \widehat{\mathcal S}_{\ell'}\,{}^0\weightedboost^{\,0}_{\ell'0}(p,\omega)
 \left(\frac{\omega}{\omega_0}-1\right)^m .}
 \label{ds:eq:boostPair}
\end{equation}
Using bra--ket notation, we can write the aberration kernel and the frequency-dependent boost operator as matrix elements of exponentiated boost generators~\citep{ChlubaBO25}. Can we express \eqn{ds:eq:boostPair} as a single matrix element between monopoles in the angular Hilbert space $L^2(S^2)$?

The ket $\phsket{f,\ell M}=f(\omega)\phsket{\ell M}$ weights the outgoing ray by $f(\omega)Y_{\ell M}(\hat{\boldsymbol n})$. The bra $\phsbra{\omega_0,\ell M}$ projects onto $Y_{\ell M}$ and evaluates the resulting spectrum at the incident energy $\omega_0$. We write
\[
 \phsS=\sum_{\ell M}\phsket{\ell M}\phsS_\ell\phsbra{\ell M},\qquad
 \hat U={}^{0}\weightedboost(p),\qquad
 \hat T=\frac{{}^{-1}\weightedboost(-p)}{\gamma}.
\]
Here $\hat U$ acts on quantities of Doppler weight $d=0$, such as the photon occupation number. For the scattering rate, the relative flux factor $1-\beta\mu=D/\gamma$ lowers the Doppler weight by one, giving $d=-1$ for the return boost $\hat T$. The boost formalism also accommodates other spin and Doppler weights~\citep{Dai2014,ChlubaBO25}, which we do not consider here.
\par
\newpage
\setlength{\abovedisplayskip}{4pt plus 1pt minus 2pt}
\setlength{\belowdisplayskip}{4pt plus 1pt minus 2pt}
\setlength{\abovedisplayshortskip}{2pt}
\setlength{\belowdisplayshortskip}{2pt}
\begingroup
With $\hat X f(\omega)=\omega f(\omega)$, we form the weight at fixed $\omega_0$ from the frequency-independent monopole $\phsket{1,00}$. Reading from right to left, \eqn{ds:eq:boostPair} then becomes
\begin{equation}
 \boxed{\displaystyle
 \omega_0^m\Sigma_m(\omega_0,p)
 =\phsbra{\omega_0,00}\hat T\phsS\hat U(\hat X-\omega_0)^m\phsket{1,00}.}
 \label{ds:eq:boostPairMatrix}
\end{equation}
\par
\noindent\textit{In our final expression for the moments, \eqn{ds:eq:allFixed}, where has the first boost mediated by $\hat U$ gone?}
For the lower row of figure~\ref{ds:fig:boostPair} we first express the lab energy in rest-frame variables,
\[
 \hat X_\ast=\hat U\hat X\hat U^{-1}=(\gamma+p\hat\mu^\ast)\hat X,
\]
where $\hat\mu^\ast$ multiplies by the direction cosine relative to the electron velocity. Inserting $\hat U^{-1}\hat U$ immediately before the ket gives
\begin{equation}
 \begin{aligned}
 \hat U(\hat X-\omega_0)^m\phsket{1,00}
 &=\big[\hat U(\hat X-\omega_0)^m\hat U^{-1}\big]\hat U\phsket{1,00}\\
 &=(\hat X_\ast-\omega_0)^m\phsket{1,00}.
 \end{aligned}
 \label{ds:eq:boostedWeight}
\end{equation}
The last step uses $\hat U\phsket{1,00}=\phsket{1,00}$. At Doppler weight zero the boost changes only the arguments of the function. Neither the Doppler shift nor aberration changes the constant $Y_{00}=1/\sqrt{4\pi}$. Thus
\[
 \omega_0^m\Sigma_m(\omega_0,p)
 =\phsbra{\omega_0,00}\hat T\phsS(\hat X_\ast-\omega_0)^m\phsket{1,00}.
\]
Only $\hat T$ remains explicit. This step requires no commutation of $\hat U$ with $\phsS$. For $m=0$ only $\phsS_0\,1=S_0$ enters and we directly recover $\Sigma_0=\retboost_0 S_0$.
\par\smallskip
\noindent\textit{What does each return multipole measure?}
For incident and outgoing rest-frame energies $\omega$ and $\omega'$, the deflection $\wk=1-\mu_{01}^\ast$ fixes $1/\omega'-1/\omega=\wk$. The Doppler ratio $1+\Delta=a_1/a_0$ also depends on the orientation of the rays relative to the electron velocity. At fixed $\omega_0$ and $p$, the rate moment is $\Sigma^{(r)}=\langle(1+s)^r\rangle_{\omega_0,p}$. As in \eqn{eq:csFixedMoments}, the kernel gives $\langle1\rangle_{\omega_0,p}=\Sigma_0$ per unit Thomson depth. The mean per scattering is therefore $\Sigma^{(r)}/\Sigma_0$. By \eqn{ds:eq:directSplit}, $1+s=(1+\Delta)/(1+\omega\wk)$. Averaging $(1+\Delta)^r$ at fixed $\wk$ for integer $r\geq0$ thus gives $\widehat{\mathcal C}_r=\sum_{h=0}^r\binom rh\widehat{\mathcal A}_h$ with $\widehat{\mathcal A}_h$ from \eqn{ds:eq:Adef}. Writing $\hat\alpha_\omega=3+\omega\partial_\omega$, we find
\begin{equation}
 \begin{aligned}
 \Sigma^{(r)}&=\int_0^2\!\diff\wk\,\widehat{\mathcal C}_r(\wk)
 \left[\frac{K(\omega,\wk)}{(1+\omega\wk)^r}\right](\omega_0),\\
 \widehat{\mathcal C}_r(\wk) f
 &=\sum_{\ell=0}^{r}\binom r\ell
 \left(\frac{\wk\momint}{\omega_0}\right)^\ell
 \retboost_0\!\left[\omega^\ell(\hat\alpha_\omega+r)_\ell f\right].
 \end{aligned}
 \label{ds:eq:pairPower}
\end{equation}
To see why only $\retboost_0$ appears, integrate \eqn{ds:eq:lowerBoost} successively from zero momentum. For any $p$-independent spectrum $f$ this yields
\begin{equation}
 p^\ell\retboost_\ell f
 =\left(-\frac{\momint}{\omega_0}\right)^\ell
 \retboost_0\!\left[\omega^\ell(\hat\alpha_\omega+\ell)_\ell f\right].
 \label{ds:eq:monopoleReturn}
\end{equation}
To obtain the second line of \eqn{ds:eq:pairPower}, we set $m=r$ in \eqn{ds:eq:angularCoefficients} and sum over $h$. By Vandermonde's identity (section~\ref{ds:sec:inputs}, $b=0$, $x=\hat\alpha_\omega+\ell$), the spectrum entering $\binom r\ell(-p\wk)^\ell\retboost_\ell$ is $\frac{(\hat\alpha_\omega+r)_\ell}{(\hat\alpha_\omega+\ell)_\ell}f$. The denominator cancels the rising factorial in \eqn{ds:eq:monopoleReturn}, leaving just the monopole boost followed by $\ell$ momentum integrations.

For forward scattering the two Doppler shifts cancel, leaving $\widehat{\mathcal C}_r(0)=\retboost_0$ for every $r$. Away from the forward direction each return multipole $\ell$ weights the scattering law by $(\wk)^\ell$. The recoil relation generates these weights directly,
\begin{equation}
 \phsS^{[\ell]}f(\omega)=\int_0^2\!\diff\wk\,(\wk)^\ell K(\omega,\wk)f(\omega'),
 \qquad
 \phsS^{[\ell+1]}=[\phsS^{[\ell]},\hat X^{-1}] .
 \label{ds:eq:weightedScattering}
\end{equation}
Acting before or after scattering, $\hat X^{-1}$ inserts $1/\omega'$ or $1/\omega$, respectively. Their difference supplies one power of $\wk$. With $\phsS^{[0]}=\phsS_0$, we find $\phsS^{[1]}=\phsS_0-\phsS_1$ by \eqn{ds:eq:scatteringMultipoles}. The return dipole can thus contribute even when the scattering law has no dipole.
\par\endgroup
\par\endgroup
\newpage
\begingroup
\noindent\textit{The lower row of figure~\ref{ds:fig:boostPair}.}
For $0\leq\ell\leq r$ the angular integral in \eqn{ds:eq:pairPower} gives
\[
 \int_0^2\!\diff\wk\,\frac{(\wk)^\ell K(\omega,\wk)}{(1+\omega\wk)^r}
 =\frac{\phsS^{[\ell]}\omega^r}{\omega^r}
 =\frac{(-1)^\ell}{\omega^\ell}\sum_{b=0}^{r-\ell}\binom{r-\ell}{b} S_{\ell+b}(\omega),
\]
since $-\wk(1+\sst)=\sst/\omega$. Summing $\Sigma_m=\sum_{r=0}^m(-1)^{m-r}\binom mr\Sigma^{(r)}$ at fixed $\ell$ gives the input spectra $R_\ell^{(m)}$ of \eqn{ds:eq:directInputs}.

The scattering multipole $P_{\ell'}(\mu_{01}^\ast)$ in \eqn{ds:eq:scatteringMultipoles} refers to the angle between the rays. The return multipole $P_\ell(\mu_0^\ast)$ refers to the angle between the incident ray and the boost axis. With $\hat D=(\gamma+p\hat\mu^\ast)^{-1}$ and $P_\ell(\mu^\ast)Y_{00}=Y_{\ell0}/\sqrt{2\ell+1}$, \eqn{ds:eq:momentBoostDef} reads
\[
 \retboost_\ell f(\omega_0)=
 \phsbra{\omega_0,00}\hat T\,\hat D^\ell P_\ell(\hat\mu^\ast)\phsket{f,00}.
\]
The factor $\hat D^\ell$ changes the Doppler weight on return from $-1$ to $-1-\ell$. Equations~\eqref{ds:eq:allFixed} and~\eqref{ds:eq:ratePolynomial} then give
\begin{equation}
 \boxed{\begin{aligned}
 \Sigma_m(\omega_0,p)
 &=\sum_{\ell=0}^m\binom m\ell
 \phsbra{\omega_0,00}\hat T\,(p\hat D)^\ell P_\ell(\hat\mu^\ast)
 \phsket{R_\ell^{(m)},00}\\
 &=\widehat M_m\,\phsbra{\omega_0,00}\hat T\phsS\phsket{1,00}
 =\widehat M_m\,\retboost_0 S_0 .
 \end{aligned}}
 \label{ds:eq:weightedMoment}
\end{equation}
Kinematics alone places all angular weights \emph{inside} the same return average. The second line uses the Klein--Nishina law. By \eqn{ds:eq:restRatio} and the recurrences~\eqref{ds:eq:qRate} and~\eqref{ds:eq:inputLadder}, the input to $\retboost_0$ in \eqn{ds:eq:monopoleReturn} is
\[
 \omega^\ell(\hat\alpha_\omega+\ell)_\ell R_\ell^{(m)}(\omega)
 =q_\ell^{(m)}(\boost_\omega)\,S_0(\omega).
\]
Since $\retboost_0$ commutes with logarithmic differentiation, we need only boost $S_0$. The operator $\widehat M_m$ in \eqn{ds:eq:momentFactorisation} therefore generates every moment from $\Sigma_0(\omega_0,p)$.
\par\endgroup
\endgroup
\begingroup
\subsection{Angular couplings and anisotropic moments}
\label{ds:sec:angularMoments}
For $m=1$ the angular dependence of the first boost appears as a dipole,
\begin{equation}
 (\hat X_\ast-\omega_0)\phsket{1,00}
 =\phsket{\gamma\omega-\omega_0,00}+\frac{p}{\sqrt{3}}\phsket{\omega,10}.
 \label{ds:eq:boostedDipole}
\end{equation}
Scattering acts on these two terms with $\phsS_0$ and $\phsS_1$, respectively. Since $\hat T\hat X_\ast=\hat X\hat T$ and $\phsbra{\omega_0,00}\hat X=\omega_0\phsbra{\omega_0,00}$, we have
\[
 \omega_0\Sigma_1
 =\phsbra{\omega_0,00}\big(\hat T\phsS\hat X_\ast-\hat X\hat T\phsS\big)\phsket{1,00}
 =\phsbra{\omega_0,00}\hat T[\phsS,\hat X_\ast]\phsket{1,00}.
\]
The two terms weight scattering by the outgoing and incident lab energies. Just as $[\phsS_0,\hat X^{-1}]$ inserts $\wk$, each commutator with $\hat X_\ast$ inserts $\omega_1-\omega_0$. Hence
\begin{equation}
 \omega_0^m\Sigma_m=\phsbra{\omega_0,00}\hat T
 \big(\mathcal D_\ast^m\phsS\big)\phsket{1,00},\qquad
 \mathcal D_\ast A\equiv[A,\hat X_\ast].
 \label{ds:eq:shiftCommutator}
\end{equation}
For a fixed electron velocity along $z$, we can weight the outgoing ray by $Y_{L'M'}$ and project the incident ray onto $Y_{LM}$. This gives
\begin{equation}
 \omega_0^m\Sigma_m^{LM,L'M'}=
 \phsbra{\omega_0,LM}\hat T\big(\mathcal D_\ast^m\phsS\big)\hat U\phsket{1,L'M'}.
 \label{ds:eq:angularMatrixElement}
\end{equation}
For $L'>0$ we retain $\hat U$. Both boosts can mix arbitrarily high multipoles. The rest-frame scattering operator $\phsS$ preserves $\ell$ and $M$. Indeed, $\phsS\phsket{f,\ell M}=\phsket{\phsS_\ell f,\ell M}$ with $\phsS_\ell$ given by \eqn{ds:eq:scatteringMultipoles}. Multiplication by $\mu^\ast$ connects $\ell$ only to $\ell\pm1$ at fixed $M$. Thus $\mathcal D_\ast^m\phsS$ couples only modes with $|\ell-\ell'|\leq m$, giving $\ell\leq m$ for a monopole. Even for anisotropic radiation we need at most $2m+1$ diagonals of the shift-weighted scattering operator $\mathcal D_\ast^m\phsS$ per $M$, at arbitrary recoil and electron momentum.
\par\endgroup
\endgroup
\clearpage

\section{Conclusion}
\label{sec:conclusion}
\begingroup
We have shown that the moments of the CS kernel in an isotropic medium can all be generated by applying a set of operators on the total CS cross section. The key is to know how the rate varies with incident photon energy and electron momentum. From this dependence we can obtain both the mean fractional energy shift per scattering, $\Sigma_1/\Sigma_0$, and the mean square shift, $\Sigma_2/\Sigma_0$ [\eqn{ds:eq:fixedExamples}]. Higher moments are similarly obtained with higher order operators that capture the angular and frequency redistribution process.

Using the boost operator approach, we have derived expressions for \emph{all} vacuum moments without having to compute the full redistribution kernel. In the electron rest frame, \eqn{eq:restShiftClosed} gives the $m$th moment in closed form at arbitrary recoil obtained by direct integration. This expression was used to validate the series expansion, Eq.~\eqref{eq:restShiftTaylor}, obtained using the boost generator.
At fixed electron momentum $p$, \eqn{ds:eq:ratePolynomial} allows us to generate $\Sigma_m(\omega_0,p)$ from the total cross section $\Sigma_0(\omega_0,p)$. On averaging over a Maxwell--J\"uttner distribution, each momentum integration operator $\momint$ simply becomes a factor of $\The$. As a direct comparison with \eqn{ds:eq:thermalLadder} shows, the same frequency operators then generate every higher moment from $\langle\Sigma_0\rangle_{\rm e}$. Thus \emph{only} the zeroth moment requires a separate thermal average. We give the thermal averaging operator in closed form as a ratio of modified Bessel functions in \eqn{ds:eq:thermalShiftB}. No additional expansion in temperature is needed.

We also applied the formalism to stimulated moments in a blackbody ambient radiation field, going through several examples both as a cross check and to generalize previous results. 
In a blackbody radiation field, stimulation couples each moment to higher vacuum moments. In the Rayleigh--Jeans limit, for example, stimulation reduces the leading drift from $4\The$ to $2\The$ [see discussion around eq.~\eqref{eq:stim_reduction}] while leaving the second moment unchanged at this order [eqs.~\eqref{ds:eq:stimFirstGeneral} and~\eqref{ds:eq:stimSecondGeneral}]. Detailed balance relates the weighted frequency integral of each odd stimulated moment to that of the next even one [\eqn{ds:eq:integratedPairs}]. For small spectral distortions of arbitrary shape, the first stimulated moment alone determines the Compton equilibrium temperature [\eqn{ds:eq:stimTemp}]. To evaluate $\Sigma_1^\ast$ through order $\The^N$ we need the vacuum moments up to $\Sigma_{2N}$ [\eqn{ds:eq:stimThermal}]. The first relativistic correction to the equilibrium temperature [\eqn{ds:eq:stimCorrection}] thus already involves the first four vacuum moments, and higher order corrections can be easily generated with our method.
We anticipate that the considered generalizations may become useful in computations of the cosmological thermalization problem, e.g., using\footnote{\url{https://github.com/CMBSPEC/CosmoTherm}} {\tt CosmoTherm} \citep{Chluba2011therm, CosmoTherm2026}. 

Why does a single boost suffice? The two rows of figure~\ref{ds:fig:boostPair} illustrate the answer. Using bra--ket notation, we write each moment in \eqn{ds:eq:boostPairMatrix} as a matrix element between angular monopoles, with a boost into the electron rest frame, scattering and a boost back to the lab frame. This would require boosts of quantities with multiple Doppler weights and subsequent complicated resummation as part of the derivation, which we avoided in our explicit approach. 
This revealed that once we express the energy weight in rest-frame variables [\eqn{ds:eq:boostedWeight}], the first boost acts on a frequency-independent monopole and leaves it unchanged, $\hat U\lvert 1,00\rangle=\lvert 1,00\rangle$. The weight is then a polynomial of degree at most $m$ in the outgoing direction cosine. Since scattering preserves angular multipoles in this frame, only $\ell\leq m$ contribute on return to the lab-frame monopole. This explains the finite sum in the first line of \eqn{ds:eq:weightedMoment}. To obtain the second line, $\Sigma_m=\widehat M_m\Sigma_0$, we also use the specific angular dependence of the Klein--Nishina cross section, which allowed us to factor even the return boost to one single boost operator.

As discussed in section~\ref{ds:sec:angularMoments}, for anisotropic radiation the boosts in and out of the electron frame generally enter the matrix element in \eqn{ds:eq:angularMatrixElement}. Even then, the shift-weighted scattering operator in the electron rest frame couples only multipoles with $|\ell-\ell'|\leq m$, irrespective of electron momentum and recoil. It will be interesting to see how this restriction can simplify the treatment of polarised anisotropic CS, both in cosmological thermalization problems \citep{kite_spectro-spatial_2023-III} and for the Sunyaev-Zeldovich effect \citep{Rosenberg2025prSZ, Hoey2026kSZ}. In particular, our framework should allow the derivation of generalized Fokker-Planck equations to all orders in the electron recoil using boost operators, an approach that was only shown at first order so far \citep{Hoey2026Kompaneets}. We look forward to exploring these ideas in future work.
\par\endgroup

\enlargethispage{\baselineskip}
\begin{acknowledgments}
This work was supported in part by a grant of access to OpenAI models through the
ChatGPT for Academic Researchers program. OpenAI’s ChatGPT was used to assist with
analytic derivations, numerical code, figure preparation and drafting of the manuscript. The author has validated and cross-checked all results and takes full responsibility for them.
\end{acknowledgments}

\phantomsection
\begingroup
\setlength{\bibsep}{0.25pt plus 0.25pt minus 0.25pt}
\linespread{0.98}\selectfont
\ExplSyntaxOn
\cs_set_eq:NN \ComptonBibHref \href
\cs_set_protected:Npn \href #1
  {
    \tl_set:Nn \l_tmpa_tl {#1}
    \exp_args:NNx \tl_replace_once:Nnn \l_tmpa_tl { /abs/arXiv\c_colon_str } { /abs/ }
    \exp_args:NV \ComptonBibHref \l_tmpa_tl
  }
\ExplSyntaxOff
\bibliographystyle{jsty3-author}
\bibliography{Lit-2027}
\endgroup
\clearpage

\appendix
\addtocontents{toc}{\protect\setcounter{tocdepth}{1}}

\begingroup
\setlength{\abovedisplayskip}{6pt plus 1pt minus 2pt}
\setlength{\belowdisplayskip}{6pt plus 1pt minus 2pt}
\setlength{\abovedisplayshortskip}{2pt}
\setlength{\belowdisplayshortskip}{3pt}
\section{From the angular average to the return boost}
\label{ds:app:direct}
To derive \eqn{ds:eq:allFixed}, we first average over the orientation of the photon pair at fixed scattering angle. This gives the return boosts $\retboost_\ell$. Integrating over the scattering angle then gives the input spectra $R_\ell^{(m)}$, as we now show.

\subsection{Averaging at fixed scattering angle}
\label{ds:sec:pair}
At fixed $\mu_0^\ast$ and $\mu_{01}^\ast=1-\wk$, the outgoing photon lies on a cone about the incident ray. Its azimuth $\phi^\ast$ enters \eqn{ds:eq:directSplit} through
\bsub
\begin{equation}
 \Delta=\frac{p}{a_0}\left[-\mu_0^\ast\wk+
 \sqrt{1-(\mu_0^\ast)^2}\sqrt{\wk(2-\wk)}\cos\phi^\ast\right]
 \equiv A+B\cos\phi^\ast .
 \label{ds:eq:coneDelta}
\end{equation}
For any integer $h\geq0$, $\lfloor h/2\rfloor$ equals $h/2$ for even $h$ and $(h-1)/2$ for odd $h$.\footnote{The floor $\lfloor n/2\rfloor$ rounds $n/2$ down to an integer, while the ceiling $\lceil n/2\rceil$ rounds it up.} We find
\begin{equation}
 \left\langle\Delta^h\right\rangle_{\phi^\ast}
 =\int_0^{2\pi}\!\frac{\diff\phi^\ast}{2\pi}\,(A+B\cos\phi^\ast)^h
 =\sum_{k=0}^{\lfloor h/2\rfloor}
 \binom h{2k}\frac{\binom{2k}{k}}{4^k}\,A^{h-2k}B^{2k}.
 \label{ds:eq:phiPower}
\end{equation}
\esub
To see this, write $2\cos\phi^\ast=\mathrm e^{\mathrm i\phi^\ast}+\mathrm e^{-\mathrm i\phi^\ast}$. Only terms with equal numbers of the two exponentials survive the average. Of the $h$ factors, $2k$ supply a cosine and $k$ of these supply $\mathrm e^{\mathrm i\phi^\ast}$. For example, $\langle\Delta^2\rangle_{\phi^\ast}=A^2+B^2/2$ and $\langle\Delta^3\rangle_{\phi^\ast}=A^3+3AB^2/2$.

To include the incident direction, we take the joint average
\begin{equation}
 \langle X\rangle_{\mu_0^\ast,\phi^\ast}
 \equiv\frac12\int_{-1}^1\!\diff\mu_0^\ast
 \int_0^{2\pi}\!\frac{\diff\phi^\ast}{2\pi}\,X .
 \label{ds:eq:pairAverage}
\end{equation}
Let $K(\omega,\wk)=\sigma_{\rm T}^{-1}\diff\sigma_{\rm KN}/\diff\mu_{01}^\ast$ and $\boost=\boost_{\omega_0}$. Expanding $s^m=[\sst+(1+\sst)\Delta]^m$ in \eqn{eq:labMoment} and using $a_0^{\boost}f(\omega_0)=f(\omega_0/a_0)$ gives
\begin{align}
 \Sigma_m&=\sum_{h=0}^m\binom mh\int_0^2\!\diff\wk\,
 \widehat{\mathcal A}_h\left[\sst^{m-h}(1+\sst)^h K\right](\omega_0,\wk),\quad
 \widehat{\mathcal A}_h\equiv\frac1\gamma\left\langle a_0^{\boost-3}\Delta^h\right\rangle_{\mu_0^\ast,\phi^\ast}.
 \label{ds:eq:Adef}
\end{align}
The frequency shift acts on the entire product in brackets, including $K$. The factor $a_0^{-3}$ comes from the angular weight in \eqn{eq:labMoment}. For $m=2$, both $h=1$ and $h=2$ contribute to the dipole (see section~\ref{ds:sec:firstTwo}).

We generate all the $\widehat{\mathcal A}_h$ in \eqn{ds:eq:Adef} by expanding in the auxiliary variable $t$,
\begin{equation}
 \widehat F(t)\equiv\frac1\gamma\left\langle[a_0(1-t\Delta)]^{\boost-3}\right\rangle_{\mu_0^\ast,\phi^\ast}
 =\sum_{h=0}^m\frac{(3-\boost)_h}{h!}\,t^h\widehat{\mathcal A}_h
 +\mathcal O(t^{m+1}).
 \label{ds:eq:seriesStart}
\end{equation}
Thus $\widehat F^{(h)}(0)=(3-\boost)_h\widehat{\mathcal A}_h$ without any expansion in $\omega_0$ or $p$.

\subsection{Orientation average of the generating function}
\label{ds:sec:direction}
The two Doppler factors in $\widehat F$ combine into a single projection,
\[
 a_0(1-t\Delta)=(1+t)a_0-ta_1
 =\gamma+p\,\hat{\boldsymbol z}\cdot\boldsymbol r,\qquad
 \boldsymbol r=(1+t)\hat{\boldsymbol n}_0^\ast-t\hat{\boldsymbol n}_1^\ast .
\]
The scattering angle fixes $r^2=1+2\wk t(1+t)$. By isotropy we can hold the two rays fixed in \eqn{ds:eq:pairAverage} and average over the boost direction instead. With $\boldsymbol r$ as the polar axis, the new azimuth integrates to unity and $\vstar=\hat{\boldsymbol z}\cdot\boldsymbol r/r$ is uniform on $[-1,1]$. Hence
\begin{equation}
 \widehat F(t)=\frac1{2\gamma}\int_{-1}^1\!\frac{\diff\vstar}{(\gamma+pr\vstar)^{3-\boost}} .
 \label{ds:eq:directGen}
\end{equation}
This rotation includes all the azimuthal terms in \eqn{ds:eq:phiPower}.

To see how the dipole and quadrupole arise, put $z=(r^2-1)/2=\wk t(1+t)$, $v=\vstar$ and $g(v)=(\gamma+pv)^{\boost-3}$. Since $\partial_z=r^{-1}\partial_r$, the first two derivatives of $g(rv)$ at $z=0$ are $v g'(v)$ and $v^2g''(v)-v g'(v)$. The first contains $P_1(v)=v$. Integrating the second by parts gives
\[
 \int_{-1}^1\!\left[v^2g''(v)-v g'(v)\right]\diff v
 =\int_{-1}^1\!\underbrace{\left[v^2-\frac{1-v^2}{2}\right]}_{P_2(v)}g''(v)\,\diff v ,
\]
since $1-v^2$ vanishes at both endpoints. Each derivative of $g$ supplies one inverse Doppler factor, giving precisely the weight of $\retboost_\ell$ in \eqn{ds:eq:momentBoostDef}. Through second order in $t$ we obtain
\begin{align}
 \widehat F(t)&=\retboost_0-p(3-\boost)\wk(t+t^2)\,\retboost_1\nonumber\\
 &\quad+\frac{p^2}{2}(3-\boost)(4-\boost)(\wk)^2t^2\,\retboost_2+\mathcal O(t^3).
 \label{ds:eq:tExpansion}
\end{align}
Comparing with \eqn{ds:eq:seriesStart} gives $\widehat{\mathcal A}_0=\retboost_0$ and
\begin{equation}
 \widehat{\mathcal A}_1=-p\wk\,\retboost_1,\qquad
 \widehat{\mathcal A}_2=-\frac{2p\wk}{4-\boost}\,\retboost_1
                  +p^2(\wk)^2\,\retboost_2.
 \label{ds:eq:twoA}
\end{equation}
The dipole in $\widehat{\mathcal A}_2$ comes from the $t^2$ term in $z$, whereas the quadrupole comes from $z^2$.

\subsection{The two dipole terms in the second moment}
\label{ds:sec:firstTwo}
Before the boost acts, $\sst$ is evaluated at $\omega_0$, giving $-\wk(1+\sst)=\sst/\omega_0$. For $m=1$ this immediately gives the dipole $p\retboost_1[S_1/\omega_0]$ in \eqn{ds:eq:twoFirst}. For $m=2$ both $h=1$ and $h=2$ in \eqn{ds:eq:Adef} contribute to the dipole,
\begin{align}
 2\int_0^2\!\diff\wk\,\widehat{\mathcal A}_1[\sst(1+\sst)K]
 &=2p\retboost_1\!\left[\frac{S_2}{\omega_0}\right],\nonumber\\
 \int_0^2\!\diff\wk\,\widehat{\mathcal A}_2[(1+\sst)^2 K]
 &=2p\frac{\retboost_1}{4-\boost}\left[\frac{S_1+S_2}{\omega_0}\right]
 +p^2\retboost_2\!\left[\frac{S_2}{\omega_0^2}\right].
 \label{ds:eq:threeTerms}
\end{align}
In the second line, $-\wk(1+\sst)^2=\sst(1+\sst)/\omega_0$ gives the combination $S_1+S_2$ in the dipole. For the quadrupole, $(\wk)^2(1+\sst)^2=\sst^2/\omega_0^2$ gives $S_2$ alone. Adding the monopole $\retboost_0 S_2$ gives \eqn{ds:eq:directSecond}.

\subsection{Legendre projection at arbitrary order}
\label{ds:sec:projection}
The same projection holds for every $\ell\geq0$,
\begin{equation}
 \left(\frac1r\partial_r\right)^\ell\int_{-1}^1 g(rv)\,\diff v
 =\frac{1}{r^\ell}\int_{-1}^1 P_\ell(v)\,g^{(\ell)}(rv)\,\diff v .
 \label{ds:eq:radial}
\end{equation}
For $\ell=0$ this follows from $P_0=1$. For the induction step, use $\ell P_\ell=\partial_v(P_{\ell+1}-vP_\ell)$ and integrate by parts. Since $P_{\ell+1}-vP_\ell$ vanishes at $v=\pm1$,
\[
 -\ell\int_{-1}^1 P_\ell\,g^{(\ell)}(rv)\,\diff v
 =r\int_{-1}^1 (P_{\ell+1}-vP_\ell)\,g^{(\ell+1)}(rv)\,\diff v .
\]
The term in $vP_\ell$ cancels the one from differentiating $g^{(\ell)}(rv)$ in \eqn{ds:eq:radial}, proving the result for $\ell+1$.

At $r=1$, $g^{(\ell)}(v)=(-p)^\ell(3-\boost)_\ell(\gamma+pv)^{\boost-3-\ell}$. Expanding \eqn{ds:eq:directGen} in $z=\wk t(1+t)$ thus gives
\begin{equation}
 \widehat F(t)=\sum_{\ell=0}^m\frac{[-p\wk t(1+t)]^\ell}{\ell!}(3-\boost)_\ell
 \,\retboost_\ell+\mathcal O(t^{m+1}).
 \label{ds:eq:angularExpansion}
\end{equation}
Thus only multipoles $\lceil h/2\rceil\leq\ell\leq h$ contribute to the coefficient of $t^h$.
\newpage
\noindent The coefficient of $t^h$ in $t^\ell(1+t)^\ell$ is $\binom{\ell}{a}$ for $h=\ell+a$ and $0\leq a\leq \ell$. Comparing with \eqn{ds:eq:seriesStart} and using $\binom mh h!/\ell!=\binom{m}{\ell}\binom{m-\ell}a a!$ yields
\begin{equation}
 \binom mh\widehat{\mathcal A}_h
 =\sum_{\substack{\ell+a=h\\0\le a\le \ell}}\binom{m}{\ell}\binom{m-\ell}a\binom{\ell}{a}
 \frac{a!(-p\wk)^\ell}{(\ell+3-\boost)_a}\,
 \retboost_\ell .
 \label{ds:eq:angularCoefficients}
\end{equation}
In \eqn{ds:eq:Adef} we use $-\wk(1+\sst)=\sst/\omega_0$ and $h=\ell+a$. Expanding the remaining factor $(1+\sst)^a$ and using \eqn{eq:restFrameMoments} gives
\[
 \int_0^2(-\wk)^\ell\sst^{m-h}(1+\sst)^h K\,\diff\wk
 =\frac{1}{\omega_0^\ell}\int_0^2 \sst^{m-a}(1+\sst)^a K\,\diff\wk
 =\frac{1}{\omega_0^\ell}\sum_{b=0}^a\binom ab S_{m-b}.
\]
We bring the overall factor $\omega_0^{-\ell}$ inside the brackets using the operator identity
\[
 \omega_0^{-\ell}\,\frac{1}{(3-\boost)_a}
 =\frac{1}{(\ell+3-\boost)_a}\,\omega_0^{-\ell}.
\]
At fixed $\ell$, the conditions $a\leq \ell$ and $\ell+a\leq m$ give $0\leq a\leq\min(\ell,m-\ell)$. Factoring out $\binom{m}{\ell} p^\ell\retboost_\ell$ gives \eqn{ds:eq:allFixed} with
\begin{equation}
 \boxed{\displaystyle
 R_\ell^{(m)}=\sum_{a=0}^{\min(\ell,m-\ell)}
 \binom{\ell}{a}\binom{m-\ell}a\frac{a!}{(\ell+3-\boost)_a}
 \left[\sum_{b=0}^{a}\binom ab\frac{S_{m-b}}{\omega_0^\ell}\right].}
 \label{ds:eq:directInputs}
\end{equation}
Each rest-frame moment is thus rescaled before the inverse operator acts. Since $S_{m-b}/\omega_0^\ell$ starts at order $\omega_0^{m-b-\ell}$ and $b\leq\min(\ell,m-\ell)$, the lowest power in $R_\ell^{(m)}$ is $\max(0,m-2\ell)$. For $m=2\ell$, $S_\ell/\omega_0^\ell$ already starts at zeroth order (see appendix~\ref{ds:app:inputList}).

Using the operator identity in reverse restores the denominator $(3-\boost)_a$. The symmetry of $\omega_0^\ell R_\ell^{(m)}$ under $\ell\leftrightarrow m-\ell$ then gives \eqn{ds:eq:inputSymmetry}.

\subsection{Recurrence for the input spectra}
\label{ds:sec:inputs}
We collect the coefficient of $S_{m-b}$ in $\omega_0^\ell R_\ell^{(m)}$. Write $c_{m\ell b}=b!\binom{\ell}{b}\binom{m-\ell}b$, with out-of-range coefficients set to zero. For $0\leq b\leq\min(\ell,m-\ell)$, setting $a=b+k$ and applying Vandermonde's identity gives
\[
 \sum_{a\geq b}\frac{c_{m\ell a}}{(x)_a}\binom ab
 =\frac{c_{m\ell b}}{(x)_b}
 \frac{\sum_{k\geq0}\binom{x+\ell-1}{\ell-b-k}\binom{m-\ell-b}{k}}{\binom{x+\ell-1}{\ell-b}}
 =c_{m\ell b}\frac{(x)_{m-b}}{(x)_\ell(x)_{m-\ell}} .
\]
Put $x=3-\boost$. Multiplying the coefficients for $\ell$ and $\ell-1$ by $x+\ell-1$ and $x+m-\ell$, respectively, gives the common denominator $(x)_{\ell-1}(x)_{m-\ell}$. The difference of the numerators follows from Pascal's identity,
\[
 c_{m\ell b}-c_{m,\ell-1,b}=(m-2\ell+1)c_{m-1,\ell-1,b-1}.
\]
Since $S_{m-b}=S_{(m-1)-(b-1)}$, the difference selects the input of order $m-1$, giving
\[
 (\ell+2-\boost)\omega_0^\ell R_\ell^{(m)}=(m-\ell+3-\boost)\omega_0^{\ell-1}R_{\ell-1}^{(m)}
 +(m-2\ell+1)\omega_0^{\ell-1}R_{\ell-1}^{(m-1)}.
\]
Commuting $\omega_0^{\ell-1}$ to the left with $\boost\,\omega_0^r=\omega_0^r(\boost-r)$ and cancelling it yields, for $1\leq \ell\leq m$,
\begin{equation}
 (2\ell+1-\boost)\left[\omega_0 R_\ell^{(m)}-R_{\ell-1}^{(m)}\right]
 =(m-2\ell+1)\left[R_{\ell-1}^{(m)}+R_{\ell-1}^{(m-1)}\right].
 \label{ds:eq:inputLadder}
\end{equation}
Finally, $\omega_0^{-1}(2\ell+1-\boost)^{-1}=(2\ell+2-\boost)^{-1}\omega_0^{-1}$ puts the division by $\omega_0$ inside the brackets, as in \eqn{ds:eq:directRec}.
\endgroup
\clearpage

\section{Explicit forms of the \texorpdfstring{$R_\ell^{(m)}$}{R} polynomials}
\label{ds:app:inputList}
We list the inputs to eqs.~\eqref{ds:eq:allFixed} and~\eqref{ds:eq:allThermal} through $m=6$, first at arbitrary recoil and then as Taylor polynomials in $\omega_0$. For all $m$,
\begin{equation}
 R_0^{(m)}=S_m,\qquad R_m^{(m)}=\frac{S_m}{\omega_0^m},\qquad
 R_{m-\ell}^{(m)}=\omega_0^{2\ell-m} R_\ell^{(m)},\quad 0\leq \ell\leq\lfloor m/2\rfloor.
 \label{ds:eq:inputEnds}
\end{equation}
This covers $m=0,1$. For $2\leq m\leq6$, symmetry leaves nine independent inputs.

\subsection{Exact expressions}
\label{ds:sec:exactInputs}
In \eqn{ds:eq:directInputs} we collect terms with the same $S_{m-b}$ as in section~\ref{ds:sec:inputs}. With $\boost=-\omega_0\partial_{\omega_0}$ and $(x)_k=x(x+1)\cdots(x+k-1)$, we find
\begin{align}
 R_1^{(m)}=\omega_0^{m-2}R_{m-1}^{(m)}&=\frac{1}{4-\boost}
 \left[(m+3-\boost)\frac{S_m}{\omega_0}+(m-1)\frac{S_{m-1}}{\omega_0}\right],\quad m\geq2,
 \label{ds:eq:Rdipole}\\
 R_2^{(m)}=\omega_0^{m-4}R_{m-2}^{(m)}&=\frac{1}{(5-\boost)_2}\bigg[(m+3-\boost)_2\frac{S_m}{\omega_0^2}
 +2(m-2)(m+3-\boost)\frac{S_{m-1}}{\omega_0^2}\nonumber\\
 &\hspace{6.6em}{}+(m-2)(m-3)\frac{S_{m-2}}{\omega_0^2}\bigg],\quad m\geq4 .
 \label{ds:eq:Rquadrupole}
\end{align}
The only additional independent input through $m=6$ is
\begin{equation}
 R_3^{(6)}=\frac{1}{(6-\boost)_3}
 \left[(9-\boost)_3\frac{S_6}{\omega_0^3}
 +9(9-\boost)_2\frac{S_5}{\omega_0^3}
 +18(9-\boost)\frac{S_4}{\omega_0^3}
 +6\frac{S_3}{\omega_0^3}\right].
 \label{ds:eq:Roctupole}
\end{equation}
Together with the endpoints and symmetry in \eqn{ds:eq:inputEnds}, these expressions determine all $R_\ell^{(m)}$ through $m=6$. In particular, $R_4^{(6)}=R_2^{(6)}/\omega_0^2$ and $R_5^{(6)}=R_1^{(6)}/\omega_0^4$.

\subsection{Low-frequency polynomials}
\label{ds:sec:inputPolynomials}
Using \eqn{eq:restShiftTaylor} and $\boost\,\omega_0^n=-n\omega_0^n$, we find through fifth order
\begin{align*}
 &R_1^{(2)}\simeq -\frac{1}{4}+\frac{63}{25}\omega_0-\frac{763}{60}\omega_0^2+\frac{12\,528}{245}\omega_0^3-\frac{1\,265}{7}\omega_0^4+\frac{110\,552}{189}\omega_0^5,\\[1pt]
 &R_2^{(3)}=\frac{R_1^{(3)}}{\omega_0}\simeq \frac{14}{25}-\frac{88}{15}\omega_0+\frac{8\,488}{245}\omega_0^2-\frac{1\,115}{7}\omega_0^3+\frac{119\,384}{189}\omega_0^4-\frac{169\,876}{75}\omega_0^5,\\[1pt]
 &R_3^{(4)}=\frac{R_1^{(4)}}{\omega_0^2}\simeq -\frac{11}{10}+\frac{640}{49}\omega_0-\frac{621}{7}\omega_0^2+\frac{29\,048}{63}\omega_0^3-\frac{152\,684}{75}\omega_0^4+\frac{14\,583\,296}{1\,815}\omega_0^5,\\[1pt]
 &R_2^{(4)}\simeq \frac{7}{75}-\frac{44}{21}\omega_0+\frac{4\,661}{245}\omega_0^2-\frac{7\,325}{63}\omega_0^3+\frac{538\,984}{945}\omega_0^4-\frac{2\,002\,084}{825}\omega_0^5,\\[1pt]
 &R_4^{(5)}=\frac{R_1^{(5)}}{\omega_0^3}\simeq \frac{512}{245}-\frac{198}{7}\omega_0+\frac{41\,176}{189}\omega_0^2-\frac{94\,948}{75}\omega_0^3+\frac{11\,203\,072}{1\,815}\omega_0^4-\frac{1\,465\,088}{55}\omega_0^5,\\[1pt]
 &R_3^{(5)}=\frac{R_2^{(5)}}{\omega_0}\simeq -\frac{11}{35}+\frac{288}{49}\omega_0-\frac{380}{7}\omega_0^2+\frac{22\,280}{63}\omega_0^3-\frac{139\,972}{75}\omega_0^4+\frac{3\,100\,160}{363}\omega_0^5,\\[1pt]
 &R_5^{(6)}=\frac{R_1^{(6)}}{\omega_0^4}\simeq -\frac{55}{14}+\frac{1\,624}{27}\omega_0-\frac{7\,786}{15}\omega_0^2+\frac{6\,061\,568}{1\,815}\omega_0^3-\frac{981\,488}{55}\omega_0^4+\frac{155\,581\,440}{1\,859}\omega_0^5,\\[1pt]
 &R_4^{(6)}=\frac{R_2^{(6)}}{\omega_0^2}\simeq \frac{192}{245}-\frac{44}{3}\omega_0+\frac{135\,656}{945}\omega_0^2-\frac{829\,864}{825}\omega_0^3+\frac{10\,377\,728}{1\,815}\omega_0^4-\frac{20\,099\,072}{715}\omega_0^5,\\[1pt]
 &R_3^{(6)}\simeq -\frac{11}{280}+\frac{32}{21}\omega_0-\frac{2\,264}{105}\omega_0^2+\frac{31\,144}{165}\omega_0^3-\frac{1\,027\,327}{825}\omega_0^4+\frac{12\,368\,384}{1\,815}\omega_0^5.
\end{align*}
For example, $R_2^{(3)}$ tends to $14/25$ in the Thomson limit, while $R_1^{(3)}$ vanishes linearly.
\clearpage

\begingroup
\setlength{\abovedisplayskip}{3pt plus 1pt minus 2pt}
\setlength{\belowdisplayskip}{3pt plus 1pt minus 2pt}
\setlength{\abovedisplayshortskip}{1pt}
\setlength{\belowdisplayshortskip}{2pt}
\linespread{1.00}\selectfont
\section{Return boosts at fixed electron momentum}
\label{ds:app:boostAnalytic}
We use the boost operator formalism~\citep{ChlubaBO25,Hoey2026Kompaneets} to derive closed forms for $\retboost_\ell$. Equation~\eqref{ds:eq:boostShift} generates successive multipoles. Equation~\eqref{ds:eq:boostPolynomial} gives the exact action on frequency powers, while \eqn{ds:eq:operatorSeries} gives the momentum expansion that is crucial for appendix~\ref{ds:app:operators}.

\subsection{Exact return boosts and multipole recurrence}
\label{ds:sec:exactReturn}
With $v=\vstar$ and $D=(\gamma+pv)^{-1}$, the aberration Jacobian and relative flux in \eqn{ds:eq:momentBoostDef} supply $D^3/\gamma$. The extra factor $D^\ell$ gives Doppler weight $d=-1-\ell$. Setting $D_\pm=\gamma\pm p$ and $\boost=-\omega_0\partial_{\omega_0}$, we use $f(D\omega_0)=D^{-\boost}f(\omega_0)$ to write
\bsub
\begin{align}
 \retboost_0&=\frac{{}^{-1}\weightedboost^{\,0}_{00}(-p,\omega_0)}{\gamma}
 =\frac{1}{2p\gamma}\int_{D_-}^{D_+}\!D^{1-\boost}\diff D
 =\frac{D_+^{2-\boost}-D_-^{2-\boost}}{2p\gamma(2-\boost)} ,
 \label{ds:eq:monopolePower}\\
 \retboost_\ell&=\frac{{}^{-1-\ell}\weightedboost^{\,0}_{0\ell}(-p,\omega_0)}{\gamma\sqrt{2\ell+1}}
 =\frac{1}{2p\gamma}\int_{D_-}^{D_+}
 D^{1+\ell-\boost}\,P_\ell\!\left(\frac{D^{-1}-\gamma}{p}\right)\diff D .
 \label{ds:eq:dopplerIntegral}
\end{align}
\esub
For $\omega_0^{-2}$ the quotient in \eqn{ds:eq:monopolePower} becomes $\ln(D_+/D_-)/(2p\gamma)$ by continuity~\citep{Hoey2026kSZ}. At $p=0$ we have $\retboost_\ell=\delta_{\ell0}$ and $\Sigma_m=S_m$. Expanding $P_\ell$ about $-\gamma/p$ in \eqn{ds:eq:dopplerIntegral} gives a finite sum of monopole boosts,
\[
 \retboost_\ell=\frac{1}{\gamma}\sum_{a=0}^\ell\frac{P_\ell^{(a)}(-\gamma/p)}{a!\,p^a}\,\cdot\,
 {}^{a-\ell-1}\weightedboost^{\,0}_{00}(-p,\omega_0),\qquad p>0 .
\]
Here $P_\ell^{(a)}$ denotes the $a$th derivative. By \eqn{ds:eq:dopplerIntegral}, $\omega_0^{-r}\retboost_\ell\,\omega_0^r$ inserts $D^r$, shifting the Doppler weight to $-1-\ell-r$. For $r=1$, put $a=\gamma+pv$. Since $P_{\ell+1}-vP_\ell$ vanishes at $v=\pm1$ and has derivative $\ell P_\ell$, integration by parts gives
\[
 p(\ell+3-\boost)\int_{-1}^1 (P_{\ell+1}-vP_\ell)a^{\boost-\ell-4}\,\diff v
 =\ell\int_{-1}^1 P_\ell\,a^{\boost-\ell-3}\,\diff v .
\]
Substituting $pv=a-\gamma$ and identifying the return boosts yields
\begin{equation}
 p\,\retboost_{\ell+1}=\frac{2\ell+3-\boost}{\ell+3-\boost}\,\retboost_\ell
 -\gamma\,\omega_0^{-1}\retboost_\ell\,\omega_0,\qquad \ell\geq0.
 \label{ds:eq:boostShift}
\end{equation}
For small $p$, \eqn{ds:eq:boostPolynomial} avoids subtracting nearly equal terms. To derive it we use Rodrigues' formula in \eqn{ds:eq:momentBoostDef}.\footnote{As in section~\ref{ds:sec:rateOnly}, the rising and falling factorials are $(x)_k=\prod_{a=0}^{k-1}(x+a)=x(x+1)\cdots(x+k-1)$ and $x^{\underline{k}}=\prod_{a=0}^{k-1}(x-a)=x(x-1)\cdots(x-k+1)$, with $(x)_0=x^{\underline{0}}=1$.} Transferring the $\ell$ derivatives to the spectrum and its weight gives
\[
 \partial_v^\ell\!\left[a^{-3-\ell}f(\omega_0/a)\right]
 =(-p)^\ell a^{-3-2\ell}(\ell+3-\boost)_\ell f(\omega_0/a).
\]
The zeros of $(1-v^2)^\ell$ at $v=\pm1$ remove all boundary terms. Thus
\begin{equation}
 \retboost_\ell f=\frac{(-p)^\ell}{2\gamma\,2^\ell \ell!}\int_{-1}^1
 \frac{(1-v^2)^\ell}{a^{3+2\ell}}\,(\ell+3-\boost)_\ell f(\omega_0/a)\,\diff v .
 \label{ds:eq:legendreBoost}
\end{equation}
For $f(\omega_0)=\omega_0^n$ we have $\boost f=-nf$. Setting $D=a^{-1}=\gamma+pu$ in \eqn{ds:eq:legendreBoost} gives $1-v^2=(1-u^2)/D^2$ and $\diff v=-\diff u/D^2$, so that
\begin{equation}
 \retboost_\ell\,\omega_0^n=\frac{(-p)^\ell(n+\ell+3)_\ell\,\omega_0^n}{2\gamma\,2^\ell \ell!}
 \int_{-1}^1(1-u^2)^\ell(\gamma+pu)^{n+1}\,\diff u .
 \label{ds:eq:finiteAngle}
\end{equation}
For integer $n\geq0$ only $u^{2a}$ with $a\leq N=\lceil n/2\rceil$ contribute. Using $\mathrm B(a+1/2,\ell+1)=\mathrm B(1/2,\ell+1)(1/2)_a/(\ell+3/2)_a$ and $\gamma^{n-2a}=\gamma^{n-2N}(1+p^2)^{N-a}$ gives
\begin{equation}
 \retboost_\ell\,\omega_0^n
 =\frac{(-p)^\ell(n+\ell+3)_\ell\,\omega_0^n}{(2\ell+1)!!\,\gamma^{2N-n}}
 \sum_{a=0}^{N}\!\binom{n+1}{2a}\frac{(1/2)_a\,p^{2a}}{(\ell+3/2)_a}(1+p^2)^{N-a}.
 \label{ds:eq:onePower}
\end{equation}
The recoil series converges over the full Doppler interval for $2\omega_0D_+<1$. The integral in \eqn{ds:eq:legendreBoost} holds at arbitrary recoil.

\pagebreak[1]
To collect powers of $p^2$, we use $\binom{n+1}{2a}(1/2)_a=(-h)_a(h-n-1/2)_a/a!$ for either $h=n/2$ or $h=(n+1)/2$. Since $(-h)_a\binom{h-a}{k-a}=(-k)_a\binom hk$, the Chu--Vandermonde identity gives
\begin{equation}
 \sum_{a=0}^k\binom{n+1}{2a}\frac{(1/2)_a}{(\ell+3/2)_a}\binom{h-a}{k-a}
 =\binom hk\frac{(\ell+2+n-h)_k}{(\ell+3/2)_k}.
 \label{ds:eq:binomPower}
\end{equation}
Taking $h=N$ gives the exact action on a frequency power for arbitrary $p$,
\begin{equation}
 \retboost_\ell\,\omega_0^n
 =\frac{(-p)^\ell(n+\ell+3)_\ell\,\omega_0^n}{(2\ell+1)!!\,\gamma^{2N-n}}
 \sum_{k=0}^{N}\binom Nk\frac{(\ell+2+n-N)_k}{(\ell+3/2)_k}\,p^{2k}.
 \label{ds:eq:boostPolynomial}
\end{equation}
The sum is a polynomial of degree $N$ in $p^2$. For odd $n$ the remaining factor $1/\gamma$ has an infinite Taylor series for $|p|<1$. To treat both parities together, we return to \eqn{ds:eq:onePower} and write \mbox{$\gamma^{n-2N}(1+p^2)^{N-a}=(1+p^2)^{n/2-a}$}. Thus \eqn{ds:eq:binomPower} with $h=n/2$ gives the coefficient of $p^{2k}$ in the sum,
\[
 \binom{n/2}{k}\frac{(\ell+2+n/2)_k}{(\ell+3/2)_k}
 =\prod_{b=1}^k\frac{(\ell+2+n)^2-(\ell+2b)^2}{2b(2\ell+2b+1)} .
\]
Each coefficient is a polynomial in $n$, so we can substitute $n=-\boost$ term by term. Using \mbox{$(-1)^\ell(\ell+3-\boost)_\ell=(\boost-\ell-3)^{\underline \ell}$} gives the operator expansion about $p=0$,
\begin{equation}
 \boxed{\displaystyle
 \retboost_\ell=\frac{p^\ell(\boost-\ell-3)^{\underline \ell}}{\prod_{a=1}^\ell(2a+1)}
 \sum_{k=0}^{\infty}p^{2k}
 \prod_{b=1}^{k}\frac{(\ell+2-\boost)^2-(\ell+2b)^2}{2b(2\ell+2b+1)} .}
 \label{ds:eq:operatorSeries}
\end{equation}
An empty product equals unity. To generate the explicit expressions in appendix~\ref{ds:app:operators}, we factor the numerator as \mbox{$-(\boost+2b-2)(2\ell+2b+2-\boost)$}.

\subsection{Recurrence for the contributions to the moments}
\label{ds:sec:lowering}
To relate successive contributions $Q_\ell^{(m)}=p^\ell\retboost_\ell R_\ell^{(m)}$ in section~\ref{ds:sec:rateOnly}, we return to \eqn{ds:eq:legendreBoost} and integrate over $D$. With $\gamma_{\min}(D)=(D+D^{-1})/2$ we have $p^2(1-v^2)=2[\gamma-\gamma_{\min}(D)]/D$, so that
\begin{equation}
 p^\ell\retboost_\ell f=\frac{(-1)^\ell}{2p\gamma}
 \int_{D_-}^{D_+} D^{1+\ell}\,\frac{[\gamma-\gamma_{\min}(D)]^\ell}{\ell!}\,
 (\ell+3-\boost)_\ell f(D\omega_0)\,\diff D .
 \label{ds:eq:thermalAngle}
\end{equation}
For $\ell\geq1$ the integrand vanishes at both endpoints since $\gamma_{\min}(D_\pm)=\gamma$. For a $p$-independent spectrum $f$ we multiply \eqn{ds:eq:thermalAngle} by $p\gamma$ and differentiate at fixed $\omega_0$. Only $[\gamma-\gamma_{\min}(D)]^\ell$ contributes. Using $\partial_p\gamma=p/\gamma$ and
\[
 (\ell+3-\boost)_\ell=(\ell+3-\boost)_{\ell-1}(2\ell+2-\boost),\qquad
 (\ell+2-\boost)_{\ell-1}\omega_0=\omega_0(\ell+3-\boost)_{\ell-1},
\]
we identify the return boost of order $\ell-1$,
\begin{equation}
 \partial_p\!\left[p\gamma\,p^\ell\retboost_\ell f\right]
 =-\frac{p^2}{\omega_0}\,p^{\ell-1}\retboost_{\ell-1}
 \left[\omega_0(2\ell+2-\boost)f\right].
 \label{ds:eq:lowerBoost}
\end{equation}
For $f=R_\ell^{(m)}$ the factor $2\ell+2-\boost$ cancels the inverse operator in \eqn{ds:eq:directRec}. Indeed, using $\omega_0(2\ell+2-\boost)=(2\ell+1-\boost)\omega_0$ in \eqn{ds:eq:inputLadder} gives
\[
 \omega_0(2\ell+2-\boost)R_\ell^{(m)}
 =(m+2-\boost)R_{\ell-1}^{(m)}+(m-2\ell+1)R_{\ell-1}^{(m-1)}.
\]
Since $\boost$ commutes with $\retboost_{\ell-1}$, we obtain for $1\leq \ell\leq m$
\begin{equation}
 \boxed{\displaystyle
 \partial_p(p\gamma Q_\ell^{(m)})
 =-\frac{p^2}{\omega_0}\left[(m+2-\boost)Q_{\ell-1}^{(m)}+(m-2\ell+1)Q_{\ell-1}^{(m-1)}\right].}
 \label{ds:eq:combined}
\end{equation}
Integrating from $p=0$ gives \eqn{ds:eq:momentumLadder}. Factoring out the momentum integrals gives the recurrence~\eqref{ds:eq:qRate} and the polynomial acting on $\Sigma_0$ in \eqn{ds:eq:ratePolynomial}. Section~\ref{ds:sec:thermalRateOnly} shows how thermal averaging then gives \eqn{ds:eq:thermalLadder}.
\endgroup
\clearpage

\begingroup
\setlength{\abovedisplayskip}{5pt plus 1pt minus 2pt}
\setlength{\belowdisplayskip}{5pt plus 1pt minus 2pt}
\setlength{\abovedisplayshortskip}{2pt}
\setlength{\belowdisplayshortskip}{3pt}
\section{Explicit forms of the return operator}
\label{ds:app:operators}
\label{ds:sec:operatorList}
With $\boost=-\omega_0\partial_{\omega_0}$, we evaluate the falling factorial in \eqn{ds:eq:operatorSeries} by starting at $\boost-\ell-3$ and subtracting one at each step. For example,
\[
 \begin{aligned}
 (\boost-5)^{\underline{2}}&=(\boost-5)(\boost-6),\\
 (\boost-6)^{\underline{3}}&=(\boost-6)(\boost-7)(\boost-8),\\
 (\boost-7)^{\underline{4}}&=(\boost-7)(\boost-8)(\boost-9)(\boost-10).
 \end{aligned}
\]
On $\omega_0^n$ we replace $\boost$ by $-n$. For a constant, the factor with $b=1$ vanishes, leaving only the term with $k=0$. The three examples above then give
\[
 \begin{aligned}
 \retboost_2\,1&=\frac{p^2}{15}(-5)(-6)=2p^2,\\
 \retboost_3\,1&=\frac{p^3}{105}(-6)(-7)(-8)=-\frac{16}{5}p^3,\\
 \retboost_4\,1&=\frac{p^4}{945}(-7)(-8)(-9)(-10)=\frac{16}{3}p^4.
 \end{aligned}
\]
The combination $p^\ell\retboost_\ell$ in \eqn{ds:eq:allFixed} starts at order $p^{2\ell}$. Thus only $\retboost_0,\ldots,\retboost_4$ contribute to the moments through $p^8$.
\par\smallskip\noindent\textit{Return boosts through $p^8$.}
We count the leading $p^\ell$ in each $\retboost_\ell$. The first omitted power is $p^{10}$ for even $\ell$ and $p^9$ for odd $\ell$.
\begingroup
\setlength{\jot}{3pt}
\medmuskip=3mu
\setlength{\abovedisplayskip}{10pt}
\begin{align*}
\retboost_0&\simeq 1+\frac{p^2}{6}\,\boost(\boost-4)\begin{aligned}[t]&\bigg[1-\frac{p^2}{20}\,(2+\boost)(6-\boost)+\frac{p^4}{840}\,(2+\boost)(4+\boost)(6-\boost)(8-\boost)\\[3pt]
&\quad {}-\frac{p^6}{60\,480}\,(2+\boost)(4+\boost)(6+\boost)(6-\boost)(8-\boost)(10-\boost)\bigg],\end{aligned}\\[11pt]
\retboost_1&\simeq \frac{p}{3}\,(\boost-4)\begin{aligned}[t]&\bigg[1-\frac{p^2}{10}\,\boost(6-\boost)+\frac{p^4}{280}\,\boost(2+\boost)(6-\boost)(8-\boost)\\[3pt]
&\quad {}-\frac{p^6}{15\,120}\,\boost(2+\boost)(4+\boost)(6-\boost)(8-\boost)(10-\boost)\bigg],\end{aligned}\\[11pt]
\retboost_2&\simeq \frac{p^2}{15}\,(\boost-5)^{\underline{2}}\begin{aligned}[t]&\bigg[1-\frac{p^2}{14}\,\boost(8-\boost)+\frac{p^4}{504}\,\boost(2+\boost)(8-\boost)(10-\boost)\\[3pt]
&\quad {}-\frac{p^6}{33\,264}\,\boost(2+\boost)(4+\boost)(8-\boost)(10-\boost)(12-\boost)\bigg],\end{aligned}\\[11pt]
\retboost_3&\simeq \frac{p^3}{105}\,(\boost-6)^{\underline{3}}\bigg[1-\frac{p^2}{18}\,\boost(10-\boost)+\frac{p^4}{792}\,\boost(2+\boost)(10-\boost)(12-\boost)\bigg],\\[11pt]
\retboost_4&\simeq \frac{p^4}{945}\,(\boost-7)^{\underline{4}}\bigg[1-\frac{p^2}{22}\,\boost(12-\boost)+\frac{p^4}{1144}\,\boost(2+\boost)(12-\boost)(14-\boost)\bigg],\\[11pt]
\retboost_5&\simeq \frac{p^5}{10\,395}\,(\boost-8)^{\underline{5}}\bigg[1-\frac{p^2}{26}\,\boost(14-\boost)\bigg],\qquad \retboost_6\simeq \frac{p^6}{135\,135}\,(\boost-9)^{\underline{6}}\bigg[1-\frac{p^2}{30}\,\boost(16-\boost)\bigg],\\[11pt]
\retboost_7&\simeq \frac{p^7}{2\,027\,025}\,(\boost-10)^{\underline{7}},\hspace{8.83em}\retboost_8\simeq \frac{p^8}{34\,459\,425}\,(\boost-11)^{\underline{8}}.
\end{align*}
\endgroup
\par\smallskip\noindent
We can use the explicit formula in \eqn{ds:eq:operatorSeries} to generate higher boost operators as needed.
\endgroup
\clearpage

\begingroup
\setlength{\abovedisplayskip}{5pt plus 1pt minus 2pt}
\setlength{\belowdisplayskip}{5pt plus 1pt minus 2pt}
\setlength{\abovedisplayshortskip}{3pt}
\setlength{\belowdisplayshortskip}{3pt}
\section{Reduction of the moment polynomials to monopole operators}
\label{ds:app:monopolePolynomials}
We solve the recurrence in \eqn{ds:eq:qRate} in terms of the monopole operators $q_0^{(j)}$ given by \eqn{ds:eq:explicitMonopole}. For $0\leq\ell\leq m$ we find
\begin{equation}
 q_\ell^{(m)}=\sum_{r=0}^{\min(\ell,m-\ell)}
 r!\binom{\ell}{r}\binom{m-\ell}{r}
 (m+3-\ell-\boost)_{\ell-r}\,q_0^{(m-r)} .
 \label{ds:eq:monopoleReduction}
\end{equation}
To verify \eqn{ds:eq:monopoleReduction}, start at $\ell=0$ and insert the sum for $\ell-1$ in \eqn{ds:eq:qRate}. Both terms multiplying $q_0^{(m-r)}$ contain the same rising factorial $(m+3-\ell-\boost)_{\ell-r}$. The remaining coefficients $c_{\ell r}^{(m)}=r!\binom{\ell}{r}\binom{m-\ell}{r}$ satisfy
\[
 c_{\ell r}^{(m)}=c_{\ell-1,r}^{(m)}+(m-2\ell+1)c_{\ell-1,r-1}^{(m-1)},
\]
with coefficients outside the summation range set to zero. Thus $\Sigma_m$ only involves $q_0^{(j)}$ with $\lceil m/2\rceil\leq j\leq m$.

Write $X=-\momint/\omega_0$ and $\widehat L_j=1+X(j+2-\boost)$. Since $\boost X=X(\boost+1)$, the order of the factors matters. In particular,
\[
 [X(j+2-\boost)]^b=X^b(j+3-b-\boost)_b .
\]
Inserting \eqn{ds:eq:monopoleReduction} into \eqn{ds:eq:ratePolynomial} and setting $b=\ell-r$ gives
\[
 \binom{m}{\ell}c_{\ell r}^{(m)}=\frac{m!}{r!(m-2r)!}\binom{m-2r}{b}.
\]
At fixed $r$, the binomial theorem gives
\begin{equation}
 \widehat L_{m-r}^{\,m-2r}
 =\left[1+X(m-r+2-\boost)\right]^{m-2r}
 =\sum_{b=0}^{m-2r}\binom{m-2r}{b}X^b(m-r+3-b-\boost)_b .
 \label{ds:eq:returnPower}
\end{equation}
For $m=2r$ this is the identity operator. We thus obtain
\bsub
\label{ds:eq:momentFactorisation}
\begin{align}
 \Sigma_m&=\widehat M_m\Sigma_0,\label{ds:eq:monopoleMoment}\\
 \widehat M_m&=\sum_{r=0}^{\lfloor m/2\rfloor}
 \frac{m!}{r!(m-2r)!}\,X^r\widehat L_{m-r}^{\,m-2r}\,q_0^{(m-r)} .
 \label{ds:eq:monopolePolynomial}
\end{align}
\esub
The first seven polynomials are
\[
 \begin{aligned}
 \widehat M_0&=q_0^{(0)}=1,\\
 \widehat M_1&=\widehat L_1 q_0^{(1)},\\
 \widehat M_2&=\widehat L_2^2 q_0^{(2)}+2X q_0^{(1)},\\
 \widehat M_3&=\widehat L_3^3 q_0^{(3)}+6X\widehat L_2 q_0^{(2)},\\
 \widehat M_4&=\widehat L_4^4 q_0^{(4)}+12X\widehat L_3^2 q_0^{(3)}+12X^2 q_0^{(2)},\\
 \widehat M_5&=\widehat L_5^5 q_0^{(5)}+20X\widehat L_4^3 q_0^{(4)}+60X^2\widehat L_3 q_0^{(3)},\\
 \widehat M_6&=\widehat L_6^6 q_0^{(6)}+30X\widehat L_5^4 q_0^{(5)}+180X^2\widehat L_4^2 q_0^{(4)}+120X^3 q_0^{(3)}.
 \end{aligned}
\]
To obtain $\langle\Sigma_m\rangle_{\rm e}$ from \eqn{ds:eq:momentFactorisation}, we simply replace $X$ by $-\The/\omega_0=-1/q_{\rm e}$ throughout $\widehat M_m$, including in $\widehat L_j$, and $\Sigma_0$ by $\langle\Sigma_0\rangle_{\rm e}=\widehat H_0 S_0$ (see \eqn{ds:eq:thermalLadder}). At fixed $\The$ we then have $\widehat L_j=q_{\rm e}^{-j-2}(1-\partial_{q_{\rm e}})q_{\rm e}^{j+2}$. Using \eqn{ds:eq:thermalMonopole}, we obtain
\begin{equation}
 q_{\rm e}^{m+2}\langle\Sigma_m\rangle_{\rm e}=
 \sum_{r=0}^{\lfloor m/2\rfloor}\frac{(-1)^r m!}{r!(m-2r)!}
 (1-\partial_{q_{\rm e}})^{m-2r}
 \left[q_{\rm e}^{m-r+2}\widehat H_0 S_{m-r}\right].
 \label{ds:eq:thermalFactorisation}
\end{equation}
All orders use the same thermal return boost $\widehat H_0$ and the same differential operator $1-\partial_{q_{\rm e}}$.
\endgroup

\clearpage
\begingroup
\subsection{Explicit expressions for the moments at fixed electron momentum}
\label{ds:sec:fixedExpansions}
For electrons of fixed momentum $p$ and isotropically distributed velocities, we expand the unstimulated moments $\Sigma_m(\omega_0,p)$ in even powers of $p$. In \eqn{ds:eq:monopolePolynomial} we use
\[
 q_0^{(j)}\Sigma_0=\retboost_0 S_j,\qquad
 \momint\,p^{2a}=\frac{p^{2a+2}}{(2a+3)\gamma}.
\]
Each factor $X=-\momint/\omega_0$ raises the lowest power of $p$ by two and lowers the power of $\omega_0$ by one. Thus, to obtain the $p^4\omega_0^4$ terms, we need the rest-frame moments $S_j$ through $\omega_0^6$ in \eqn{eq:restShiftTaylor}. Keeping all terms $p^{2a}\omega_0^k$ with $0\leq a\leq2$ and $0\leq k\leq4$, we obtain
\bsub
\label{ds:eq:fixedSeries}
\begin{align}
 \Sigma_0&\simeq 1-2\omega_0+\frac{26}{5}\omega_0^2-\frac{133}{10}\omega_0^3+\frac{1\,144}{35}\omega_0^4
 +p^2\left(-\frac{5}{3}\omega_0+\frac{52}{5}\omega_0^2-\frac{931}{20}\omega_0^3+\frac{18\,304}{105}\omega_0^4\right)\nonumber\\[2pt]
 &\qquad\qquad+p^4\left(\frac{7}{12}\omega_0-\frac{8\,379}{400}\omega_0^3+\frac{18\,304}{105}\omega_0^4\right),\label{ds:eq:fixedSeries0}\\[8pt]
 \Sigma_1&\simeq -\omega_0+\frac{21}{5}\omega_0^2-\frac{147}{10}\omega_0^3+\frac{1\,616}{35}\omega_0^4
 +p^2\left(\frac{4}{3}-\frac{47}{6}\omega_0+\frac{189}{5}\omega_0^2-\frac{9\,551}{60}\omega_0^3+\frac{21\,152}{35}\omega_0^4\right)\nonumber\\[2pt]
 &\qquad\qquad+p^4\left(-\frac{553}{120}\omega_0+\frac{1\,176}{25}\omega_0^2-\frac{125\,613}{400}\omega_0^3+\frac{58\,752}{35}\omega_0^4\right),\label{ds:eq:fixedSeries1}\\[8pt]
 \Sigma_2&\simeq \frac{7}{5}\omega_0^2-\frac{44}{5}\omega_0^3+\frac{1\,364}{35}\omega_0^4
 +p^2\left(\frac{2}{3}-\frac{42}{5}\omega_0+\frac{161}{3}\omega_0^2-\frac{1\,886}{7}\omega_0^3+\frac{41\,008}{35}\omega_0^4\right)\nonumber\\[2pt]
 &\qquad\qquad+p^4\left(\frac{14}{5}-\frac{763}{25}\omega_0+\frac{5\,672}{25}\omega_0^2-\frac{95\,031}{70}\omega_0^3+\frac{245\,008}{35}\omega_0^4\right),\label{ds:eq:fixedSeries2}\\[8pt]
 \Sigma_3&\simeq -\frac{11}{5}\omega_0^3+\frac{128}{7}\omega_0^4
 +p^2\left(-\frac{14}{5}\omega_0+\frac{176}{5}\omega_0^2-\frac{3\,503}{14}\omega_0^3+\frac{28\,808}{21}\omega_0^4\right)\nonumber\\[2pt]
 &\qquad\qquad+p^4\left(\frac{84}{25}-\frac{1\,281}{25}\omega_0+\frac{15\,552}{35}\omega_0^2-\frac{826\,551}{280}\omega_0^3+\frac{115\,952}{7}\omega_0^4\right),\label{ds:eq:fixedSeries3}\\[8pt]
 \Sigma_4&\simeq \frac{128}{35}\omega_0^4
 +p^2\left(\frac{44}{5}\omega_0^2-\frac{2\,560}{21}\omega_0^3+\frac{101\,408}{105}\omega_0^4\right)\nonumber\\[2pt]
 &\qquad\qquad+p^4\left(\frac{28}{25}-\frac{176}{5}\omega_0+\frac{15\,408}{35}\omega_0^2-\frac{25\,744}{7}\omega_0^3+\frac{851\,808}{35}\omega_0^4\right) .\label{ds:eq:fixedSeries4}
\end{align}
\esub
The omitted terms are $\mathcal O(p^6)+\mathcal O(\omega_0^5)$. For $m=0,1,2$, the coefficients agree at all overlapping orders with those of Sarkar et al.~\citep[eqs.~(24), (27) and (30)]{CSpack2019}, who evaluated the third and fourth moments numerically.

In the Thomson limit the series terminate at the orders shown for $m=0,1,2$, whereas the first omitted terms in $\Sigma_3$ and $\Sigma_4$ are of order $p^6$. We have $\retboost_1\,1=-4p/3$ and $\retboost_2\,1=2p^2$ by \eqn{ds:eq:boostPolynomial}. The dipole and quadrupole in \eqn{ds:eq:directSecond} thus give
\[
 \Sigma_2(0,p)=-\frac{p}{2}\,\retboost_1\,1+\frac{7p^2}{5}\,\retboost_2\,1
 =\frac{2}{3}p^2+\frac{14}{5}p^4 .
\]
Averaging at fixed $q_{\rm e}=\omega_0/\The$ with $\langle p^2\rangle_{\rm e}\simeq3\The$, we recover $\langle\Sigma_1\rangle_{\rm e}\simeq(4-q_{\rm e})\The$ and $\langle\Sigma_2\rangle_{\rm e}\simeq2\The$, in agreement with Acharya et al.~\citep[eq.~(14)]{Acharya2021}. For the next two moments we also use $\langle p^4\rangle_{\rm e}\simeq15\The^2$ to obtain
\[
 \langle\Sigma_3\rangle_{\rm e}=\tfrac{42}{5}(6-q_{\rm e})\The^2+\mathcal O(\The^3),\qquad
 \langle\Sigma_4\rangle_{\rm e}=\tfrac{84}{5}\The^2+\mathcal O(\The^3).
\]
These terms enter the stimulated moments in section~\ref{ds:sec:stimFirstSecond}.
\par\endgroup

\clearpage
\begingroup
\setlength{\abovedisplayskip}{6pt plus 1pt minus 2pt}
\setlength{\belowdisplayskip}{6pt plus 1pt minus 2pt}
\setlength{\abovedisplayshortskip}{2pt}
\setlength{\belowdisplayshortskip}{3pt}
\section{Thermal averaging}
\label{ds:app:thermal}
\subsection{Thermal average of the return boosts}
\label{ds:sec:thermalAverage}
To average the return boosts, we insert \eqn{ds:eq:thermalAngle} into \eqn{ds:eq:thermalShiftDef}. Interchanging the $D$ and $p$ integrals and using $p\,\diff p=\gamma\,\diff\gamma$ leaves
\[
 \int_{\gamma_{\min}(D)}^\infty\mathrm e^{-\gamma/\The}
 \frac{[\gamma-\gamma_{\min}(D)]^\ell}{\ell!}\,\diff\gamma
 =\The^{\ell+1}\mathrm e^{-(D+D^{-1})/(2\The)} .
\]
The normalisation cancels one power of $\The$. The remaining integral over $D$ gives eqs.~\eqref{ds:eq:thermalReturn} and~\eqref{ds:eq:thermalShiftB}, including the factor $D^\ell$ from the return boost.

\subsection{Recurrences for the Bessel function ratios}
\label{ds:sec:ratios}
For $x=1/\The$, \eqn{ds:eq:thermalShiftB} gives $\widehat H_0\,\omega_0^n=H_n(\The)\,\omega_0^n$ with $H_n(\The)=K_{n+2}(x)/K_2(x)$. Setting $\nu=n+2$ to match the numerator in the Bessel recurrence~\citep[eq.~(9.6.26)]{Stegun1972} gives
\[
 K_{\nu+1}(x)=K_{\nu-1}(x)+\frac{2\nu}{x}K_\nu(x)
 \quad\Longrightarrow\quad
 K_{n+3}(x)=K_{n+1}(x)+2(n+2)\The K_{n+2}(x).
\]
Dividing by $K_2(x)$ gives the ratios $H_{n+1}$, $H_{n-1}$ and $H_n$, respectively, and hence
\begin{equation}
 H_{n+1}=H_{n-1}+2(n+2)\The H_n,\qquad n\ge1,\qquad H_0=1 .
 \label{ds:eq:cbHrec}
\end{equation}
We thus only need $H_1$ to start the recursion. For $x\gg1$ we have~\citep[eq.~(9.7.2)]{Stegun1972}
\[
 H_1=\frac{K_3(x)}{K_2(x)}
 =1+\tfrac52\The+\tfrac{15}{8}\The^2-\tfrac{15}{8}\The^3
   +\tfrac{135}{128}\The^4+\tfrac{45}{32}\The^5+\mathcal O(\The^6).
\]
To obtain $H_{n+1}$ through order $\The^N$, \eqn{ds:eq:cbHrec} requires $H_{n-1}$ through order $N$ but $H_n$ only through order $N-1$ because of the explicit factor $\The$.

For $n=1, 2, 3$, \eqn{ds:eq:cbHrec} gives the exact relations
\[
 \begin{aligned}
 H_2&=1+6\The H_1,\qquad H_3=H_1+8\The H_2=8\The+(1+48\The^2)H_1,\\
 H_4&=H_2+10\The H_3=1+80\The^2+16\The(1+30\The^2)H_1.
 \end{aligned}
\]
Inserting the expansion of $H_1$, we find
\[
 \begin{aligned}
 H_2&=1+6\The+15\The^2+\tfrac{45}{4}\The^3-\tfrac{45}{4}\The^4+\tfrac{405}{64}\The^5+\mathcal O(\The^6),\\
 H_3&=1+\tfrac{21}{2}\The+\tfrac{399}{8}\The^2+\tfrac{945}{8}\The^3+\tfrac{11655}{128}\The^4-\tfrac{2835}{32}\The^5+\mathcal O(\The^6),\\
 H_4&=1+16\The+120\The^2+510\The^3+1170\The^4+\tfrac{7335}{8}\The^5+\mathcal O(\The^6).
 \end{aligned}
\]
Expanding $H_1$ to higher order and iterating \eqn{ds:eq:cbHrec} gives every $H_n$ to the same order.

\subsubsection{Recurrence for the temperature coefficients}
\label{ds:sec:temperatureCoefficients}
Writing $H_n(\The)\sim\sum_{r\geq0} h_{n,r}\The^r$ and matching powers of $\The$ in \eqn{ds:eq:cbHrec} gives
\begin{equation}
 h_{n+1,r}=h_{n-1,r}+2(n+2)h_{n,r-1},\qquad n\geq1,\quad r\geq1 ,
 \label{ds:eq:smallHrec}
\end{equation}
with $h_{n,0}=1$ and $h_{0,r}=0$ for $r\geq1$. The next coefficient of $H_1$ is $h_{1,6}=-7425/1024$. With $\kappa=n(n+4)$, we find through sixth order
\begingroup
\small
\medmuskip=2.25mu
\[
 \begin{aligned}
 &H_n\simeq 1+\frac{\kappa}{2}\The+\frac{\kappa(\kappa-2)}{8}\The^2
 +\frac{\kappa(\kappa^2-8\kappa-3)}{48}\The^3
 +\frac{\kappa(\kappa-6)(\kappa^2-14\kappa-36)}{384}\The^4\\[3pt]
 &\quad{}+\frac{\kappa(\kappa^4-40\kappa^3+358\kappa^2+336\kappa-5175)}{3840}\The^5
 +\frac{\kappa(\kappa^5-70\kappa^4+1408\kappa^3-6504\kappa^2-31680\kappa+118800)}{46080}\The^6 .
 \end{aligned}
\]
\endgroup
To obtain $\widehat H_\ell$ in \eqn{ds:eq:thermalShiftB}, we replace $n$ by $\ell-\boost$ or, equivalently, $\kappa$ by $\widehat\kappa_\ell=(\ell-\boost)(\ell+4-\boost)$. Acting on $\omega_0^n$ replaces $\widehat\kappa_\ell$ by $(n+\ell)(n+\ell+4)$ and recovers $H_{n+\ell}$. At fixed $q_{\rm e}$ a factor $\omega_0^n$ already supplies $\The^n$, so a calculation through order $\The^N$ needs $H_n$ only through order $\The^{N-n}$ for $0\le n\le N$.

\endgroup
\addtocontents{toc}{\protect\setcounter{tocdepth}{3}}
\end{document}